\documentclass[11pt,letterpaper]{article}
\usepackage[T1]{fontenc}
\usepackage[utf8]{inputenc}
\usepackage{lmodern}
\usepackage[margin=1in,headheight=14pt,headsep=13pt,footskip=28pt]{geometry}
\usepackage{amsmath,amssymb,amsthm,mathtools,array,booktabs,enumitem,needspace}
\usepackage{authblk}
\usepackage[final]{microtype}
\usepackage{fancyhdr}
\usepackage{xcolor,hyperref}
\usepackage{cleveref}
\definecolor{navy}{HTML}{143C5C}
\hypersetup{colorlinks=true,linkcolor=navy,citecolor=navy,urlcolor=navy,
 pdfauthor={},pdftitle={LIN-MIP*=RE},
 bookmarksnumbered=true,bookmarksopen=false}
\setlist{topsep=4pt,itemsep=2.5pt,parsep=0pt,leftmargin=*}
\allowdisplaybreaks[2]
\newtheorem{theorem}{Theorem}
\newtheorem{proposition}[theorem]{Proposition}
\newtheorem{lemma}[theorem]{Lemma}
\newtheorem{corollary}[theorem]{Corollary}

\theoremstyle{definition}

\theoremstyle{remark}

\numberwithin{equation}{section}

\hypersetup{bookmarksdepth=3}
\newcommand{\paperheader}{$\text{LIN-MIP}^*=\text{RE}$}
\makeatletter
\newcommand{\papercontents}{%
 \thispagestyle{empty}
 \begingroup
 \fontsize{9.2}{10.35}\selectfont
 \setlength{\parskip}{0pt}
 \renewcommand{\contentsname}{Contents}
 \renewcommand*\l@section[2]{\addvspace{2.5pt}\@dottedtocline{1}{0em}{1.6em}{\bfseries ##1}{##2}}
 \renewcommand*\l@subsection{\@dottedtocline{2}{1.6em}{2.5em}}
 \setlength{\baselineskip}{10.35pt}
 \pdfbookmark[1]{Contents}{contents}
 \tableofcontents
 \endgroup
 \clearpage
}
\makeatother

\newcommand{\E}{\mathbb E}
\newcommand{\F}{\mathbb F}
\newcommand{\C}{\mathbb C}

\newcommand{\Z}{\mathbb Z}

\newcommand{\Tr}{\operatorname{Tr}}
\newcommand{\rk}{\operatorname{rank}}
\newcommand{\Span}{\operatorname{span}}

\newcommand{\End}{\operatorname{End}}
\newcommand{\St}{\operatorname{St}}

\newcommand{\op}{\mathrm{op}}
\newcommand{\HS}[1]{\left\|#1\right\|_2}
\newcommand{\ip}[2]{\left\langle #1,#2\right\rangle}
\newcommand{\df}{\mathfrak d}

\newcommand{\sC}{\mathcal C}
\newcommand{\sM}{\mathcal M}

\newcommand{\sH}{\mathcal H}

\newcommand{\sD}{\mathcal D}

\newcommand{\sT}{\mathcal T}
\newcommand{\sR}{\mathcal R}

\newcommand{\sW}{\mathcal W}
\newcommand{\sX}{\mathcal X}

\newcommand{\sE}{\mathcal E}

\newcommand{\tb}{\mathsf T}
\newcommand{\ve}{\varepsilon}

\newcommand{\dist}{\operatorname{dist}}
\newcommand{\sgn}{\operatorname{sgn}}

\newcommand{\poly}{\operatorname{poly}}
\title{$\text{LIN-MIP}^* = \text{RE}$}
\author[1]{Honghao Fu \thanks{honghao.fu@concordia.ca}}
\author[2]{Nengkun Yu \thanks{nengkun.yu@cs.stonybrook.edu}}
\author[3]{Xingjian Zhang \thanks{xingjian.zhang@uts.edu.au}}
\author[2]{Tianrun Zhao \thanks{tianrun.zhao@stonybrook.edu}}

\affil[1]{Department of Cybersecurity and Intelligent Systems Engineering, Concordia University, Canada}
\affil[2]{Department of Computer Science, Stony Brook University, USA }
\affil[3]{Centre for Quantum Software and Information, School of Computer Science, University of Technology Sydney, Australia}
\date{}
\begin{document}
\maketitle
\begin{abstract}
We prove $\text{LIN-MIP}^* = \mathrm{RE}$, where $\text{LIN-MIP}^*$ denotes the class of languages admitting two-prover entangled interactive proofs in which a classical polynomial-time verifier checks only linear constraints over $\mathbb F_2$. We construct a deterministic polynomial-time reduction from the halting problem to explicitly listed systems of such constraints with three distinct variables per equation, achieving perfect completeness and a constant soundness gap. This yields an algebraic proof of $\mathrm{MIP}^* = \mathrm{RE}$ without recursive compression and establishes the existence of a finitely presented non-hyperlinear group. As a key ingredient in our reduction, we prove that the line-versus-point low-degree test retains its classical soundness guarantee up to an absolute constant factor even against maximally entangled provers.
\footnote{The Lean~4.36.0 formalization of both main theorems, including the revised quadratic construction, is available at \url{https://github.com/trzstony/BCS_Halting_Lean_4.36.0}. The verification depends only on the three standard axioms of Lean: \texttt{propext}, \texttt{Classical.choice}, and \texttt{Quot.sound}.}

\end{abstract}
\papercontents
\section{Introduction}

A \emph{binary linear-system game} is a class of nonlocal games associated with a system
of parity equations. The verifier samples an equation uniformly from the
list of equations and a variable uniformly from that equation. Alice receives the
equation and must give a satisfying assignment to its variables. Bob
receives only the variable and must give the same bit as Alice.
The players may agree on a strategy in advance but cannot communicate
during the game.

For classical players, Gaussian elimination decides whether they can win
with certainty. 
We show that with entanglement the problem of deciding whether a linear system game is perfectly winnable is as hard as deciding whether
a Turing machine halts, even with just three variables per equation
and a constant gap in winning probability.

Cleve and Mittal~\cite{CM14} showed that a perfect finite-dimensional quantum
strategy exists if and only if the system has an
\emph{operator solution}: Each variable $z_j$ is assigned a self-adjoint
unitary $X_j$ on a common nonzero finite-dimensional space. For each
equation $\sum_{j\in S}z_j=b$, the corresponding operators commute
pairwise and satisfy $\prod_{j\in S}X_j=(-1)^b I$. On a maximally
entangled state, Alice jointly measures the transposed observables for
her equation and Bob measures the requested observable. They agree on the checked bit with certainty. Observables for variables
that never occur together need not commute.

The number of variables per equation plays a crucial role
in the complexity of linear-system games.
When each equation contains two variables, a perfect quantum
strategy exists if and only if a perfect classical strategy
exists. Indeed, each equation $z_i+z_j=b$ forces
$X_i=(-1)^bX_j$. Propagating these signs along paths gives
a classical solution, since an inconsistent cycle would
imply $X_i=-X_i$.

Three variables per equation already suffice for a separation
between classical and quantum strategies. The six equations
of the Mermin--Peres magic square~\cite{Mermin90,Peres90}
do not have any classical solution, yet they admit an operator solution on two
qubits. In this work, we show that three variables per
equation also suffice for $\mathrm{RE}$-completeness with a constant
promise gap.

For a system $L$, write $\omega^*(L)$ for the supremum of the
winning probability over all finite-dimensional entangled strategies.
Slofstra~\cite{Slofstra19} proved that deciding whether a linear-system game has
a perfect finite-dimensional strategy is undecidable. His work also illustrates
the difficulty of obtaining a gap: Some linear-system games have
$\omega^*(L)=1$ even though every finite-dimensional strategy loses
with positive probability.

For general nonlocal games, Ji, Natarajan, Vidick, Wright and
Yuen~\cite{JNVWY20MIP} proved $\mathrm{MIP}^*=\mathrm{RE}$, giving a reduction
from the halting problem with a constant gap. Building on a constant-answer
version of $\mathrm{MIP}^*$ \cite{dong2025}, Taller and Vidick~\cite{TV26} proved that approximating
the entangled value of three-variable linear-system games is
$\mathrm{RE}$-hard. Their completeness
is $1-\varepsilon$ for any sufficiently small fixed $\varepsilon>0$.
The loss
in completeness arises from their use of a noisy long-code
test \cite{Hastad01}. To establish soundness, the verifier independently
flips each bit of one of the three queries with probability
$\varepsilon$. Consequently, even if the players follow
the honest strategy, the three answers may violate the
parity constraint. Setting $\varepsilon=0$ eliminates this
source of error but also invalidates their soundness
analysis.

\subsection{Our results}

Our polynomial-time reduction achieves perfect completeness and a constant soundness gap. Throughout the reduction, \(n\) denotes the combined bit length of the description of the Turing machine \(M\) and its input \(x\).
\begin{theorem}[Halting and three-variable linear systems]\label{thm:linmip-halting}
There is a deterministic polynomial-time algorithm that, given a Turing
machine $M$ and an input $x$, outputs an explicit list of binary
linear equations, $L_{M,x}$, where each equation involves exactly three distinct variables.
\begin{itemize}
  \setlength{\itemsep}{1pt}
  \item[$\bullet$] \textbf{Completeness.} If $M$ halts on $x$, then $L_{M,x}$ has a
  finite-dimensional operator solution.
  \item[$\bullet$] \textbf{Soundness.} If $M$ does not halt on $x$, then
  $\omega^*(L_{M,x})\leq 0.9135$.
\end{itemize}
\end{theorem}

\Cref{thm:linmip-halting} shows that approximating the quantum value of a
three-variable linear-system game to within any constant
additive error smaller than $0.04325$ is $\mathrm{RE}$-hard.
Moreover, the corresponding promise problem is in
$\mathrm{RE}$.  
On every yes instance, there exists a
perfect finite-dimensional quantum strategy. We can
therefore enumerate the local dimensions and, for each
dimension, decide whether a perfect strategy exists using
the decidability of the existential theory of the
reals~\cite{Tarski51}.
This procedure halts and
accepts every yes instance and runs forever on every no
instance. Thus, the promise problem is $\mathrm{RE}$-complete
under polynomial-time many-one reductions (Corollary~\ref{cor:re}).
In other words, $\text{LIN-MIP}^* = \mathrm{RE}$.

We also get a proof of $\mathrm{MIP}^*=\mathrm{RE}$ without recursive compression.
Let $L$ be an arbitrary language in $\mathrm{RE}$. By
definition, there exists a Turing machine $M_L$ that
halts on input $x$ if and only if $x\in L$. Applying
\Cref{thm:linmip-halting} to $(M_L,x)$, we obtain a linear-system game
that admits a perfect finite-dimensional quantum strategy
if $x\in L$ and has quantum value at most $0.9135$ if
$x\notin L$.
The polynomial-time verifier can send the
row index to Alice and the variable index to Bob using $O(\log(n+2))$
bits each. Alice returns two bits, since the parity of the equation determines the third,
and Bob returns one. This one-round protocol has perfect completeness
and a constant soundness gap. Together with enumeration of finite-dimensional
strategies, it proves $\mathrm{MIP}^*=\mathrm{RE}$ (Corollary~\ref{cor:mip}) with $\log$-sized questions and
constant-sized answers.
The reduction builds the game directly from the machine and its input,
without recursive compression of Ji et al.~\cite{JNVWY20MIP}.
Moreover, the communication is more efficient than the protocols in \cite{fu2025succinct}
as the protocols there need $\mathrm{polylog}$-sized questions and constant-sized answers.
The logarithmic communication complexity is asymptotically optimal for two-prover one-round protocols capturing all of RE, by the lower bound of Natarajan and Zhang \cite[Theorem~64]{NZ23}. Moreover, the total answer length of three bits is optimal under perfect completeness, since every two-player binary-answer game admitting a perfect quantum strategy also admits a perfect classical strategy \cite[Theorem~3]{CHTW04}.

A key ingredient in our reduction is an improved quantum
soundness bound for the low total-degree test, which may be of
independent interest.
In this test, the verifier samples a uniformly random affine
line $\ell$ in $\mathbb F_q^m$ and a uniformly random point
$x$ on $\ell$. Alice receives $\ell$ and returns a univariate
polynomial $g$ of degree at most $d$. Bob receives $x$ and
returns a field element $y$. The verifier accepts if
$g(x)=y$.

\begin{theorem}
\label{thm:total_degree}
There exist absolute constants $C,K>0$ such that the
following holds for every $m\geq 1$, $d\geq 0$, and prime
power $q\geq C(d+1)$.

Suppose that Alice and Bob share a maximally entangled
state $|\Phi_D\rangle$ of local dimension $D$ and pass
the total-degree test with probability $1-\delta$
using measurements $\{M^\ell_g\}_g$ and $\{N^x_y\}_y$,
respectively.
Then there exists a projective measurement
$\{M_P\}_P$ on Alice's original Hilbert space, whose
outcomes are polynomials
$P\colon\mathbb F_q^m\to\mathbb F_q$ of total degree
at most $d$, such that
\[
    \mathbb E_{x\in\mathbb F_q^m}
    \sum_{P,y:\,P(x)\neq y}
    \langle\Phi_D|
    M_P\otimes N^x_y
    |\Phi_D\rangle
    \leq K\delta.
\]
\end{theorem}

The quantum soundness of low-degree tests has been studied
for individual degree by Ji et al.~\cite{JNVWY20LDT} and
for total degree by Fu, Yu and Zhao~\cite{FYZ26}.
Our bound is linear in the rejection probability and
independent of both the number of variables $m$ and the
dimension of the shared state.

The independence from $m$ is particularly important for
our application. Our reduction encodes strings of increasing
length as low-degree polynomials in a growing number of
variables. A decoding error that grows with $m$
could cause the soundness gap to shrink with the input
length. Our bound allows us to recover a single measurement
of the encoded string while incurring only a constant-factor
loss in the error. We use this guarantee to enforce
additivity using polynomially many group relations and
ultimately obtain a constant soundness gap.

The last step is to establish the soundness bound of $0.9135$ in \Cref{thm:linmip-halting}. 
Even without gap amplification, our construction gives an
explicit protocol with soundness at most $1-g$, where $g>0$
is a constant independent of the input (Corollary~\ref{cor:base}).
However, we establish the existence of $g$ by contradiction.
We show that a sequence of nonhalting inputs admitting
strategies with winning probabilities tending to one
would imply that one of the corresponding machines halts.
This argument establishes the existence of an absolute
constant $g>0$ without providing a numerical lower bound
on its value.

To obtain the stronger soundness bound of $0.9135$, we use
parallel repetition. We show that a sufficiently large
constant number of repetitions suffices for all inputs.
The resulting reduction runs in polynomial time, although
our proof gives no explicit bound on the number of
repetitions required or on the degree of the polynomial.

\paragraph{Implications.}
Perfect completeness of \Cref{thm:linmip-halting} has an interesting consequence.
We show that some linear-system game $L$ produced by our
reduction satisfies
\[
    \omega^*(L)\leq 0.9135,
    \qquad \omega^{qc}(L)=1.
\]
We write $\omega^{qc}(L)$ for the supremum of the winning probability over commuting-operator strategies, in which Alice and Bob perform measurements on a common, possibly infinite-dimensional Hilbert space, with every measurement operator of Alice commuting with every measurement operator of Bob.
The key observation is that the absence of a perfect commuting-operator strategy can be certified by a finite proof. Indeed, Cleve, Liu and Slofstra~\cite{CLS17} showed that a linear-system game admits a perfect commuting-operator strategy if and only if a distinguished element $J$ of its solution group is nontrivial. Consequently, whenever no such strategy exists, we can eventually establish this fact by enumerating proofs of the group identity $J=1$.

In fact, a simple modification of the reduction strengthens this separation. We can ensure that every output admits a perfect commuting-operator strategy, while retaining both the finite-dimensional completeness and the soundness guarantee of Theorem~\ref{thm:linmip-halting}. Consequently, approximating the entangled value of a three-variable linear-system game remains \(\mathrm{RE}\)-hard even under the promise that \(\omega^{qc}=1\).

Suppose that whenever a machine $M$ does not halt on
input $x$, the corresponding game $L_{M,x}$ admits no
perfect commuting-operator strategy. We could then decide
the halting problem by simultaneously simulating $M$ on
$x$ and enumerating proofs of $J=1$ in the solution group
of $L_{M,x}$. Perfect completeness guarantees that the
latter procedure never terminates if $M$ halts on $x$.
Under our assumption, one of the two procedures must
eventually terminate, contradicting the undecidability
of the halting problem.

Consider the solution group of the separating game $L$.
Since $L$ admits a perfect commuting-operator strategy,
we have $J\neq 1$. If the solution group were hyperlinear,
it would admit arbitrarily accurate finite-dimensional
approximate representations in which $J$ remains
separated from the identity. By a result of Slofstra
and Vidick~\cite{SV18}, this would imply
$\omega^*(L)=1$, contradicting our soundness bound.
We therefore obtain a \emph{finitely presented non-hyperlinear
group} (Corollary~\ref{cor:group}).

The significance of \Cref{thm:total_degree} extends beyond its
application to linear-system games. The quantum soundness
of the classical low-degree test has been a longstanding
open problem, explicitly raised by Ji et al.~\cite{JNVWY20LDT}.
A central challenge is to obtain a soundness bound that
does not deteriorate with the number of variables.
Fu, Yu and Zhao~\cite{FYZ26} established quantum soundness
for a total-degree test using diagonal lines, with a
polynomial dependence on the number of variables inherited
from the individual-degree test.

\Cref{thm:total_degree} establishes quantum soundness of the uniform
line-versus-point test for maximally entangled strategies
with a decoding error that is linear in the rejection
probability and independent of the number of variables.
Moreover, the theorem requires only a field size linear
in the degree and incurs no additive error depending on
the field size. The linear dependence on the rejection
probability is optimal even for classical strategies.
Thus, in the low-error regime, our quantum soundness
bound matches the classical guarantee up to an absolute
constant factor. 

\Cref{thm:total_degree} also allows us to recover two hardness-of-approximation results previously claimed in the paper of Natarajan and Vidick~\cite{NV18Retracted} and the paper of Vidick~\cite{Vidick13Withdrawn}. Although \Cref{thm:total_degree} applies only to maximally entangled strategies, our applications require soundness against arbitrary finite-dimensional entangled strategies. We address this restriction by a rounding argument. Our reduction produces a two-player projection game in which the verifier compares Bob's bit with a bit determined by Alice's answer and the questions. For such games, we show that any finite-dimensional entangled strategy with rejection probability $\delta$ can be rounded to a strategy using a maximally entangled state with rejection probability at most $\delta+\sqrt{\delta}$. The key idea is to restrict both players' measurements to a common subspace selected by thresholding the Schmidt coefficients of their shared state. Consequently, a constant soundness gap against maximally entangled strategies implies a constant soundness gap against arbitrary finite-dimensional entangled strategies. Alternatively, a recent rounding result of Culf~\cite[Corollary~7.3]{Culf26} for constraint-variable games gives a rejection probability of $O(\delta^{1/4})$ for the bounded-arity games considered here, which also suffices for our applications.

\paragraph{Open problem.} 
How small can the soundness parameter in \Cref{thm:linmip-halting} be while
retaining perfect completeness? Every three-variable linear-system
game has classical value at least $5/6$~\cite{TV26}. Indeed, a
random assignment satisfies half of the equations in expectation.
On an unsatisfied equation, Alice can change one bit and lose only
when Bob is asked for that bit.

Our construction faces a stronger limitation. The variables in the system produced by Proposition~\ref{prop:mask} can be partitioned into three disjoint families such that every equation contains exactly one variable from each family. Every linear-system game $L$ with this property satisfies
\[
    \omega^*(L)\geq \frac12+\frac{1}{\sqrt6}
    =0.908248\ldots.
\]
To see this, suppose the players share two EPR pairs. Let $\sigma_1,\sigma_2,\sigma_3$ denote the Pauli matrices $X,Y,Z$, respectively, and write $\sigma(v)=\sum_{j=1}^3 v_j\sigma_j$ for a unit vector $v\in\mathbb R^3$. Choose three coplanar unit vectors $v_1,v_2,v_3$ at pairwise angles of $120^\circ$. Whenever Bob receives a variable from family $j$, he measures
\[
    B_j=\sigma(v_j)\otimes\sigma_j.
\]
Given an equation with right-hand side $b$, Alice chooses a unit normal $u$ to the plane such that the vectors
\[
    e_j=\sqrt{\frac23}\,v_j+\frac{u}{\sqrt3}
\]
satisfy $\det(e_1,e_2,e_3)=-(-1)^b$. Such a choice is always possible because the $e_j$ are orthonormal and reversing $u$ reverses their orientation. Alice jointly measures the three observables
\[
    A_j=\bigl(\sigma(e_j)\otimes\sigma_j\bigr)^{\tb}.
\]
They commute pairwise because the corresponding Pauli observables anticommute on each qubit. Moreover, the Pauli multiplication rule gives
\[
    A_1A_2A_3=-\det(e_1,e_2,e_3)I=(-1)^b I.
\]
Thus Alice's answers always satisfy the equation. For each $j$, the correlation between Alice's and Bob's outcomes is
\[
    \frac14\Tr(A_j^{\tb}B_j)
    =e_j\cdot v_j=\sqrt{\frac23}.
\]
The players therefore win with probability $\frac12+1/\sqrt6$.

This raises two questions. Can the soundness analysis of Proposition~\ref{prop:mask} be improved to match this lower bound in the limit as $\omega^*(R)$ tends to zero? More generally, can a different reduction to three-variable linear-system games achieve soundness strictly below $\frac12+1/\sqrt6$ while preserving perfect completeness?

\subsection{Proof overview}

A natural approach to proving \Cref{thm:linmip-halting} is to start with
the reduction from the halting problem to nonlocal games
given by $\mathrm{MIP}^*=\mathrm{RE}$~\cite{JNVWY20MIP}
and convert the resulting games into binary linear-system
games while preserving perfect completeness and a constant
soundness gap.

The first difficulty is that a general nonlocal game allows
the verifier to check an arbitrary predicate on the players'
answers, whereas a linear-system game only allows the verifier
to check linear constraints over $\mathbb F_2$.
Even classically, one cannot directly express an arbitrary
Boolean constraint as a system of linear equations.
For example, the clause $x_1\lor x_2\lor x_3$ accepts seven
of the eight possible assignments. On the other hand, the
number of assignments to $x_1,x_2,x_3$ that can be extended
to a solution of a consistent linear system must be a power
of two, regardless of how many auxiliary variables are
introduced.

A more sophisticated approach is to encode the players'
answers using error-correcting codes and check the encoded
answers using linear constraints. Taller and
Vidick~\cite{TV26} followed this approach to establish
the $\mathrm{RE}$-hardness of approximating the entangled
value of linear-system games. However, their reduction
introduces noise into the consistency checks, which causes
even honest strategies to be rejected with positive
probability. Preserving perfect completeness remains a
challenge.

\paragraph{Our approach.}
We construct linear-system games directly from Turing
machines by exploiting the algebraic structure of their
quantum solutions. The key observation is that, although
the equations checked by the verifier are linear, their
quantum solutions consist of matrices that need not
commute. This noncommutativity allows us to encode both
addition and multiplication and, consequently, the
arithmetic needed to represent a computation.

Our proof proceeds in three steps. First, we encode the
halting problem into a system of polynomial equations
over a finite algebra. Second, we translate these equations
into group relations and establish a constant soundness
gap against approximate finite-dimensional representations.
Finally, we convert these group relations into a binary
linear-system game while preserving perfect completeness
and a constant soundness gap.

\subsubsection{Step 1. Encoding a computation in a finite algebra}
Following the connection between computations and periodic
tilings~\cite{LW08}, we require a designated corner that forces a finite
rectangle. Its bottom row specifies the initial configuration, successive
rows follow the transition rules, and the top row records acceptance.
A halting computation fits in a sufficiently large rectangle, which
can be repeated periodically. The local rules have polynomial size
even though the rectangle can grow with the running time.

On a finite torus, translations are permutations and tile indicators are
commuting idempotents. Section~\ref{s:tiles} encodes these operations by noncommutative
polynomials $g_1,\ldots,g_m,w$ of degree at most two.
We achieve this bound by introducing auxiliary variables for
intermediate products. The machine halts exactly when there is a finite unital $\mathbb F_2$-algebra in which
\[
                 g_1=\cdots=g_m=0,\qquad w\ne 0.
\]
Conversely, suppose that the polynomial equations admit
a solution in a finite algebra with $w\neq 0$.
Our construction ensures that the tile indicators commute
across all sites. This allows us to simultaneously assign
Boolean values to these indicators while preserving their
algebraic relations. Consequently, we can select exactly
one tile at every site such that all neighboring tiles
satisfy the matching rules. The condition $w\neq 0$
allows us to choose an assignment with a designated
corner tile at the origin.
Finally, since the algebra is finite, repeatedly applying
either the horizontal or the vertical translation must
eventually return to the identity. The resulting tiling
is therefore periodic in both directions and encodes
a halting computation.

\subsubsection{Step 2. Construct group relations
with a constant soundness gap}
Elementary matrices $t_{ij}(a)=I+aE_{ij}$ express both arithmetic
operations by short group identities. For distinct $i,j,k$,
\[
 t_{ij}(a)t_{ij}(b)=t_{ij}(a+b),
 \qquad [t_{ij}(a),t_{jk}(b)]=t_{ik}(ab).
\]
Using these identities, Proposition~\ref{prop:gap} constructs in polynomial time a
finite group presentation with relators of length at most five, a
distribution $\nu$ on the relators, and a generator $W$ encoding $w$.
A solution of the polynomial equations in a finite algebra with $w\ne 0$ induces a homomorphism from the presented group to a finite matrix group under which $W$ is mapped to a nonidentity element. Taking the left regular representation of the image gives an exact finite-dimensional unitary representation satisfying $\|U_W-I\|_2=\sqrt{2}$, since left multiplication by a nonidentity element has no fixed points.
On a nonhalting input, every tuple
$U$ of finite-dimensional unitaries satisfies
\[
 \|U_W-I\|_2\geq\tfrac12
 \quad\Longrightarrow\quad
 D_\nu(U):=\mathbb E_{r\sim\nu}\|r(U)-I\|_2^2\geq\delta
\]
for an absolute $\delta>0$. Here $r(U)$ is the word $r$ evaluated on $U$,
and $\|A\|_2^2=\tau(A^*A)$ for the normalized trace
$\tau=\operatorname{Tr}/D$ in dimension $D$.

Two features of this bound are essential. First, a single badly violated
relation could have negligible sampling probability, so we need a bound
on the \emph{average} error. Second, a gap that shrinks with input length
might require a growing number of repetitions, making the explicit list
of equations too large. The gap must be \emph{uniform} over all inputs
and all dimensions for our argument to work.

\paragraph{Testing addition with polynomially many relations.}
A key step in our soundness analysis is to show that
unitaries that approximately satisfy the addition relations
can be replaced by an exact representation of the additive
group, with only a constant-factor increase in the error.
The challenge is to achieve this guarantee using only
polynomially many relations. 

Recall that the polynomial equations constructed in Step~1
have degree at most two. Let $V$ be the vector space over
$\mathbb F_2$ of all noncommutative polynomials of degree
at most four in the variables appearing in these
equations. Thus $V$ contains the product of any two
polynomials of degree at most two.
Since the degree bound is constant, the dimension of $V$
is polynomial in the input length.
For each fixed pair of distinct indices $i,j$, the
elementary matrices satisfy
\[
    t_{ij}(a)t_{ij}(b)=t_{ij}(a+b)
    \qquad\text{for all }a,b\in V.
\]
We would like to enforce the same additive structure on
the unitaries assigned to these elementary matrices.

The challenge is to do so using only polynomially many
group relations while maintaining a constant soundness gap.
Our solution is a stability statement in the spirit of Chapman, Vidick
and Yuen~\cite{CVY26}. Fix a pair of indices $(i,j)$,
and let $v_1,\ldots,v_N\in V$ be the list of polynomials
for which $t_{ij}(v_1),\ldots,t_{ij}(v_N)$ appear in our
construction. We assign each polynomial a weight according
to how frequently it appears in the group relations.
Our goal is to construct an exact unitary representation
$\pi\colon V\to U(D)$ such that $\pi(v_j)$ is close to
the unitary assigned to $t_{ij}(v_j)$ on average over
this weighted list.
Lemma~\ref{lem:list} constructs polynomially many short relations such that
an assignment of unitaries with mean squared defect $\epsilon$ admits
an exact representation $\pi$ of $V$ on the same space with
\[
             \mathbb E_{j\sim\mu}
             \|U_{s_j}-\pi(v_j)\|_2^2=O(\epsilon).
\]
Here $s_j$ is the generator for $v_j$ and $\mu$ is any prescribed rational
distribution on the list. We can therefore enforce exact additivity
while controlling the average error in the surrounding relations.

\paragraph{Quantum soundness of the total-degree test.}
Every unitary representation of $V$ decomposes into characters. 
Let $V^*$ denote the dual space of $V$, namely the set
of all linear functions $a\colon V\to\mathbb F_2$.
Suppose that we have a single projective measurement
$\{P_a\}_{a\in V^*}$ whose outcome is a linear function
$a$. For any $v\in V$, we can define a binary observable
by performing this measurement and returning $+1$ if
$a(v)=0$ and $-1$ if $a(v)=1$. The corresponding
observable is
\[
    \pi(v)=\sum_{a\in V^*}(-1)^{a(v)}P_a.
\]
Since we use the same measurement for every $v\in V$
and each outcome $a$ is a linear function, the resulting
observables satisfy
\[
    \pi(u)\pi(v)=\pi(u+v)
    \qquad\text{for all }u,v\in V.
\]
Thus, constructing a single projective measurement whose
outcome is a linear function suffices to construct an
exact unitary representation of $V$.
The tests initially give separate measurements for individual bits,
which may be incompatible. To prove Lemma~\ref{lem:list} we must recover a single
measurement of a linear functional $a$ whose values $a(v_j)$ predict
these bits on average over $j\sim\mu$.

Our main analytic tool is \Cref{thm:total_degree}. Alice receives a uniformly random
affine line in $\mathbb F_q^m$ and reports a polynomial of degree at
most $d$ on the line. Bob receives a uniform point on the line and
reports a field element. If they share a maximally entangled state and
disagree with probability $\epsilon$, then for $q\geq C(d+1)$ each has a
projective measurement of a global polynomial of total degree at most
$d$ on the original space. The two measurements agree perfectly. They
predict the original point and entire line answers in separate experiments
with error $O(\epsilon)$ independent of $m$ and the local dimension.

Earlier quantum tests include the individual-degree test of
Ji et al.~\cite{JNVWY20LDT} and the total-degree test on diagonal lines of
Fu, Yu and Zhao~\cite{FYZ26}. For uniform lines, 
the key observation is that Alice can predict Bob's
answers at two independently sampled points using a
single measurement. Indeed, suppose that $x$ and $z$
are two points on the same line $\ell$. Although Bob's
measurements at $x$ and $z$ may not commute, Alice can
perform a single line measurement and obtain a polynomial
$g$ whose evaluations $g(x)$ and $g(z)$ predict Bob's
respective answers.
Moreover, the geometry of affine lines allows us to
sample $\ell$, $x$, and $z$ such that $x$ and $z$ are
independent and uniformly distributed over $\mathbb F_q^m$,
while both $(\ell,x)$ and $(\ell,z)$ follow the question
distribution of the total-degree test.
Given the sampled line and
point $x$, set $z=x$ with probability $q^{-m}$ and otherwise choose $z$
uniformly among the other points on the line. Then $x$ and $z$ are
independent uniform points, yet a single line measurement predicts both
values. We first use this observation to find a direction in the
Hilbert space on which most point values are predictable. Classical
low-degree decoding~\cite{HKSS24} gives a polynomial on this direction.

So far, we have only identified a single unit vector on
which the measurement outcomes are predictable. However,
this vector may account for an arbitrarily small fraction
of the Hilbert space. Our goal is to construct a measurement
that predicts the answers accurately on the original
maximally entangled state.
To achieve this, we consider measurements that either
return a global polynomial or abstain. We assign a cost
of $1$ to an incorrect prediction and a cost of $1/4$
to abstention, and choose a measurement that minimizes
the expected cost.
The optimality of this measurement allows us to bound
both probabilities. First, if the prediction error were
too large, checking the predicted polynomial at one
additional random point would reduce the expected cost.
Second, if the measurement abstained too frequently,
we could apply the preceding argument to the subspace
associated with abstention to find another predictable
vector. We could then report a polynomial on this vector
instead of abstaining, further reducing the expected cost.
Together, these arguments show that both the probability
of an incorrect prediction and the probability of abstention
are $O(\epsilon)$. We can therefore replace every abstention
by an arbitrary polynomial while retaining an $O(\epsilon)$
prediction error. Therefore, the proof of \Cref{thm:total_degree}
is existential not constructive as in \cite{JNVWY20LDT,FYZ26}.

Lemma~\ref{lem:string} uses two applications of this test to recover a measurement of
an arbitrary binary string while keeping each local answer logarithmic
in the string length. Section~\ref{s:code} adds a test that the string belongs to
the linear code of evaluations $(a(v_j))_{j=1}^N$ for some $a\in V^*$.
A Fourier expansion turns the resulting linear comparisons into group
relations of length at most four. Since the expansion enumerates
characters of the local answer spaces, logarithmic answer length is
what keeps this step polynomial. The maximally entangled case suffices
because the relations are measured in normalized Hilbert--Schmidt norm.

\paragraph{Recovering a finite witness.}
We are now ready to complete the soundness proof of
Proposition~\ref{prop:gap}. So far, we have shown that if a collection
of unitaries approximately satisfies our group relations,
then we can enforce the addition relations exactly while
keeping the average error in the remaining relations small.
The main challenge is to recover an exact solution to the
original polynomial equations in a finite algebra.

We proceed by contradiction. Suppose that there is no
uniform constant soundness gap. Then there exists a
sequence of nonhalting pairs $(M_n,x_n)$ and corresponding
finite-dimensional unitary assignments for which the
average error in the group relations tends to zero,
while the unitary representing $W$ remains at distance
at least $1/2$ from the identity.
Our goal is to show that, for some input in this sequence,
there exists a finite algebra in which
\[
    g_1=\cdots=g_m=0,
    \qquad w\neq 0.
\]
By the equivalence established in Step~1, this would imply
that the corresponding machine halts, contradicting our
assumption.

There are two difficulties in recovering such a witness.
First, the multiplication relations hold only approximately.
Second, although passing to a limit allows us to obtain
exact relations, the resulting algebra may be
infinite-dimensional. We explain how to overcome these
two difficulties below.

Hence, our first goal is to obtain an exact solution to the group
relations. Although we have already enforced additivity
exactly, the remaining relations, including those encoding
multiplication, are satisfied only approximately. Moreover,
we only know that their average error is small. Individual
relations could still have large errors.

To overcome this difficulty, we carefully choose the
distribution over the polynomials used in our tests so
that any two distinct linear functions disagree with
constant probability under this distribution. Since we
have already enforced additivity, we can exploit this
property through Fourier analysis to show that small
average error implies small error for every choice of
polynomials in the relevant vector spaces (Lemma~\ref{lem:uniform}).

We can now pass to a limit using a tracial ultraproduct.
Intuitively, this construction identifies two sequences
of matrices whenever their distance in normalized
Hilbert--Schmidt norm tends to zero along the ultrafilter.
Consequently, all the tested relations hold exactly in
the limit, while $W$ remains distinct from the identity.

One technical difficulty remains before we can apply the
spectral gap estimates developed in Section~\ref{s:spectral} to recover
a finite algebraic witness. These estimates require group
relations defined over an entire algebra. However, our
multiplication tests draw both factors from the space of
polynomials of degree at most two, and this space is not closed under
multiplication.

In Section~\ref{s:extend}, we show that the exact relations obtained
in the ultraproduct allow us to extend the multiplication
relations to products of arbitrary length. The idea is to
represent a longer product by recursively taking
commutators of elements representing shorter products.
We show that the resulting group element is independent
of how we decompose the product. Consequently, we obtain
the algebraic structure required for the spectral gap
argument without introducing any additional tests.

The preceding argument gives us exact group relations
in the limit. However, the dimensions of the original
matrices may grow without bound, so the resulting algebra
may be infinite-dimensional. Recall that our encoding
in Step~1 requires a \emph{finite} algebra to recover a
halting computation.

Our approach is to identify a collection of elements in
the limiting group that encode the arithmetic operations
and admit a particularly simple description. Using the
spectral gap estimates established in Section~\ref{s:spectral} and the
internality theorem of Alekseev, Liu and
Thom~\cite[Theorem~B]{ALT26}, we represent certain
commuting involutions by sequences of functions taking
values in $\{+1,-1\}$ on finite probability spaces.
We refer to these functions as signs.

The advantage of working with signs is that we can
measure the distance between two signs by the probability
that they disagree. Our goal is to identify signs that
are sufficiently close as representing the same algebraic
element. To do so, we need to ensure that distinct
algebraic elements are separated by a constant distance.

A difficulty arises when the underlying probability space
consists of several invariant components. Two distinct
signs may disagree only on a component of arbitrarily
small probability. We therefore select a component on
which the limiting group action is ergodic, while ensuring
that $W$ remains nontrivial and the approximation errors
remain small (Sections~\ref{s:partition}--\ref{s:transfer}).

On this component, we establish two properties
(Lemma~\ref{lem:correct}). First, every sign that approximately satisfies
the required identities is close to a sign that satisfies
them exactly. Second, any two distinct signs satisfying
these identities disagree with probability close to
one half. Together, these properties allow us to group
the approximately correct signs at each finite stage
into equivalence classes.

We then show that these equivalence classes form a finite
vector space $F_n$ over $\mathbb F_2$ and that each
polynomial $a$ appearing in the original arithmetic
circuits induces a linear map $A_{a,n}$ on $F_n$.
Crucially, for some finite index $n$, all the required
arithmetic identities hold simultaneously:
\[
    A_{a+b,n}=A_{a,n}+A_{b,n},
    \qquad
    A_{ab,n}=A_{a,n}A_{b,n}.
\]
Indeed, if some arithmetic identity failed at every
finite stage, we could select one failing identity at
each stage. The constant separation between distinct
equivalence classes would ensure that this failure
persists in the limit, contradicting the exact identities
established above.

Consequently, the finite algebra
$\operatorname{End}_{\mathbb F_2}(F_n)$ admits a solution
to the original polynomial equations satisfying
\[
    A_{g_{j,n},n}=0 \quad\text{for all }j,
    \qquad
    A_{w_n,n}\neq 0.
\]
By Step~1, this implies that $M_n$ halts on $x_n$,
contradicting our assumption. This completes the proof
of the uniform soundness gap in Proposition~\ref{prop:gap}.

\subsubsection{Step 3. Returning to three-variable equations}
Section~\ref{s:rows} converts bounded-length relations into parity equations using
Slofstra's construction~\cite{Slofstra19}. To handle an arbitrary shared state,
we average the errors over all rows before selecting a single spectral
projection of the reduced state. A strategy with sufficiently small
rejection probability $\eta$ yields unitaries with
$\|U_W-I\|_2\geq 1/2$ and $D_\nu(U)=O(\sqrt{\eta})$, independently
of the least row probability. Proposition~\ref{prop:gap} thus bounds $\eta$ away
from zero, giving Corollary~\ref{cor:base}.

For the numerical bound, parallel repetition~\cite{DSV15} reduces the
value on nonhalting pairs to at most $10^{-6}$. The repeated game
checks an affine relation $b=La+c$ between long answers. For independent
uniform binary masks $h,s$, we check the three parities
\[
       h\cdot a+(h+L^{\mathsf T}s)\cdot a+s\cdot b=s\cdot c.
\]
The first two bits sum to $s\cdot La$, so a correct pair passes for
every choice of masks. In the honest operator solution, Bob's answer
measurement is a coarse-graining of Alice's for each question pair.
Thus Alice can measure all three parities jointly. For soundness,
averaging over $h$ forces the first two Fourier frequencies to agree.
Averaging over $s$ then selects the pairs satisfying $b=La+c$.
Combining the resulting correlation estimate with the parity constraint
on Alice's answer gives soundness $0.9135$ (Proposition~\ref{prop:mask}). 

\paragraph{Acknowledgments.} 
Independently of this work, Haochen Xu has obtained a different
proof of $\text{LIN-MIP}^* = \mathrm{RE}$. A preprint presenting
his proof will be posted shortly. We also acknowledge the concurrent work titled
\emph{$\text{MIP}^*=\text{RE}$ and
$\text{MIP}_0^*=\Pi_2^0$ without recursive compression} \cite{FQXY26},
which gives an independent proof of $\mathrm{MIP}^*=\mathrm{RE}$
without recursive compression, and is being posted to arXiv simultaneously.

H.F. is supported by NSERC Discovery Grant 2026-05459. X.Z. acknowledges the Chancellor's Research Fellowship scheme provided by the University of Technology Sydney and thanks OpenAI for providing him with access to its models through the \emph{ChatGPT for Academic Researchers} program.

\section{Quantum Soundness of the Total-Degree Test}\label{s:degree}

Our application needs a measurement on the original space. A dilation
alone would change the size of the matrices used later to represent
addition. We prove \Cref{thm:total_degree} with two useful refinements.
The transpose of the resulting projective measurement on Bob's side
agrees with Alice's polynomial with certainty, and predicts Alice's
entire line answer with error $O(\delta)$. Moreover either of the bounds
\begin{equation}\label{eq:field}
 q\ge C(d+1) \qquad\text{or}\qquad q\ge 8(m+1)(d+1)^2
\end{equation}
suffices. The second bound lets the reduction choose its fields without
knowing $C$. The proof first reduces global decoding to prediction on
a single vector. We prove the prediction lemma last.

\subsection{Classical decoding and the two-point experiment}\label{s:classical}
Let $\sX=\F_q^m$. We use relative Hamming distance and identify degree
at most $d$ polynomials with their functions, since $d<q$. On a line
we may use any affine parametrization.

Suppose a fixed table $a:\sX\to\F_q$ disagrees with legal deterministic
line answers at a uniform incidence with probability $t$. Under
\eqref{eq:field}, some global polynomial of total degree at most $d$
is within distance $R_{\rm cl}t$ of $a$, for an absolute $R_{\rm cl}$.
For the first range take $C\ge4$ sufficiently large and use Friedl
and Sudan~\cite{FS95} in the form of~\cite[Theorem~1.2]{HKSS24}.
The bound $4t$ for $0<t<0.01$, its limit at zero and the trivial
bound one for larger errors give $R_{\rm cl}=100$.

Only finitely many triples meet the second bound and miss the first.
For each, a positive error is at least the reciprocal of the number of
incidences. At zero error the unique interpolant of individual degrees
below $q$ has degree at most $d$ in each variable by restriction to
coordinate lines and uniqueness in the other variables. Its total
degree is at most $md<q$. Restricting to lines through zero shows
that every homogeneous component of degree greater than $d$ vanishes
on every direction, hence identically by interpolation. Enlarging
$R_{\rm cl}$ over the finite exceptions proves the assertion.

\paragraph{Two independent points on the same line.}
Sample $\ell,x$ as in the test. Put $z=x$ with probability $1/|\sX|$,
otherwise take $z$ uniform in $\ell\setminus\{x\}$. Every other point
belongs to exactly one line through $x$, so $x,z$ are independent
uniform points. Given $\ell$ they are exchangeable. If legal line
answers $g,g'$ disagree at $z$, they can coincide at at most $d$ other
points. Thus
\begin{equation}\label{eq:two}
 \Pr[g(x)=g'(x)\mid\ell,z]\le(1-|\sX|^{-1})d/(q-1)\le1/2 .
\end{equation}

\subsection{Comparing point measurements}
Work on Alice's space in Schmidt bases, writing Bob's effects after
transposition as $B^x_a=(N^x_a)^{\tb}$. For effects $A,B$ in this
convention the joint probability is $\tau(AB)$, where $\tau=\Tr/D$.
Use $\HS W^2=\tau(W^*W)$, keeping the same divisor $D$ for rectangular
matrices and summing squares over lists. For POVMs with common labels put
\[
 \Delta(M,N)=1-\sum_a\tau(M_aN_a),\qquad
 b(M)=1-\sum_a\tau(M_a^2).
\]
Then $2\Delta(M,N)=b(M)+b(N)+\sum_a\HS{M_a-N_a}^2$.
Append to each list of effects a coordinate of length $\sqrt{b(M)}$
in a fresh orthogonal direction for each occurrence. The triangle
inequality and Cauchy--Schwarz give
\begin{equation}\label{eq:chain}
 \E\Delta(M^0,M^l)\le l\sum_{j=1}^l\E\Delta(M^{j-1},M^j).
\end{equation}
This uses only pairwise probabilities. All comparisons may be averaged
over the same questions.

Alice can answer a point by choosing a random line through it. Define
\[
 M^x_a=\E_{\ell\mid x}\sum_{g:g(x)=a} M^\ell_g,\qquad
 K_{xa}=\sqrt{M^x_a},\qquad
 d_0(W)=\HS W^2-\E_x\sum_a\tau(W^*M^x_aWM^x_a).
\]
Since $\sum_a K_{xa}^2=I$,
\[
 d_0(W)=\E_x\sum_{a\ne b}\HS{K_{xa}WK_{xb}}^2,\qquad
 e:=d_0(I)=\E_x b(M^x)\le2\delta .
\]
Indeed $\delta=\E_x\Delta(M^x,B^x)$. On the vectorization
$|W\rangle=D^{-1/2}\sum_{ij} W_{ij}|i,j\rangle$, $d_0(W)$ is the
unnormalized probability of disagreement for $M^x$ and its transpose.

For a fixed $\ell$ dilate its measurement using the isometry
$Vv=(\sqrt{M^\ell_g}v)_g$. Let $E_{xa}$ project onto the coordinates
$g(x)=a$. For the same line all these projections commute. Writing
$Z_{xa}=E_{xa}V-VK_{xa}$ and averaging $V^*E_{xa}V$ given $x$ yields
\begin{equation}\label{eq:replace}
 \E_{\ell,x}\sum_a\HS{Z_{xa}}^2
 =2-2\E_x\sum_a\tau((M^x_a)^{3/2})\le 2e,
\end{equation}
because $t^{3/2}\ge t^2$ on $[0,1]$.

\subsection{From one predictable vector to a polynomial measurement}
\begin{lemma}[Prediction on one vector]\label{lem:predict}
For every $0<\beta<1$ there exists $\kappa>0$ depending only on
$\beta$ such that $e<\kappa$ implies that some unit vector $|u\rangle$
satisfies
\[
 1-\E_x\max_a\langle u|M^x_a|u\rangle<\beta .
\]
\end{lemma}

\begin{proof}[Proof of \Cref{thm:total_degree} assuming Lemma~\ref{lem:predict}]
On this vector take a most likely symbol at every point. The resulting
table disagrees with the line measurements at a random incidence with
probability below $\beta$. Choosing the best deterministic answer on
each line only decreases the error. Classical decoding and a union bound
therefore give a polynomial predicting the original line evaluations
on this vector with error below $(R_{\rm cl}+1)\beta$. Fix
$\beta<1/(4(R_{\rm cl}+1))$ and the corresponding $\kappa$.

\paragraph{An optimal measurement with abstention.}
For each global polynomial $f$ put $C_f=I-\E_x M^x_{f(x)}$. Minimize
\[
 s+\tfrac14 h,\qquad s=\sum_f\tau(F_fC_f),\quad h=\tau(R),
 \qquad \sum_f F_f+R=I,\quad F_f,R\succeq0 .
\]
Here $s$ is the probability of an incorrect prediction and $h$ the
probability of abstaining. A minimizer exists by compactness. Set
$A=I-R$ and let $P_0$ project onto the support of $R$.
Every unit vector there has $\langle u|C_f|u\rangle\ge1/4$ for all $f$.
Otherwise moving a small multiple of $|u\rangle\langle u|$ from $R$ to
$F_f$ improves the cost. Compress the line effects to $P_0$ if it is
nonzero. The normalized disagreement there is $d_0(P_0)/\tau(P_0)$,
and predictions on vectors in the range are unchanged. The previous
paragraph would contradict optimality if this ratio were below $\kappa$.
Thus $\kappa h\le d_0(P_0)$, also when $P_0=0$.

To control this last quantity write the effects as sums of column outer
products. For a column $w$ of $F_f$ and $v$ of $R$, replace the pair by
$w\cos t+v\sin t,v\cos t-w\sin t$. Their outer products still have the
same sum. The derivative of the optimum at zero vanishes for every
phase of $v$, so $v^*(C_f-I/4)w=0$. Hence $P_0w/4=P_0 C_fw$.
Summing squares and using $C_f^2\preceq C_f$ gives $\tau(P_0A)\le16s$.
Consequently
\begin{align*}
 d_0(P_0)&=\E_x\tau\left(P_0\left(I-\sum_a(M^x_a)^2\right)\right)
 +\E_x\sum_a\tau(P_0 M^x_a(I-P_0)M^x_a)\\
 &\le e+\E_x\sum_a\tau(P_0 M^x_a A M^x_a)\le e+35s .
\end{align*}
Indeed $I-P_0\preceq A$. Expand $A=\sum_f F_f$. The terms with
$a\ne f(x)$ cost at most $s$ since $(M^x_a)^2\preceq M^x_a$.
For the others write $P_0 M^x_a\sqrt{F_f}=P_0\sqrt{F_f}-
P_0(I-M^x_a)\sqrt{F_f}$. Their squared norms sum on average to at
most $2\tau(P_0A)+2s$.

\paragraph{Checking one additional point.}
Set $F'_f=\E_z K_{z,f(z)}F_f K_{z,f(z)}$ and assign the unused effect
to abstention. For every $z$ the sum is at most $I$ by grouping
according to $f(z)$, and cyclicity gives $h'-h=s$. We claim
\[
 \sqrt{s'}\le\sqrt{s/2}+2\sqrt{2e}.
\]
By independence, $\sqrt{s'}$ is the list norm of
$V K_{xb}K_{z,f(z)}\sqrt{F_f}$ for $b\ne f(x)$ with the coupling
weights. Replace $VK_{xb}$ by $E_{xb}V$ at cost at most $\sqrt{2e}$
by \eqref{eq:replace} and feasibility at each $z$. Replace
$VK_{z,f(z)}$ by $E_{z,f(z)}V$ at the same cost, summing the orthogonal
$x$-projections and using $\sum_f F_f\preceq I$. The new squared norm
counts $g(x)\ne f(x)$ and $g(z)=f(z)$ with weights $\tau(M^\ell_g F_f)$.
By \eqref{eq:two} with the points exchanged it is at most $s/2$.
Optimality gives $s\le s'+s/4$, hence $s/4\le4\sqrt{se}+8e$.
It follows that $s=O(e)$ and therefore $h=O(e)$.

\paragraph{Rounding on the original space.}
Assign abstention to a fixed polynomial. The resulting POVM $F$ has
$r=\E_x\Delta(M^x,F(x))\le s+h$, where $F(x)$ groups outcomes by
evaluation. Thus $\E_x b(F(x))\le2r$. Distinct polynomials disagree
on at least $1-d/q\ge1/2$ of the points by the polynomial identity
bound. Since $\tau(F_fF_{f'})\ge0$,
\[
 \E_x b(F(x))=\sum_{f\ne f'}\tau(F_fF_{f'})\Pr_x[f(x)\ne f'(x)]
 \ge b(F)/2 .
\]
Use the rank selection argument of~\cite{dLS22}. In a dilation
$F_f=V_0^*E_fV_0$ let $L$ project onto $D$ leading eigenvectors of
$\sum_f E_f V_0V_0^* E_f$, chosen within blocks also at ties.
Comparison with $V_0V_0^*$ gives $\tau(V_0^*LV_0)\ge\sum_f\tau(F_f^2)$.
Extend the polar factor of $LV_0$ to an isometry $V_1$ onto $L$. Then
$V_1^*V_0=\sqrt{V_0^*LV_0}\succeq V_0^*LV_0$ and
$\HS{V_1-V_0}^2\le2b(F)$. The effects $G_f=V_1^*E_fV_1$ are projective
since $L$ commutes with the blocks. Expanding the difference in the two
isometries and summing squares gives $\sum_f\HS{G_f-F_f}^2
\le4\HS{V_1-V_0}^2$. Thus $\Delta(G,F)=O(e)$, also after grouping.

Apply \eqref{eq:chain} along $G(x),F(x),M^x,B^x$, and along its first
three terms. This gives the desired prediction of Bob's answers, and
prediction of Alice's line evaluations by $G^{\tb}$, each with error
$O(\delta)$. The line and polynomial outcomes do not depend on the
hidden point given the line. Distinct restrictions disagree on at least
half the line, so whole-line error is also $O(\delta)$. Projectivity
gives exact agreement between $G$ and $G^{\tb}$.
\end{proof}

\subsection{Finding a predictable vector}\label{s:minimax}
\begin{proof}[Proof of Lemma~\ref{lem:predict}]
Suppose there is a sequence with $e\to0$ for which every unit vector
has prediction error at least $\beta$. Choose $\ve\to0$ with
$0<\ve<1$ and $e\le\ve^4$. All estimates are independent of dimension.
The proof compares the three positions in a product $W_iW_jW_k$.
A minimax argument will force each outer position to account for nearly
half the squared norm, while fourfold products force a positive
contribution from the middle.

\paragraph{Agreement checks.}
For a list $\sW=(W_i)$ write
\[
 m(\sW)=\sum_i\HS{W_i}^2,\quad d_0(\sW)=\sum_i d_0(W_i),\quad
 N(\sW)=\sup_{\|v\|=\|w\|=1}\sum_i|v^* W_iw|^2 .
\]
Assume both marginal sums $\sum_i W_iW_i^*$ and $\sum_i W_i^*W_i$
are at most $I$. In lists indexed by questions include the square roots
of sampling probabilities. Define
\[
 (C\sW)_{xai}=|\sX|^{-1/2}K_{xa}W_iK_{xa},\qquad
 (J\sW)_{xai}=|\sX|^{-1/2}K_{xa}W_i.
\]
The first map keeps agreement and preserves both inequalities, by
$K_{xa}^2\preceq I$ and $\sum_a K_{xa}^2=I$. The second is isometric.
We have
\begin{align}
 m(C\sW)&=m(\sW)-d_0(\sW),&
 N(C\sW)&\le(1-\beta)N(\sW),\label{eq:prodcheck}\\
 \HS{C\sW-J\sW}^2&\le d_0(\sW),&
 \sqrt{d_0(C\sW)}&\le\sqrt{d_0(\sW)/2}+O(\sqrt e).\label{eq:discheck}
\end{align}
Indeed the bound for $N$ follows by bounding the matrix coefficients
between unit vectors $v,w$ by
$N(\sW)\E_x\sum_a(v^*M^x_av)(w^*M^x_aw)
\le N(\sW)\E_x\max_a v^*M^x_av$.
This estimate needs no marginal bounds. For the distance use
$\tau(W_i^* M^x_a W_i K_{xa})\ge\tau(W_i^* M^x_a W_i M^x_a)$
in the cross term.

For the last inequality couple $x,z$ as in \eqref{eq:two}.
The left side is the norm of the list
$L_{ba}W_i L_{ca}^*$ with $b\ne c$, where $L_{ba}=VK_{zb}K_{xa}$.
Replace $L_{ba}$ by $\widetilde L_{ba}=E_{zb}E_{xa}V$ on both sides.
For either family $R$ we have $\sum_{a,b}R_{ba}^*R_{ba}=I$.
For any differences $D_{ba}$, dropping the inequality on $b,c$ and
allowing an independent second $a'$ gives
\[
 \sum_{i,a,b\ne c}\HS{D_{ba} W_i R_{ca}^*}^2
 \le\sum_{i,a,b}\HS{D_{ba} W_i}^2\le\sum_{a,b}\HS{D_{ba}}^2.
\]
Use $\widetilde L_{ba}-L_{ba}=E_{zb}Z_{xa}+Z_{zb}K_{xa}$.
Sum over $b$ for the first term and over $a$ for the second.
By \eqref{eq:replace} the cost is at most $2\sqrt{2e}$ on each side,
using the adjoint list for the right.
The corrected squared norm now sums $\HS{E_g VW_iV^*E_{g'}}^2$
over line polynomials agreeing at $x$ and differing at $z$, where
$E_g$ are coordinate projections. Conditional on $\ell,z$, \eqref{eq:two}
bounds it in expectation by half the mass differing at $z$ alone.
Its square root before the factor $1/\sqrt2$ is at most
$\sqrt{d_0(\sW)}+2\sqrt{2e}$ by the one-point replacement
$E_{zb}V\mapsto VK_{zb}$ on both sides. This proves \eqref{eq:discheck}.
In particular $d_0(C\sW)\le(3/4)d_0(\sW)+O(e)$.

\paragraph{A minimax choice of list.}
Let $\sE$ be the space of matrices with inner product $\tau(B^*C)$
and orthonormal Hermitian basis $(e_i)$. Adjoint conjugates coordinates.
Represent a list by its covariance $P=\sum_i|W_i\rangle\langle W_i|$
in these coordinates. For real symmetric $P\succeq0$ the columns of
$P^{1/2}$ form a Hermitian list with that covariance. Both marginals
depend linearly on $P$ and equal $A_P=\sum_{ij}P_{ij}e_i e_j$.
Thus $m(P)=\tau(A_P)$, $d_0(P)$ and each sum in $N(P)$ are linear,
while $N$ is convex.

Use real positive semidefinite pairs $p=(P,T)$ satisfying
\[
 A_P\preceq I,\qquad d_0(P)\le\ve^2,\qquad N(T)\le1 .
\]
This set is convex and compact. Indeed $\Tr P=m(P)\le1$, and summing
the bounds on coefficients over two orthonormal bases gives
$D\Tr T\le D^2$. A sufficiently small positive multiple of the identity
in both positions gives a positive definite feasible pair.
Let $\mu$ be the multiplication tensor in $\sE^{\otimes3}$,
whose $(i,j)$ entry is $e_i e_j$. We view it as a tensor
with two input indices and a matrix output. We use the induced
Hilbert norm on tensors, equivalently the square root of the sum
of squared normalized matrix norms over their input indices. For positive definite $p$
and feasible $q'=(Y,S)$ put
\[
 \Phi(q',p)=\sup_Z\{2\operatorname{Re}\ip{\mu}{Y_1 Z}
             -\ip Z{(Y_1P_2^{-1}+S_1T_2^{-1})Z}\}.
\]
Subscripts indicate index positions. Dropping the last penalty and
completing a square gives
\[
 0\le\Phi(q',p)\le\HS{Y_1^{1/2}P_2^{1/2}\mu}^2
 =\tau(A_Y A_P)\le1,
\]
by summing squared norms of products of Hermitian columns.

Write $W_i$ for the columns of $P^{1/2}$, $D_0=P^{-1/2}TP^{-1/2}$,
$D_j$ for this operator on position $j$, and
$t_l=(W_{i_1}\cdots W_{i_l})_{i_1,\ldots,i_l}$.
At $q'=p$ change variables to $z=P_1^{1/2}P_2^{-1/2}Z$.
The linear term becomes $2\operatorname{Re}\ip{t_2}z$ and the
penalty is $\ip z{(I+D_1D_2^{-1})z}$. Therefore
\[
 \Phi(p,p)=\ip{t_2}{\frac{D_2}{D_1+D_2}t_2}
          =\tfrac12\tau(A_P^2).
\]
Reversal and adjoint fix $t_2$ and interchange the complementary
fractions since $D_0$ is real. These fractions use commuting positions.

We claim that a single positive definite $p$ satisfies, for all $q'$,
\begin{equation}\label{eq:minimax}
 \Phi(q',p)\ge\tfrac12\tau(A_Y A_P)+\ve^{-1}(m(Y)-m(P))-O(\ve).
\end{equation}
Subtract the two explicit terms on the right from $\Phi$ and call the
result $f(q',p)$. It is convex in $q'$ as a supremum of affine functions.
It is concave in $p$ since the penalties are jointly convex in the
tensor and corresponding matrix. For instance
\[
 \ip Z{Y_1P_2^{-1}Z}
 =\sup_U\{2\operatorname{Re}\ip U{Y_1^{1/2}Z}-\ip U{P_2U}\}.
\]
Combine candidate tensors along with their parameters before taking the
supremum. Contract the domain toward a fixed positive definite pair
$p_*$ by mapping $p'$ to $(1-\ve^2)p'+\ve^2p_*$. On this compact convex
set $f$ is continuous. Minimax gives $\max_p\min_{q'} f(q',p)
=\min_{q'}\max_p f(q',p)\ge0$ since $f(p,p)=0$.
For an original $q'$ use convexity at its contracted image and
$f(p_*,p)\le1+\ve^{-1}$. This proves \eqref{eq:minimax}. Taking
$Y$ from the singleton list $I$ and $S=0$, feasible since $e\le\ve^4$,
gives $m=m(P)\ge1-O(\ve)$.

\paragraph{Products followed by checks.}
Fix this $p$ and put $A=A_P$, $B=(A+\ve^2 I)^{-1/2}$,
$U_{ij}=W_i B W_j$. The insertion of $B$ limits the loss of mass
before multiplication by $\ve^{-1}$ in \eqref{eq:minimax}.
Both marginals are $\sum_iW_i BABW_i\preceq A$. The mass is
$\tau(BABA)=m-\ve^2\tau(BAB)\ge m-\ve^2$. Moreover
\begin{equation}\label{eq:abs}
 d_0(U)\le2(d_0(P)+\ve^2 e).
\end{equation}
Indeed, in the block row $G=[\,W_1\ \cdots\ W_{\dim\sE}\mid\ve I\,]$
the list $U$ occurs in $|G|=G^*BG$, as seen by squaring.
At fixed $x$ lift each block $L$ to $V_xLV_x^*$ by the isometry
$V_xv=(K_{xa}v)_a$. Denote the lift by a hat. For repeated coordinate
projections $\Pi_a$ on the two block sums, counting off-diagonal
blocks twice gives
\[
 \sum_{L\ {\rm block\ of}\ G}d_0(L)=
 \tfrac12\E_x\sum_a\HS{\Pi_a^{\rm out}\widehat G-\widehat G\Pi_a^{\rm in}}^2 .
\]
Isometric lifting gives $|\widehat G|=\widehat{|G|}$. In the eigenbasis
of a Hermitian matrix, taking its absolute value can only decrease the
norm of its commutator with a projection since $||a|-|b||\le|a-b|$.
Apply this to the Hermitian dilation with off-diagonal blocks
$\widehat G,\widehat G^*$ and projection $\Pi_a^{\rm out}\oplus\Pi_a^{\rm in}$.
The two original contributions are equal. Retaining only the
$|\widehat G|$ block proves \eqref{eq:abs}.

Choose $r=O_\beta(\log(1/\ve))$ tending to infinity with
$2\ve^{-2}(1-\beta)^r\le1$. Write $U'_{ijh}$ for the entries of
$C^rU$, including the weighted history $h$. Let $H$ have columns the
coordinates of $(U'_{ijh})^*$ and take
\[
 Y=HH^*,\qquad S=H(D_1+D_2)H^* .
\]
The two covariances are real since conjugation swaps $i,j$ and the
sum $D_1+D_2$ is invariant under this swap. By \eqref{eq:discheck}
and \eqref{eq:abs}, $d_0(C^jU)\le O(\ve^2)(3/4)^j+O(e)$.
Thus eventually $d_0(Y)\le\ve^2$, $A_Y\preceq I$ and
$m(Y)\ge m-O(\ve^2+re)=m-O(\ve^2)$.
Mixing one index of $\sW$ by $D_0^{1/2}$ gives
$L_k=\sum_i(D_0^{1/2})_{ik}W_i$ of covariance $T$. For unit $v,w$,
\[
 \sum_{k,j}|v^*L_k BW_jw|^2\le\sum_j\|BW_jw\|^2\le\ve^{-2}
\]
by $N(T)\le1$ and the marginal bound. Mixing the other index gives
the adjoint list. The checks commute with mixing and adjoint. The two
checked lists together have covariance $S$. By \eqref{eq:prodcheck},
$N(S)\le2\ve^{-2}(1-\beta)^r\le1$. This proves feasibility.

\paragraph{The outer positions.}
In $\Phi(q',p)$ set $z'=(H^*\otimes P^{-1/2})Z$ and
$t'=(H^*\otimes P^{1/2})\mu$ on the input positions. The entries of
$t'$ are $U'_{ijh} W_k$. The penalty becomes
$\ip{z'}{(I+(D_1+D_2)D_3^{-1})z'}$, leaving $h$ untouched.
Allowing all $z'$ and completing the square gives
\[
 \Phi(q',p)\le\ip{t'}{\frac{D_3}{D_1+D_2+D_3}t'},
 \qquad \HS{t'}^2=\tau(A_Y A).
\]
By \eqref{eq:minimax} the expression on the right is at least
$\HS{t'}^2/2-O(\ve)$. To remove the intermediate checks, first note
\[
 \HS{U-t_2}=\HS{\sqrt A(B-I)\sqrt A}
 \le\HS{I-\sqrt{A+\ve^2I}}\le\sqrt{1-m}+\ve .
\]
Use $\|\sqrt A B\|_{\op}\le1$ and the scalar square-root inequalities
on $[0,1]$. Replacing the checks by $J$ costs at most
$\sum_{j<r}\sqrt{d_0(C^jU)}=O(\sqrt r\,\ve)$ by telescoping.
Appending $\sW$ on the right is contractive by the marginal bound and
commutes with $J$ up to index order. Thus $\HS{t'-J^rt_3}=o(1)$.
The isometry intertwines the $D_j$, so the last fraction has
expectation at least $\HS{t_3}^2/2-o(1)$ on $t_3$. Reversal and
adjoint give the same result for the first fraction. Since all three
sum to $I$,
\begin{equation}\label{eq:middle}
 \ip{t_3}{\frac{D_2}{D_1+D_2+D_3}t_3}=o(1).
\end{equation}

\paragraph{The middle position.}
For positive $a,b,c,d'$,
\[
 \frac b{a+b+c}+\frac c{b+c+d'}
 \ge\frac{b+c}{a+b+c+d'}\ge\frac b{a+b}\frac c{c+d'}.
\]
The middle expression is a weighted average of the two factors on the
right. Apply this inequality to the four positions of $t_4$.
Prepending or appending $\sW$ is contractive and commutes with the
square root of the fraction on the other three positions. Thus the
left side has expectation $o(1)$ by \eqref{eq:middle}.
Put $F=D_2/(D_1+D_2)$ on two positions, $V=\sqrt F\,t_2$ and
$L=\sum_{ij}V_{ij}^*V_{ij}$. Reversal and adjoint give
$(\sqrt{I-F}\,t_2)_{ij}=V_{ji}^*$ and $\tau(L)=\HS{t_2}^2/2$.
The right side has expectation
\[
 \sum_{i,j,k,l}\HS{V_{ij}V_{lk}^*}^2
 =\tau(L^2)\ge\tau(L)^2=\HS{t_2}^4/4 .
\]
But $\HS{t_2}^2=\tau(A^2)\ge m^2\to1$, a contradiction.
\end{proof}

\section{From the Halting Problem to Binary Linear Systems}\label{s:algebra}

We now isolate the algebraic part of the reduction. For a $D$-dimensional matrix algebra we write $\tau=\Tr/D$ and
$\HS A^2=\tau(A^*A)$. A reflection is a self-adjoint unitary.
For an assignment $Z$ of reflections to the
variables of a binary system, define the error of row $i$ with ordered
variables $(j_1,j_2,j_3)$ and right-hand side $b_i$ by
\begin{equation}\label{eq:defect}
 \df_i(Z)=\HS{Z_{j_1}Z_{j_2}Z_{j_3}-(-1)^{b_i}I}^2
 +\sum_{1\le u<v\le3}\HS{Z_{j_u}Z_{j_v}-Z_{j_v}Z_{j_u}}^2 .
\end{equation}
A zero-error assignment satisfies the equations and every required
commutation relation. We need a lower bound on the average error
in the absence of a halting computation.

\begin{theorem}[A uniform gap for operator solutions]\label{thm:operators}
In deterministic polynomial time, given $(M,x)$ one can list a nonempty
system of binary equations in three distinct variables per row such that
\begin{enumerate}
\item if $M$ halts on $x$, the system has a finite-dimensional operator
solution,
\item otherwise, in every finite dimension and for every assignment of
reflections, $\E_i\df_i(Z)\ge\delta_{\rm op}$ for an absolute
$\delta_{\rm op}>0$, with $i$ uniform over row occurrences.
\end{enumerate}
\end{theorem}

The intermediate object is a group presentation $\langle S\mid\sR\rangle$.
A relator $r\in\sR$ is a word required to evaluate to the identity.
For a tuple $U$ of unitaries indexed by $S$, substitute adjoints for inverse
letters and write $r(U)$ for the resulting product. We use group
commutators $[A,B]=ABA^{-1}B^{-1}$.

\begin{proposition}[Uniform mean defect]\label{prop:gap}
There is a deterministic polynomial-time construction of a presentation
with relators of length at most five, a full-support rational law $\nu$
on the relators and a generator $W$ with the following properties.
If $M$ halts on $x$, some finite quotient has $W\ne1$.
Otherwise every finite-dimensional unitary tuple satisfies
\[
 \HS{U_W-I}\ge\tfrac12\quad\Longrightarrow\quad
 D_\nu(U):=\E_{r\sim\nu}\HS{r(U)-I}^2\ge\delta
\]
for an absolute $\delta>0$.
\end{proposition}

The condition on $W$ excludes the assignment sending everything to the
identity. Sections~\ref{s:tiles} and~\ref{s:presentation} construct the
presentation and its finite quotient in the halting case.
Section~\ref{s:addition} supplies the relations that enforce addition. The main difficulty in the converse is that both
the input and the dimension can vary along a sequence with vanishing
mean error. Section~\ref{s:limit} obtains exact relations in a limit.
Sections~\ref{s:spectral} and~\ref{s:witness} use them to recover
a finite witness for one of the inputs.
Section~\ref{s:rows} then proves \Cref{thm:operators} from
Proposition~\ref{prop:gap}. Readers interested in the verifier can proceed
directly from \Cref{thm:operators} to Section~\ref{s:protocol}.

\subsection{Encoding a computation in a finite algebra}\label{s:tiles}
All algebras are unital associative $\F_2$-algebras and homomorphisms
preserve the unit. We construct a free algebra $A$ and polynomials
$g_1,\ldots,g_m,w$ of degree at most two such that $M$ halts on $x$
if and only if some homomorphism $\varphi$ from $A$ to a finite algebra
satisfies
\begin{equation}\label{eq:witness}
 \varphi(g_j)=0\quad(1\le j\le m),\qquad \varphi(w)\ne0.
\end{equation}

\paragraph{A periodic computation with a marked corner.}
We give the details of the tiling reduction~\cite{LW08} to control its
size. For description length $n$, use a one-sided, single-tape machine
on blank input. A chain of $O(n+1)$ states writes the description and
input for a fixed universal simulator. Upon halting it returns to the
permanently marked leftmost cell and enters an absorbing accepting
state. Numbering the states costs $O((n+1)\log(n+2))$ bits.

On $\Z^2$ use two binary tracks constant along columns and rows,
respectively, to designate separator columns and rows. Forbid adjacent
parallel separators and mark their intersections as corners. Two
independent periods generate a finite-index lattice containing a
positive multiple of each coordinate vector. Thus a periodic tiling
containing a corner has rectangles of positive finite width and height.
In the interior record a tape symbol and, when present, the head state.
Time runs upwards. At the bottom require a blank tape with the head in
the initial state at the marked first cell. Update each cell from its
three lower neighbors, forbid moves onto separators, and require the
accepting head at the first cell directly below the upper separator.
Induction from the bottom gives exactly one head in every row. Conversely
a halting computation fits in a sufficiently large rectangle that can
be repeated with its separators.

Turn these local conditions into nearest-neighbor rules by taking as
tiles the fixed-size square windows passing every check centered at
their middle cell. Adjacent windows must agree on their overlap.
The centers reconstruct the underlying symbols since the windows
containing any given site are connected through overlaps. Designate tiles
with a corner at their center. Window size is constant, so enumerating
tiles and forbidden ordered pairs costs polynomial time.

\paragraph{Enforcing commutation at all sites.}
Let $F_j$ be the forbidden pairs in positive direction $j=1,2$.
In a presented algebra take an idempotent $e$ and set $b=1-e$.
In the corner with unit $b$ take commuting units $s_1,s_2$ and their
specified inverses. Introduce $v=bve$ and $u_i=eu_i b$ for each tile $i$,
with the same $v$ for all tiles. Denote the unital algebra generated by
these elements, $e$, the $s_j$ and their inverses by $R_0$.
Add commuting units $T_1,T_2$ with inverses. Conjugation by $T_j$
fixes the listed generators of $R_0$ except that $T_jvT_j^{-1}=s_jv$.
The inverse conjugation sends $v$ to $s_j^{-1}v$, so $T_j$ normalizes
$R_0$. Finally require orthogonal idempotents $Q_i$ summing to $1$
and commuting with the generators of $R_0$, and impose
\[
 eQ_i=u_i v,\qquad
 (eQ_i)(eT_jQ_kT_j^{-1})=0\quad((i,k)\in F_j),\qquad
 w=\sum_{i\ {\rm designated}} eQ_i .
\]
For $a\in\Z^2$ write $T^a=T_1^{a_1}T_2^{a_2}$ and similarly $s^a$
with $s^0=b$. The two expressions
\[
 q_{i,a}=eT^a Q_i T^{-a}=u_i s^a v
\]
show, respectively, that $q_{i,a}$ commutes with $eR_0e$ and belongs
to it. Hence these idempotents commute across all sites. At each site
they are orthogonal and sum to $e$.

\paragraph{Recovering a tiling.}
In a finite image with $w\ne0$, the commuting idempotents generate a
finite Boolean ring with unit $e$. Choose a minimal nonzero idempotent
$d$ with $dw=d$. Then each $d q_{i,a}$ is zero or $d$, and exactly one
is $d$ for each $a$. Choose its tile. At the origin the tile is designated.
Conjugating the forbidden products by $T^a$ and multiplying by $d$
rules out every forbidden pair. The finite orders of $T_1,T_2$ give
the two periods.

\paragraph{Realizing a tiling.}
Conversely let $\sigma$ be a tiling on a finite quotient $X$ of $\Z^2$
by its period lattice, with coordinate steps $h_j$ and a designated
tile. Use the endomorphisms of
$\bigoplus_{a\in X}(\F_2\oplus\F_2^X)$.
On summand $a$, let $e$ project to the first coordinate, let $s_j$
translate $\delta_c$ to $\delta_{c+h_j}$ on the second, and put
$v(1)=\delta_a$, $u_i(\delta_c)=\mathbf1_{\sigma(c)=i}$. These maps
are zero on complementary source coordinates. Take $Q_i$ scalar
$\mathbf1_{\sigma(a)=i}$ on the summand, and let $T_j$ carry it
identically to summand $a-h_j$. Then $T_jvT_j^{-1}(1)=\delta_{a+h_j}$,
$eQ_i=u_iv$ and $T_jQ_kT_j^{-1}$ reads the neighboring tile.
The relations hold and $w\ne0$.

\paragraph{Quadratic presentation.}
Use a separate variable for each specified inverse and impose both
inverse identities, with unit $b$ in the corner. Write each support
condition $x=fxg$ as $fx=x=xg$ for $f,g\in\{e,b\}$, including the
conditions on the corner inverses. For each listed generator $x$ of
$R_0$ other than $v$, impose $T_jx=xT_j$. Introduce $a_j,p_i,h_{ij}$ and impose
\[
 a_j=s_jv,\qquad T_jv=a_jT_j,\qquad
 p_i=eQ_i=u_iv,\qquad h_{ij}=p_iT_j .
\]
Replace each forbidden product equation by $h_{ij}Q_k=0$ for
$(i,k)\in F_j$. Indeed, $p_i e=p_i$ since $Q_i$ commutes with $e$,
so $(eQ_i)(eT_jQ_kT_j^{-1})=h_{ij}Q_kT_j^{-1}$ and $T_j$ is invertible.
Set $w=\sum_{i\ {\rm designated}}p_i$. Every original solution extends
uniquely, and every solution of the quadratic system restricts to an
original solution with the same value of $w$.\par

Let $A$ be the free algebra on all these variables and write the
equations as $g_\ell=0$. Each $g_\ell$ has degree at most two and $w$
is linear. For $T$ tiles we use $3T+2$ auxiliary variables and
$O((T+1)^2)$ terms in total. In the arithmetic circuits for the
$g_\ell$ and $w$, form the monomials before adding them so that every
gate has degree at most two.\par

\paragraph{Optimality of the degree bound.}
If $g_1,\ldots,g_m,w$ were all affine linear, any solution in a finite
algebra would yield one in $\F_2$. Choose an $\F_2$-linear functional
taking both the unit and the value of $w$ to $1$. Such a functional
exists since these two nonzero vectors are equal or linearly independent.
Applying it to each variable preserves the equations and gives $w=1$.
Gaussian elimination would then decide the halting problem.\par

\subsection{Constructing the group presentation}\label{s:presentation}
Let $V_1,V_2\subset A$ be the spans of words of length at most $2$ and $4$,
respectively, including $1$. Put $V_R=\Span\{g_j\}\subset V_1$ before
taking a quotient. Bases and the product $V_1\times V_1\to V_2$ are
computable in polynomial time by listing words and binary elimination.

\paragraph{Sampling coefficients.}
Call a law $p$-detecting if every nonzero binary linear functional is
one with probability at least $p$. In dimension $d>0$, take the least
power of two $Q\ge2d$, uniform $t\in\F_Q$ and an independent uniform
binary linear functional $\lambda$ on $\F_Q$. Use the vector
\[
 (\lambda(1),\lambda(t),\ldots,\lambda(t^{d-1})).
\]
A nonzero linear functional gives $\lambda(P(t))$ with $P$ nonzero
of degree below $d$. With probability at least $1/2$ its argument is
nonzero, giving a fair bit. This $1/4$-detecting distribution uses
at most $Q^2$ choices. In dimension zero use the point mass at zero.

Use these laws $\mu_1,\mu_R$ on $V_1,V_R$. Let $\mu_2$ be the law
of $ab$ for independent $a,b\sim\mu_1$. Every word of length at most
four splits into two words of length at most two each. Thus for nonzero $\ell$
on $V_2$, some $b_0$ has $\ell(\cdot\,b_0)\ne0$. With probability at
least $1/4$ over $a$, $\ell(ab_0)=1$. For such $a$ another application
of detection in $b$ gives probability at least $1/4$. Thus $\mu_2$
is $1/16$-detecting.

\paragraph{Five families of short words.}
Use ordered index blocks $I,J,\{*\}$ of sizes $r=10^{12},6,1$.
Allow distinct indices $(i,j)$ in the same block or directed from an
earlier to a later block. The intended value of $t_{ij}(a)$ is
$1+aE_{ij}$. Introduce only the labels used below. Put
$z_i(a)=t_{i*}(a)$ for $i\in I$ and $W=z_1(w)$.
Choose a uniform family and a uniform index pattern within the family,
then the specified coefficients. An identity $U=V$ contributes $UV^{-1}$.
\begin{enumerate}
\item Require $t_{12}(c)=1$ for $c\sim\mu_R$.
\item For $\Lambda=\mathrm{SL}_r(\F_2)$ introduce $\lambda_g$ for each
$g\in\Lambda$. Include its full table $\lambda_g\lambda_h=\lambda_{gh}$
and identify $\lambda_{1+E_{ij}}=t_{ij}(1)$ for distinct $i,j\in I$.
\item For compatible pairs $(i,j),(k,l)$, meaning $i\ne l$ and $j\ne k$,
require $[t_{ij}(a),t_{kl}(b)]=1$ for independent $a,b\sim\mu_2$.
\item For allowed chains on three distinct indices require
$[t_{ij}(a),t_{jk}(b)]=t_{ik}(ab)$ for independent $a,b\sim\mu_1$.
\item For every permutation $\sigma$ of $I$ extended by the identity
elsewhere and every allowed pair, require
$\lambda_\sigma t_{ij}(a)\lambda_\sigma^{-1}=t_{\sigma i,\sigma j}(a)$
for $a\sim\mu_1$. Permutation matrices have determinant one over $\F_2$.
\end{enumerate}
There are a fixed number of patterns independent of the input.
Even the full table in the second family has constant size.

\paragraph{Weighting the tests for addition.}
For each pair list its occurring coefficients, adjoining $1$ everywhere
and $w$ at $(1,*)$. Weight each coefficient by its expected number of
occurrences at that pair in a sampled word, including inverse letters.
Normalize and mix equally with the uniform law on the adjoined labels.
The commutation family uses every pair. Apply Lemma~\ref{lem:list} below to
$V_2$ with this list and law, identifying its designated generators with
the corresponding $t_{ij}(a)$ and keeping all auxiliary generators
separate. Allocate half the mass to the five families together and
half to these additive presentations, uniformly over pairs. Discard
zero-weight tests. The maximum word length is five.

\paragraph{Completeness for the presentation.}
On a halting input, evaluate each label as $1+\varphi(a)E_{ij}$ using
\eqref{eq:witness}, also for auxiliary labels. For $\lambda_g$ use $g$
on the first block and identity elsewhere. Elementary matrix multiplication
verifies all families, and $\varphi(V_R)=0$. The image is finite and
$1+\varphi(w)E_{1*}\ne1$, establishing the first part of Proposition~\ref{prop:gap}.

\subsection{Testing addition with polynomially many relations}\label{s:addition}
Adding basis elements one at a time accumulates error along long sums.
Instead we regard all prescribed evaluations of a linear functional as
a codeword. We first recover one measurement of a string, then test that
it belongs to the code, and finally turn each comparison into a short
relator. The use of codes to build stable presentations is related to
Chapman, Vidick and Yuen~\cite{CVY26}. Here the error must be controlled
under a prescribed distribution on an arbitrary list of elements.
\subsubsection{Reading a string with prescribed weights}

Consider games in which each question \(i\) has a binary vector space
\(V_i\) of answers. Each test samples questions \(i,j\) and linear maps
\(L:V_i\to W,\ R:V_j\to W\) to a common binary space, and compares
the images of the answers. The players see only their own questions.

\begin{lemma}[Reading one string]\label{lem:string}
Fix a positive integer $k$ and a rational law $\xi$ on $[k]$.
In polynomial time one can construct a game of this form with
polynomially many questions and tests,
\(\dim V_i,\dim W=O(\log(k+1))\), and \(k\) designated bit questions for Bob.
Every \(a\in\F_2^k\) gives perfect answers linear in \(a\), with designated
answers \(a_i\). For any maximally entangled strategy with rejection probability \(e\),
Alice has a projective measurement with outcome \(A\in\F_2^k\) on her
original space satisfying \(\E_{i\sim\xi}\Pr[A_i\ne B_i]=O(e)\)
against Bob's original bit answers \(B_i\). The transpose on Bob's side
returns the identical string with certainty.
\end{lemma}

\begin{proof}
Put \(n=\max\{16,k\}\), \(h=\lceil\log_2 n\rceil\),
\(m=\lceil\log_h n\rceil\), \(d=m(h-1)\),
\(s=\lceil\log_2(d+1)\rceil\), and \(b=s2^{s-1}\ge d\).
Take the least power of two \(q\ge\max\{h,8(m+s+1)(b+1)^2\}\) as allowed by \eqref{eq:field}.
Place the \(k\) bits at distinct locations \(x_i\) of a product grid
of side \(h\) in \(\mathbb F_q^m\) and fill unused locations by zero.
Interpolation in each variable gives a polynomial \(F\) of total degree
at most \(d\), linear in the bits. Fix a binary linear functional
\(\lambda:\mathbb F_q\to\F_2\) with \(\lambda(1)=1\).

An outer question \(j\) specifies a map \(c_j:\mathbb F_q\to\mathbb F_q^m\).
With equal probabilities use a uniform affine line with a fixed
parametrization, or choose \(i\sim\xi\) and uniform
\(v\in\mathbb F_q^m\) and use \(c_j(t)=x_i+tv\). In the second case
\(j\) includes \(i,v\). To shorten the answer, set
\(\phi(t)=(t,t^2,\ldots,t^{2^{s-1}})\).
Writing each exponent in binary gives
\(F(c_j(t))=U_j(\phi(t))\) for an \(s\)-variate polynomial \(U_j\)
of total degree at most \(s\), linear in the bits. Conversely, every
polynomial of this total degree restricts along \(\phi\) to degree
at most \(b\).

Bob's questions are inner points \((j,y)\), outer points \(x\), and
designated bits \(i\), with intended answers \(U_j(y),F(x),a_i\).
After sampling \(j\), choose one of the following with equal probabilities.
\begin{enumerate}
\item Run the uniform degree-\(s\) line test in \(\mathbb F_q^s\)
with label \(j\) on both sides, using Bob's inner points.
\item On an ordinary line choose \(t\) uniformly. For \(c_j(t)=x_i+tv\)
choose \(t=0\) or uniform \(t\ne0\) with equal probabilities.
Choose independent uniform \(z\in\mathbb F_q^s\). Alice receives
\((j,t,z)\) and returns a univariate \(H\) of degree at most \(s\),
intended to be \(U_j(\phi(t)+Tz)\) in the variable \(T\).
With probability \(1/2\) compare \(H(u)\) at a hidden uniform
\(u\ne0\) with Bob's inner answer at \((j,\phi(t)+uz)\).
Otherwise compare \(H(0)\) with Bob's outer answer at \(c_j(t)\),
except that for the second type at \(t=0\) compare \(\lambda(H(0))\)
with Bob's bit \(i\).
\end{enumerate}
All comparisons are binary linear since the field has characteristic
two. The specified answers always pass. Interpolation and restriction
on basis strings compute the honest linear maps. The label includes
the branch, even when $v=0$, and Bob sees the same inner point name
in both tests.
The size bounds follow from \(q=\operatorname{polylog}(n)\) and
\((m+s)\log q=O(\log n)\). In particular, Alice can specify each inner univariate polynomial using \((s+1)\log_2 q=O(\log n)\) bits.

Apply the strengthened version of Theorem~\ref{thm:total_degree} in Section~\ref{s:degree} separately at each \(j\) in the first
test to obtain polynomial measurements \(P_j,Q_j\) on Alice and Bob, related by transposition.
All their errors average to \(O(e)\).
In the second test, \(y=\phi(t)+uz\) is uniform given \(j,t,u\).
Compare the alternating sequence
\[
 H(u),\qquad B_{j,y},\qquad P_j(y),\qquad Q_j(y),
\]
where \(B_{j,y}\) denotes the inner answer. By the measurement distance
inequality~\eqref{eq:chain} the endpoint error is \(O(e)\).
Here and below the same estimate holds after conditioning on any of
the constantly many cases of the test with constant probability.
Given \(j,t,z\), the two endpoint polynomials are sampled independently
of \(u\). Distinct polynomials disagree at least half the time on
nonzero parameters. Thus \(H(T)=Q_j(\phi(t)+Tz)\) except with
probability \(O(e)\). Comparing \(P_j(\phi(t)),Q_j(\phi(t)),H(0)\)
and Bob's outer answer gives endpoint error \(O(e)\), also for the
bit comparison after applying \(\lambda\) to the first three outcomes.

On ordinary lines this is the uniform outer line test of degree \(b\)
with Alice's answer \(P_j\circ\phi\). Decode once more to obtain
\(P,Q\) on Alice and Bob. For the second type and \(t\ne0\),
\(c_j(t)\) is uniform after averaging over \(v\). Compare
\[
 P_j(\phi(t)),\qquad B_{c_j(t)},\qquad P(c_j(t)),\qquad Q(c_j(t)),
\]
using Bob's outer answer in the second position. The error is \(O(e)\).
Given \(j\), the endpoint polynomials are independent of \(t\), so
root counting again gives \(P_j\circ\phi=Q\circ c_j\) except with
probability \(O(e)\). We may now evaluate at the omitted point \(0\).
The sequence
\(\lambda(P(x_i)),\lambda(Q(x_i)),\lambda(P_j(\phi(0))),B_i\)
has endpoint error \(O(e)\). Grouping the outcomes of \(P\) by the
string \((\lambda(P(x_i)))_{i=1}^k\) proves the lemma.
\end{proof}

\subsubsection{Testing membership in a linear code}\label{s:code}
The string recovered above need not be the evaluation table of a
linear functional. We next enforce this condition at a cost independent
of the number of evaluations.

\begin{lemma}[A prescribed list of elements]\label{lem:list}
Let $V$ be a finite-dimensional binary vector space given in coordinates.
Given $v_1,\ldots,v_N\in V$ and a rational probability distribution $\mu$
on $[N]$, one can construct in polynomial time a presentation of the additive
group of $V$, with designated generators $s_j$ for $v_j$, words of length
at most four and a rational law $\nu$ of full support on the words.
For every tuple of $D$-dimensional unitaries $U$ there is a representation
$\pi:V\to U(D)$ satisfying
\[
 \E_{j\sim\mu}\HS{U_{s_j}-\pi(v_j)}^2
 \le C_1\E_{r\sim\nu}\HS{r(U)-I}^2
\]
for an absolute constant $C_1$. The construction specifies the vector
represented by every auxiliary generator.
\end{lemma}

\begin{proof}
We first describe a classical test, then show how to perform it with two
players, and finally write the comparisons as group relations.

\paragraph{A classical test with an auxiliary string.}
For any binary linear code $C\subseteq\F_2^N$ write
$\Delta_\mu(x,C)=\min_{y\in C}\Pr_{j\sim\mu}[x_j\ne y_j]$.
We construct tests on a string $x$ and an auxiliary string $z$.
Test $r$ reads a list $w_r$ of bits of $(x,z)$, possibly with
repetitions, and checks membership in a linear subspace $S_r$.
Each $x\in C$ admits a perfect proof $z$ depending linearly on $x$.
For all $x,z$ we require
\begin{equation}\label{eq:view}
 \E_r\Delta(w_r,S_r)\ge c\,\Delta_\mu(x,C),
\end{equation}
where $\Delta$ is ordinary relative Hamming distance and $c>0$ is
absolute. We first allow lists of polylogarithmic length.

Write $C=\ker A$ with at most $N$ rows. Put $n=\max\{16,N\}$,
$h=\lceil\log_2 n\rceil$, $m=\lceil\log_h n\rceil$ and
\[
 d=3m(h-1)+m+1,\quad L=m(h+1)+4,\quad
 q=2^{\lceil\log_2\max\{8(L+1)(d+1),\,8(2m+2)(d+1)^2\}\rceil}.
\]
Choose $H\subset F=\F_q$ of size $h$. Pad $A$ by zeros to index
both rows and columns by $H^m$ and interpolate to obtain
$\widetilde A(i,j)$ of individual degrees below $h$. Let $j_a$ be the
column of bit $a$. The proof is a table on $F^{1+2m}$, with each
field symbol encoded by its $q$ binary linear functionals. These
Hadamard codewords have relative distance $1/2$.

The intended table is a polynomial $Q$ of total degree at most $d$.
At distinct tags $\gamma_X,\gamma_0,\ldots,\gamma_m$, read
$X(j)=Q(\gamma_X,0,j)$ and $P_t(i,j)=Q(\gamma_t,i,j)$.
We want to check the identities
\begin{equation}\label{eq:partial}
 \begin{aligned}
 P_0(i,j)&=\widetilde A(i,j)X(j),& P_m(i,j)&=0,\\
 P_t(i,j)&=\sum_{a\in H}P_{t-1}(i,j[t\leftarrow a])
 &&(1\le t\le m).
 \end{aligned}
\end{equation}
Here $j[t\leftarrow a]$ replaces coordinate $t$ by $a$.
For a codeword, interpolate its zero-padded table to get $X$,
compute the partial sums, and interpolate the slices in the tag,
using $X$ independently of $i$ on its slice. The product has total
degree at most $3m(h-1)$, substitutions do not increase the degree,
and the tag costs at most $m+1$ more. The last sum is independent of
$j$ and has individual degrees below $h$ in $i$. It vanishes on the
row grid by $Ax=0$, hence everywhere. All operations are linear in $x$.

Choose one of three tests uniformly.
\begin{enumerate}
\item Read a uniform line of the table and require the encoded evaluations
of a univariate polynomial of degree at most $d$.
\item At independent uniform $i,j\in F^m$, check \eqref{eq:partial}.
\item Sample $a\sim\mu$ and check $x_a=\lambda(X(j_a))$, where
$\lambda:F\to\F_2$ is linear and $\lambda(1)=1$.
\end{enumerate}
The last two tests may request locations that are very rare under the
uniform distribution. To read them, join the requested locations
$z_1,\ldots,z_l$ by a random polynomial curve. We have $l\le L$
since the sum check uses at most $1+(m+1)+mh$ locations.
For distinct $\alpha_1,\ldots,\alpha_l$ interpolate a vector polynomial
$p_0$ of degree below $l$ through $(\alpha_b,z_b)$. With uniform
$v\in F^{1+2m}$ set
\[
 p(T)=p_0(T)+v\prod_{b=1}^l(T-\alpha_b).
\]
Read the encoded symbols at $p(t)$ for all $t\notin\{\alpha_b\}$.
Require the encoding of a polynomial of degree at most $ld$ whose
values at the omitted parameters satisfy the check. In the third test
repeat the bit $x_a$ once per queried proof bit, requiring all copies
to equal the prescribed bit. The valid lists form linear spaces
computable by elimination. The honest polynomial is $Q\circ p$.

Let $e$ denote the left side of \eqref{eq:view}. Decode each symbol
to its nearest Hadamard codeword. Against a nearest legal line answer
the decoded symbols disagree at rate at most $12e$, since each wrong
symbol costs at least $1/4$ of a block. The mean distance to a nearest
Hadamard codeword is at most $3e$, using the legal line as a candidate.
By Section~\ref{s:classical} a polynomial $Q$ of degree at most $d$
agrees with the decoded table up to distance $12R_{\rm cl}e$.
The binary table is therefore $O(e)$-close to its encoding. Each
$p(t)$ at a queried parameter is uniform even conditional on all
requested locations. Replacing the table by this encoding changes
the expected distance in either curve test by $O(e)$.

Distinct degree-$ld$ polynomials differ on at least
$(1-ld/(q-l))/2\ge1/4$ of the queried encoded bits. A failed identity
in \eqref{eq:partial} has a nonzero difference of degree at most $2d$,
detected with probability at least $1-2d/q$. On detection any legal
curve answer differs from the corrected table on at least a quarter
of its bits. Thus for sufficiently small $e$ all identities hold.
Expanding the sums yields
\[
 0=P_m(i,j)=\sum_{b\in H^m}\widetilde A(i,b)X(b).
\]
Restricting to the row grid and using the zero columns gives
$A(X(j_a))_{a=1}^N=0$ over $F$. Since $A$ is binary,
$y=(\lambda(X(j_a)))_a\in C$. When $x_a\ne y_a$ the corrected third
list has distance at least $1/8$ from validity, either in the repeated
bit or in the curve. Thus $\Delta_\mu(x,C)=O(e)$. For larger $e$ the
trivial upper bound one gives the same conclusion.

The proof and test lists have size $q^{O(m)}=\poly(n)$, with
$O(q^2)$ bits per test. Apply this construction once more to each
$S_r$ with uniform weights on its slots, using a separate proof
for each outer test. Sample the outer test and then an inner test.
The two inequalities \eqref{eq:view} compose with constant $c^2$,
and so do the linear honest proofs. The final lists have length
$(\log\log n)^{O(1)}=O(\log n)$. The sampling weights have polynomial
bit length, since we multiply a bounded number of rational weights
and sum over polynomially many choices.

\paragraph{One measurement of a codeword.}
Use Lemma~\ref{lem:string} on the input and all proof bits, with $\xi$ the
equal mixture of $\mu$ on input bits and the law of a uniform slot in
a sampled final list. With probability $1/2$ play that game.
Otherwise Alice receives $r$ and reports a legal list in $S_r$,
specified in a basis. Bob receives the name of a uniform bit of this
list and must agree. His bit questions are identical in the two games.

If the total loss is $\delta$, the first game yields transposed
measurements $P,Q$ of the whole string with error $O(\delta)$ under
$\xi$. For slot $i$, compare Alice's answer there, Bob's bit $B_i$,
$P_i$ and $Q_i$ in that order. By \eqref{eq:chain} the endpoint error
is $O(\delta)$ on average. Given $r$, Alice's list and Bob's complete
outcome $Q$ are independent of the hidden slot. The endpoint error
therefore dominates $\E_{r,Q}\Delta(w_r(Q),S_r)$. Bob's marginal is
independent of $r$, so \eqref{eq:view} gives
$\E_Q\Delta_\mu(Q_{\rm in},C)=O(\delta)$ on the input substring.
The same holds for $P$. Group its projectors by a nearest codeword
$y$ in the weighted distance. As $\xi\ge\mu/2$ on the input,
\[
 \E_{j\sim\mu}\Pr[y_j\ne B_j]
 \le \E_P\Delta_\mu(P_{\rm in},C)+\E_{j\sim\mu}\Pr[P_j\ne B_j]
 = O(\delta).
\]

\paragraph{Fourier expansion of the comparisons.}
Take $C=\{(a(v_j))_j:a\in V^*\}$. For question $i$ with answer
space $W_i$, write $f_i(a)$ for the honest linear answer. Keep
the two players' question names distinct. For nonzero $t\in W_i^*$
introduce a generator for the vector of $V$ dual to $a\mapsto t(f_i(a))$.
Write $U_{i,t}$ for its assigned unitary and $U_{i,0}=I$.
The nonzero functional at input bit $j$ gives $s_j$.

For each sampled comparison $L:W_i\to W$, $R:W_j\to W$, choose
uniform $w\in W^*$ and put $p=wL$, $p'=wR$. For independent uniform
$t\in W_i^*,u\in W_j^*$ test
\[
 U_{i,t}^*U_{i,t+p}=U_{j,u}^*U_{j,u+p'} .
\]
The words have length at most four and hold in $V$, as seen by
evaluating both sides under each $a\in V^*$. For arbitrary assigned
unitaries put $T_{i,b}=\E_t(-1)^{t(b)}U_{i,t}$. Orthogonality gives
\[
 M_{i,p}:=\sum_{b\in W_i}(-1)^{p(b)}T_{i,b}^*T_{i,b}
 =\E_t U_{i,t}^*U_{i,t+p}.
\]
At $p=0$ the sum is $I$, so these effects define a measurement.
Use a maximally entangled state, transposing Alice's measurements.
Four times the probability of parity disagreement equals
\[
 2-2\tau(M_{i,p}M_{j,p'})
 =\E_{t,u}\HS{U_{i,t}^*U_{i,t+p}-U_{j,u}^*U_{j,u+p'}}^2.
\]
A uniform $w$ separates unequal images with probability $1/2$.
Hence the game loss is half the mean squared word defect.
Lift each decoded codeword to a fixed $a\in V^*$. For Alice's resulting
projectors $P_a$, set $\pi(v)=\sum_a(-1)^{a(v)}P_a^{\tb}$.
This is a representation. Bob's bit observable is
$(U_{s_j}+U_{s_j}^*)/2$, whence
\[
 \HS{U_{s_j}-\pi(v_j)}^2
 =2-2\operatorname{Re}\tau(\pi(v_j)U_{s_j})
 =4\Pr[a(v_j)\ne B_j].
\]
Averaging proves the asserted estimate for the Fourier tests.

Finally adjoin basis generators, their squares and pairwise commutators.
Express every other generator as a sum of basis elements using fresh
partial sums and length-three relations. Use single-letter relations
for zero and equality for single basis elements. Eliminating the extra
symbols leaves exactly the usual presentation of $V$. If the additional list is empty, include the trivial word. Give these
relations half the mass uniformly and the Fourier tests the other half,
omitting zero-weight tests. This changes the estimate by at most a
factor of two. Only dual spaces of dimension $O(\log n)$ are enumerated.
The labels are computed on a dual basis of $V$. Nearest codewords are
used only in the proof.
\end{proof}

\subsection{From average error to exact relations}\label{s:limit}
We begin the proof of the soundness assertion in Proposition~\ref{prop:gap}.
Suppose it fails. Choose nonhalting inputs and finite-dimensional
tuples with $\HS{U_W-I}\ge1/2$ and $D_\nu(U)\to0$. All coefficient
spaces and matrices may now depend on the sequence index $n$.
We take limits along a nonprincipal ultrafilter $\omega$ on the
positive integers. A set in $\omega$ is called large, and $o(1)$
denotes convergence to zero along $\omega$.

By Lemma~\ref{lem:list}, for each pair we may replace its symbols by a single
exact additive representation $T_{ij}$ of $V_2$ on the original space.
Its values are reflections. The total expected occurrence count for a
pair is at most five. Our weighting therefore makes the expected sum
of squared changes over its occurrences $o(1)$, and the squared change
at each adjoined label is $o(1)$ as well. Telescoping a product of at
most five unitaries and using Cauchy--Schwarz shows that each index
pattern still has mean squared defect $o(1)$, since each has fixed
positive probability. In particular $\HS{T_{1*}(w)-I}\ge1/2-o(1)$.

\subsubsection{Uniformity in the coefficients}
We will need this argument twice, first on the entire space and later
on a subspace that may have very small relative dimension. For a
nonzero projection $e$ put
\[
 |X|_e=\frac{\HS{Xe}}{\sqrt{\tau(e)}},\qquad
 \partial_e U=\frac{\HS{Ue-eU}}{\sqrt{\tau(e)}} .
\]
The first quantity measures the error on the columns of $e$. The second
measures failure to preserve its range. For unitaries $U,V$,
\[
 \big||XU|_e-|X|_e\big|\le\|X\|_{\op}\partial_e U,\qquad
 \partial_e(UV)\le\partial_e U+\partial_e V,\qquad
 \partial_e(U^*)=\partial_e U .
\]
These inequalities follow by moving $e$ past $U$. They also let us
take adjoints of approximate identities using $U^*-V^*=U^*(V-U)V^*$.

\begin{lemma}[Uniformity on both coefficient spaces]\label{lem:uniform}
Suppose that the $T_{ij}$ are exact additive representations with
$\partial_e T_{ij}(a)=o(1)$ uniformly for $a\in V_2$. Assume the same
boundary bound for the binary group elements. If in each pattern
$\E|U-V|_e^2=o(1)$ for the two sides of its identity, then
$|U-V|_e=o(1)$ uniformly over the full coefficient spaces of that test.
\end{lemma}
\begin{proof}
Let $F$ be a Hilbert-space-valued function on a finite binary vector
space. For a $p$-detecting law $\mu$ and a uniform $g$, Parseval gives
\[
 \sup_h\E_g\|F(g+h)-F(g)\|^2
 \le p^{-1}\E_{a\sim\mu,g}\|F(g+a)-F(g)\|^2 .
\]
Each nonconstant character contributes at most four times its squared
coefficient on the left and at least $4p$ times that coefficient on the
right before division by $p$.

Suppose $S,T$ are unitary-valued maps preserving $e$ up to $o(1)$,
with $|S(g+a)-S(g)S(a)|_e=o(1)$ and likewise for $T$, uniformly.
Apply the inequality to $F(g)=S(g)T(g)^*e/\sqrt{\tau(e)}$.
Up to $o(1)$ in norm the increment at $a$ is
\[
 S(g)\bigl(S(a)T(a)^*-I\bigr)T(g)^*e/\sqrt{\tau(e)}.
\]
Its norm is $|S(a)-T(a)|_e+o(1)$ by the boundary estimates. Thus
\begin{equation}\label{eq:detect}
 \sup_a|S(a)-T(a)|_e^2\le p^{-1}\E_{a\sim\mu}|S(a)-T(a)|_e^2+o(1).
\end{equation}
Uniform hypotheses give a uniform error in all other parameters.

This proves the permutation conjugacies on $V_1$ and, with one map
trivial, the identity on $V_R$. For compatible $X=T_{ij},Y=T_{kl}$ put
$d(a,b)=|X(a)Y(b)-Y(b)X(a)|_e^2$. At fixed $a$, compare conjugation
of $Y(b)$ by $X(a)$ with $Y(b)$ on $V_2$. This gives
$\sup_b d(a,b)\le16\E_{b\sim\mu_2}d(a,b)+o(1)$.
The symmetric estimate in $a$ gives
$\sup_{a,b}d(a,b)\le16^2\E_{a,b\sim\mu_2}d(a,b)+o(1)=o(1)$.

Finally take $X=T_{ij}$, $Y=T_{jk}$ and $Z=T_{ik}$. Write the
multiplication identity in two forms,
\[
 X(a)Y(b)X(a)^{-1}=Z(ab)Y(b),\qquad
 Y(b)X(a)Y(b)^{-1}=Z(ab)^{-1}X(a).
\]
At fixed $a\in V_1$ the first right side is approximately multiplicative
in $b\in V_1$, since we may commute $Y(b)$ past $Z(ab')$ by the
preceding estimate and use additivity. At fixed $b$ the same holds
for the second right side in $a$. Both errors equal that in
$X(a)Y(b)=Z(ab)Y(b)X(a)$ up to $o(1)$. Apply \eqref{eq:detect}
successively in the two variables with $p=1/4$.
\end{proof}

\subsubsection{Extending the elementary relations}\label{s:extend}
The multiplication tests use two factors of degree at most two.
The spectral estimates require entries over an entire algebra. The
next lemma bridges these two statements using only exact identities.

\begin{lemma}[Extension from two coefficient spaces]\label{lem:extend}
Let $D\subseteq E$ be binary vector spaces, $0\ne1\in D$, and
$\beta:D\times D\to E$ bilinear with $\beta(1,a)=\beta(a,1)=a$.
For each allowed pair let $X_{ij}:E\to G$ be an additive homomorphism
to a group. Suppose compatible entries commute on $E$ and that
\[
 [X_{ij}(a),X_{jk}(b)]=X_{ik}(\beta(a,b))\qquad (a,b\in D)
\]
on each allowed chain of distinct indices.
Choose a basis $\{1\}\cup S$ of $D$ and identify $D$ with the linear
span of the unit and the letters in $B=\F_2\langle S\rangle$.
There are additive maps $t_{ij}:B\to G$ extending $X_{ij}|_D$,
satisfying compatible commutation and
$[t_{ij}(u),t_{jk}(v)]=t_{ik}(uv)$ on $B$. Moreover
$t_{ij}(ab)=X_{ij}(\beta(a,b))$ for $a,b\in D$.
Conjugations permuting the first block of indices on $D$ continue to
do so on $B$.
\end{lemma}

\begin{proof}
On the empty word and single letters use $X_{ij}$. On two letters
use $t_{ij}(ab)=X_{ij}(\beta(a,b))$. We define longer words by
splitting them and taking commutators. We must check both the split
position and the intermediate index.

\paragraph{Changing the split.}
For entries $a,b,c$ on a path $i,j,k,l$ of four distinct indices put
$e=[a,b]$, $f=[b,c]$. If $[a,c]=[e,f]=[f,c]=1$, then
\begin{equation}\label{eq:assoc}
 [[a,b],c]=[a,[b,c]] .
\end{equation}
Indeed $afa^{-1}=[eb,c]=efe^{-1}[e,c]=f[e,c]$, and $f$ commutes
with both $e$ and $c$.

Induct on $n$, maintaining involutivity and compatible commutation
for all words of length at most $n$, and the product identities when
the lengths sum to at most $n$. At $n=1$ these follow from the
hypotheses. At $n=2$ the split into two letters is prescribed.
For $n\ge3$, a positive split $u=vw$ at position $p$ and an allowed
intermediate index $j$ give the candidate $[t_{ij}(v),t_{jl}(w)]$.
Two choices $(p,j),(q,k)$ with $p<q$ and $(j,k)$ allowed agree.
Split at both positions into $u_1u_2u_3$ and use \eqref{eq:assoc}
on $t_{ij}(u_1),t_{jk}(u_2),t_{kl}(u_3)$. Both adjacent products
and all commutations used there are known by induction.

Every choice with $p>1$ compares to one at position one through
a spare index in the block of $i$. Any two such position-one choices
compare to a common position-two choice through a further index there.
A position-one choice in a later block compares to a position-two
choice in that later block. The singleton cannot be intermediate and
each other block has at least six indices. This connects all choices.

\paragraph{Commutation and the empty word.}
At stage $n\ge2$ prove compatible commutation by induction on the
sum of lengths. If one length is $n$, split that word positively
through an index in its source block avoiding all endpoints of the
two pairs. Both factors are compatible with the other entry and the
sums of lengths decrease. This includes two words at the same pair.
Each new entry $[a,b]$ now commutes with $a$, but conjugation by the
involution $a$ inverts $[a,b]$. Hence the new entry squares to one.

For $u=vw$ with nonempty factors, choose a spare index $h$ in the
block of $i$. By \eqref{eq:assoc},
\[
 [t_{ij}(u),t_{jl}(1)]
 =[[t_{ih}(v),t_{hj}(w)],t_{jl}(1)]
 =[t_{ih}(v),t_{hl}(w)]=t_{il}(u).
\]
In the reverse order choose $h$ in the block of $j$ and use
\[
 [t_{ij}(1),[t_{jh}(v),t_{hl}(w)]]
 =[[t_{ij}(1),t_{jh}(v)],t_{hl}(w)]=t_{il}(u).
\]
Both use only the commutations just proved and the empty-factor rule
at a shorter length. This also finishes stage two.

\paragraph{Polynomials.}
Multiply the entries for the monomials present in a polynomial.
Commuting involutions at each pair make this additive. The output
entry of a chain commutes with both input families, so expanding
commutators of products proves the product rule by bilinearity.
Expanding in the chosen basis gives the formula for $\beta$.
Conjugation sends each positive split to another valid split, proving
equivariance by induction from the unit and the letters.
\end{proof}

\subsubsection{The limiting group}\label{s:ultra}
Apply Lemma~\ref{lem:uniform} with $e=I$. Form the algebraic ultraproducts
$D=\prod_\omega V_{1,n}$ and $E=\prod_\omega V_{2,n}$, identifying
sequences that agree on a large set. Multiplication in the input
algebras gives $\beta([a_n],[b_n])=[a_nb_n]$. For matrices take the
tracial ultraproduct, the algebra of operator-norm bounded sequences
modulo those tending to zero in normalized $2$-norm, with trace the
ultralimit of the traces. In its unitary group set
\[
 X_{ij}([a_n])=[T_{ij,n}(a_n)] .
\]
Uniformity gives exact relations for every choice of coefficient
sequences. The binary table gives a homomorphism from $\Lambda$
with the prescribed action of its permutations. Apply Lemma~\ref{lem:extend},
fixing the basis once. Each $c=[c_n]$ with $c_n\in V_{R,n}$ satisfies
$t_{12}(c)=1$.

It is important to distinguish the two products here. When $a_nb_n=c_n$
in the input algebra and all three labels lie in $V_{1,n}$, the formal
product $ab$ in $B$ may differ from the letter combination $c$.
Nevertheless
\begin{equation}\label{eq:gate}
 t_{ij}(ab)=X_{ij}(\beta(a,b))=X_{ij}(c)=t_{ij}(c).
\end{equation}
This is the identity needed at a multiplication gate.

\subsection{Spectral estimates independent of the coefficient space}\label{s:spectral}
The algebra $B$ may have infinitely many generators. We control a vector
using only displacements by entries with coefficients in $D$, the
linear span of those generators and the unit. The availability of
\emph{linear combinations} in $D$ is essential to the bound.

For any unital $\F_2$-algebra $B$ generated by such a subspace $D$,
the Steinberg group $\St_q(B)$, $q\ge3$, is generated by the entries
$t_{ij}(a)$ for distinct indices and $a\in B$, subject to additivity,
compatible commutation and the product relation of Lemma~\ref{lem:extend}.
It maps onto the elementary matrix group by $t_{ij}(a)\mapsto I+aE_{ij}$.
Write $gv$ for the action in a unitary representation on $\sH$, and
$\sH^K$ for the subspace fixed by $K$. All displacement bounds pass
to images by pulling back representations.

\begin{lemma}[Uniform spectral gap]\label{lem:spectral}
For a vector $v$ in a unitary representation of $\St_q(B)$ let
$\epsilon=\sup_{i\ne j,\,a\in D}\|t_{ij}(a)v-v\|$.
Each $t_{ij}(b)$ for $b\in B$ moves $v$ by at most $18\epsilon$,
and $\dist(v,\sH^{\St_q(B)})\le144q\epsilon$.
\end{lemma}
\begin{proof}
We first bound displacement by a single entry and then use the
six rectangular subgroups associated with a partition into three parts.

\paragraph{Two entries in a column.}
Choose a finite-dimensional $D_0\subseteq D$ containing $1$ and let
$B_0$ be the algebra it generates. For distinct $i,k,j$ consider
$N=t_{ij}(B_0)t_{kj}(B_0)$. The factors commute, and the map to
elementary matrices identifies $N$ with the additive group of $B_0^2$.
For $a\in D_0$ the two shears $t_{ik}(a),t_{ki}(a)$ normalize $N$.
For example, the first sends $(b_1,b_2)$ to $(b_1+ab_2,b_2)$.

Project $v$ onto $(\sH^N)^\perp$, obtaining $w$. If $w=0$ there is
nothing to prove on $N$. Otherwise put $\xi=w/\|w\|$. The projection
commutes with $N$ and both shears. Thus the maximum displacement
$\delta$ of $\xi$ by the shears and $t_{ij}(1),t_{kj}(1)$ is at most
$\epsilon/\|w\|$. We show that $\delta\ge1/9$.

\paragraph{The shortest product detected by a character.}
The spectral measure $\mu$ of $\xi$ for $N$ is a probability law on
pairs $(\lambda_1,\lambda_2)$ of binary linear functionals on $B_0$.
The corresponding character is $(-1)^{\lambda_1(b_1)+\lambda_2(b_2)}$.
The zero pair has mass zero. A dual shear adds $\lambda_1\circ L_a$
to $\lambda_2$, where $L_a(b)=ab$, or interchanges the two roles.
Call the unchanged functional the source and the other the target.
For each shear $s$ its pushforward is the spectral law of $s\xi$, so
\[
 \sup_A|\mu(A)-(s_*\mu)(A)|
 \le\sqrt{1-|\langle s\xi,\xi\rangle|^2}\le\delta .
\]
Indeed the two rank-one projections differ by an operator with
nonzero eigenvalues, if any, equal to plus and minus that square root.
Pair with the spectral projection of $A$.

Let $\nu_i$ be the least length of a product of members of $D_0$
detected by $\lambda_i$, with empty product $1$ and value $\infty$
for the zero functional. Products span $B_0$, so $h=\min(\nu_1,\nu_2)$
is almost surely finite. The levels are measurable since $B_0$ is
countable. Write $p_0$ for the mass at $h=0$ and $p_t,p_u$ for the
masses at positive $h$ with tied and unique minima. The two unit
translations give $p_0\le\delta^2/2$ since each squared displacement
is four times the mass on which the corresponding $\lambda_i(1)=1$.

Choose the orientation uniformly and $a$ uniformly in $D_0$. If the
source attains a positive minimum $h$, it detects some product $a_0z$
of length $h$. Then $a\mapsto\lambda_{\rm source}(az)$ is balanced.
With probability at least $1/2$ the new target detects $z$ and the
minimum decreases. It cannot increase since the source is unchanged.
If only the target minimizes, raising the minimum requires cancellation
on a fixed product of length $h$, of probability at most $1/2$.

Hence $F_s(\lambda)=\sgn(h(\lambda)-h(s\lambda))$ has average over
shears at least zero for a unique positive minimum and at least $1/2$
for a tied positive minimum. Set $F_s(0)=0$. The involution $s$
interchanges the events $F_s=\pm1$, so $|\int F_s\,d\mu|\le\delta$.
It follows that $p_t/2-p_0\le\delta$. A shear of coefficient $1$
from the unique minimizer creates a tie at that level. Averaging
over its orientations gives $p_u/2\le p_t+\delta$. Consequently
\[
 1=p_0+p_t+p_u\le7p_0+8\delta\le(7/2)\delta^2+8\delta .
\]
This implies $\delta\ge1/9$. Thus $\|w\|\le9\epsilon$ and every
element of $N$ moves $v$ by at most $18\epsilon$. Every coefficient
belongs to some such $B_0$.

\paragraph{From entries to the group.}
Partition the $q$ coordinates into three nonempty parts of sizes
differing by at most one. For distinct parts $\alpha,\beta$ let
$X_{\alpha\beta}$ be generated by entries in the rectangle with
rows in $\alpha$ and columns in $\beta$. For the union $X$ of the six
subgroups, the $A_2$ estimate of Ershov and Jaikin-Zapirain
\cite[Theorem~5.5 and \S6.1]{EJZ10} gives
\begin{equation}\label{eq:a2}
 \dist(v,\sH^{\St_q(B)})\le8\sup_{x\in X}\|xv-v\|.
\end{equation}
Indeed these groups are abelian and commute when they share their
row part or their column part. For distinct parts,
$[X_{\alpha\beta},X_{\beta\gamma}]=X_{\alpha\gamma}$.
The elementary commutators commute with both input groups, and every
output entry is obtained through a spare index in $\beta$ with one
coefficient $1$. Within-part entries are likewise commutators through
an outside index. This verifies generation and the required relations.
Apply the Kazhdan constant $1/8$ on the orthogonal complement of the
invariants. It suffices to apply the estimate to $\St_q(B_0)$ above.
Their images form a directed union and the invariant projections
decrease strongly to the projection onto the common fixed space.

For commuting unitary involutions $c_j$, simultaneous diagonalization
gives
\begin{equation}\label{eq:invol}
 \|(\textstyle\prod_j c_j-I)v\|^2\le\sum_j\|(c_j-I)v\|^2,
\end{equation}
since a negative product requires a negative factor. A rectangle
element is a product of at most $q^2$ commuting entries, one per
position. Its displacement is at most $18q\epsilon$. Now use
\eqref{eq:a2}.
\end{proof}

\subsubsection{Column stabilizers and the upper triangular subgroup}
Return to the three blocks of sizes $(r,6,1)$. Write $P$ for the group
generated by entries within $I$, and $H$ for the one generated by
entries within $J$ and the three upper rectangles. The elementary
relations show that $P$ normalizes $H$ and $z_i(a)=t_{i*}(a)$ is
central in $H$. Each diagonal block is an image of a Steinberg group.

For a coordinate subspace $U\subseteq\F_2^r$ of dimension $k$ put
\[
 P_U=\langle t_{ij}(a): i,j\in I,\ i\ne j,\ e_j\notin U,\ a\in B\rangle .
\]
In particular $P_{\{0\}}=P$. Put $q=r-k\ge3$, $A_q=288q$ and
$L_q=2+2A_q$. Suppose the indicated generators with $a\in D$ move
$v$ by at most $\epsilon$. By Lemma~\ref{lem:spectral} every element of
the complementary diagonal block moves it by at most $A_q\epsilon$,
twice the distance bound. Each rectangular entry with row in $U$ is
$[t_{il}(1),t_{lj}(a)]$ for a spare complementary index $l$, giving
displacement at most $L_q\epsilon$. The complementary block normalizes
this abelian rectangle. Collecting the factors therefore bounds the
displacement under $P_U$ by $(A_q+kqL_q)\epsilon$. The same identities
show that the entries at $D$ generate $P_U$.

For $H$ take $q=6$ and suppose the middle diagonal entries at $D$
and the unit entries in rectangles $(1,2),(2,3)$ move $v$ by at most
$\epsilon$. Each entry in these rectangles is a commutator of a
unit entry and a middle diagonal entry, in the appropriate order.
An entry in $(1,3)$ is a commutator of a $(1,2)$ entry and a unit
$(2,3)$ entry. The middle block normalizes the three rectangles,
and moving the first two past each other introduces only central
entries. Collecting one factor per position bounds displacement by
\[
 \bigl(A_q+q(r+1)L_q+r(2L_q+2)\bigr)\epsilon .
\]
These bounds also control distance to the fixed space since the closed
convex hull of the orbit contains the invariant projection.

For later use, a representation $\pi$ of a finite binary space and
a $p$-detecting law satisfy
\begin{equation}\label{eq:average}
 \sup_a\|(\pi(a)-I)v\|^2\le p^{-1}\E_c\|(\pi(c)-I)v\|^2 .
\end{equation}
On a nontrivial character the right side counts a negative sign with
probability at least $p$. The uniform law allows $p=1/2$.
At finite indices we can choose maximizing coefficients, so the
supremum passes to the algebraic ultraproduct. Displacement estimates
on bounded vectors extend to $L^2$ by density.

\subsubsection{Angles between fixed spaces}
Transport $P_U$ to any subspace $U$ by a binary change of basis in
$\Lambda$. This is well defined. The setwise stabilizer of a coordinate
space is generated by its upper rectangle and the two diagonal blocks
since $\mathrm{GL}_j(\F_2)=\mathrm{SL}_j(\F_2)$. The rectangle and
complementary block lie in $P_U$, and the block on $U$ normalizes
$P_U$ by the commutator relations. In particular the image of the
pointwise stabilizer lies in $P_U$. An adapted basis shows
$P_W\subseteq P_U$ whenever $U\subseteq W$.

\begin{lemma}[Angles between invariant subspaces]\label{lem:angles}
In a unitary representation of $P$, let $E_U$ project onto $\sH^{P_U}$.
For $\dim U,\dim W\le2$ and $r=10^{12}$,
\begin{equation}\label{eq:blr-angle}
 \|E_UE_W-E_{U\cap W}\|_{\op}\le\theta,\qquad \theta=10^{-4}.
\end{equation}
\end{lemma}
\begin{proof}
The nested case is immediate. Otherwise choose a basis adapted to
both spaces and put $S=U\cap W$, $m=r-\dim S$,
$k=\dim U-\dim S$, $l=\dim W-\dim S$. Take unit vectors $v,w$
fixed by $P_U,P_W$ respectively, perpendicular to $\sH^{P_S}$.
We bound their inner product.

Average $v$ over permutations of the $m$ coordinates outside $S$.
Its translates $v_A$ are indexed by ordered $k$-tuples $A$ of
distinct coordinates, since permutations agreeing on those original
coordinates differ on the right by a pointwise stabilizer.
Each $v_A$ is fixed by $P_{\langle S,A\rangle}$ and perpendicular
to $\sH^{P_S}$. Put $\bar v=\E_A v_A$. In the six rectangles of
\eqref{eq:a2} on the complementary block, a single column fixes
$v_A$ unless that column occurs in $A$. It thus moves $\bar v$ by
at most $2k/m$. Each rectangle is a product of at most $m$ commuting
column involutions, so \eqref{eq:invol} gives displacement at most
$2k/\sqrt m$.

Let $Q$ project onto invariants of the rectangle from $S$ to its
complement. The complementary block normalizes this rectangle,
so its invariant projection commutes with $Q$ and their product is
$E_S$. Thus $Q\bar v$ has no invariant component for that block.
By \eqref{eq:a2}, $\|Q\bar v\|\le16k/\sqrt m$.
For disjoint $A,A'$ the vectors $(I-Q)v_A,(I-Q)v_{A'}$ are
orthogonal. Indeed projection onto invariants of the columns in $A$
sends $v_A$ to $Qv_A$ because the other columns already fix it,
and fixes $v_{A'}$. Two independent tuples intersect with probability
at most $k^2/m$, giving $\|\bar v\|^2\le257k^2/m$.
Similarly $\|\bar w\|^2\le257l^2/m$. Disjoint tuples of sizes $k,l$
come from one common permutation, hence have inner product
$\langle v,w\rangle$. The remaining probability is at most $kl/m$.
Therefore
\[
 (1-kl/m)|\langle v,w\rangle|\le
 |\langle\bar v,\bar w\rangle|+kl/m\le258kl/m.
\]
Since $kl\le4$ and $m\ge r-1$, this proves \eqref{eq:blr-angle}.
\end{proof}

\subsection{Recovering a finite witness}\label{s:witness}
We return to the nonhalting inputs of Section~\ref{s:limit}.
Our goal is to find a finite module on which the input relations
vanish but $w$ acts nontrivially. The signs $z_i(a)$ in the center
of $H$ will supply the witness. We first realize a commutant by
finite-dimensional algebras. We then restrict to one component of
its center on which $P$ acts ergodically. The component can have
vanishing trace, so we will select it using averaged errors before
restoring uniform control.

\subsubsection{A finite tuple for the commutant}
The internality theorem of Alekseev, Liu and Thom~\cite[Theorem~B]{ALT26}
requires a fixed finite tuple with spectral gap. The number of
coefficients in $V_{1,n}$ can grow. We encode them in matrix blocks
and force the commutant to act identically on all blocks. These
additional matrices are used only in the proof.

Choose powers of two $q_n\to\infty$ with $N_n=q_n^2+q_n\ge|V_{1,n}|$.
Tensor the original matrix algebra with $M_{N_n}(\C)$ to obtain
$\sM_n$ and extend the original matrices by the identity.
There is a tuple of $s=24$ auxiliary unitaries $A_{j,n}$ on the
new factor whose conjugation action has a uniform spectral gap
off the scalars. Indeed $\mathrm{SL}_3(\F_{q_n})$ acts doubly
transitively on the projective points, since independent pairs
extend to bases with prescribed determinant. The permutation
commutant has dimension two by the two orbits on ordered pairs.
Thus the representation on mean-zero functions is irreducible
of dimension $N_n$. Choose $\gamma_n$ generating $\F_{q_n}$ as an
algebra over $\F_2$. Use the images of the six elementary positions
with the four binary combinations of $1,\gamma_n$, counting repeats.
Elementary matrices generate by elimination. Apply Lemma~\ref{lem:spectral}
in rank three to conjugation. The fixed space consists of scalars
by irreducibility. On $\sM_n$ the action is a direct sum of copies,
so the same estimate controls distance to matrices $X_0\otimes I$.

For each pair $\alpha$ in $H$ take a block diagonal unitary $K_{\alpha,n}$
with blocks $T_\alpha(a)$ along the auxiliary basis, repeating
$a\in V_{1,n}$ as evenly as possible. Each frequency is between
one half and twice its uniform weight. Write
$e_U(X)=\HS{UX-XU}^2$. For $Y=Y_0\otimes I$, $e_{K_{\alpha,n}}(Y)$
is the weighted average of $e_{T_\alpha(a)}(Y)$. The supremum is at
most twice the uniform average by \eqref{eq:average} for conjugation.
Since maximizing sequences are available, the commutant of the tuple
$\sT$ of all $A_j,K_\alpha$ in $\sM=\prod_\omega\sM_n$ is
\[
 \sC=H'\cap\{A_1,\ldots,A_s\}'\cap\sM .
\]
Moreover, writing $E_{\sC}$ for trace-preserving conditional expectation,
\begin{equation}\label{eq:internal}
 \HS{X-E_{\sC}X}^2\le c_0\sum_{U\in\sT}e_U(X).
\end{equation}
To see this let $\epsilon$ be the square root of the sum. Projecting
onto the auxiliary commutant changes $X$ by at most $c_1\epsilon$.
The result $Y$ has representatives $Y_{0,n}\otimes I$ by the finite
estimate above. Its commutator with each $K_\alpha$ has norm at most
$(1+2c_1)\epsilon$. Hence
$\sup_{a\in D}e_{t_\alpha(a)}(Y)^{1/2}\le2(1+2c_1)\epsilon$.
Conjugation by $H$ preserves the auxiliary commutant. The estimate for
$H$ in Section~\ref{s:spectral} now bounds the distance from $Y$ to
$\sC$. On bounded elements the $L^2$ projection onto invariant vectors
is conditional expectation, since convex averaging preserves the
operator-norm bound. This proves \eqref{eq:internal}.

By \cite[Theorem~B]{ALT26}, $\sC=\prod_\omega\sC_n$ for unital
finite-dimensional subalgebras $\sC_n\subseteq\sM_n$. Write $Z_n$
for their centers. Then $Z=Z(\sC)=\prod_\omega Z_n$, since averaging
over the unitaries of $\sC_n$ bounds distance to $Z_n$ by the largest
commutator norm, which tends to zero for a sequence representing an element of the center. The group $P$ normalizes $H$ and commutes with
the auxiliary tuple, hence normalizes $\sC$ and $Z$. No finite-index
normalization is needed. Each $z_i(a)$ lies in $Z$ since it belongs
both to $\sC$ and to $H$.

\subsubsection{A partition for weighted walks}\label{s:partition}
We will work on the atoms of the center of a finite-dimensional algebra.
Their traces need not coincide. We therefore keep the vertex weights
when passing to an ergodic component.

A Markov operator on a finite weighted set averages over transitions of a stochastic matrix. It is reversible when $\mu(i)T_{ij}=\mu(j)T_{ji}$, and lazy when the holding probability at each point is at least $1/2$. In that case it is a positive self-adjoint contraction on the weighted $L^2$ space. The boundary $b(S)$ below is the stationary probability of moving from $S$ to its complement in one step.

We give the commutative version of the projection improvement argument
of \cite[Theorem~2.4]{ALT26}. Keeping the vertex weights allows us to use
the atoms of a matrix algebra's center directly.

\begin{lemma}[A partition into expanding sets]\label{lem:partition}
Let $Z_n=\ell^\infty(X_n,\mu_n)$ for finite probability spaces with
positive atom weights. Let $T_n$ be lazy reversible Markov operators,
so $0\le T_n\le I$ on $L^2$. Suppose the induced operator $T$ on the
tracial ultraproduct $Z=\prod_\omega Z_n$ has spectral gap
$0<\kappa<1$ off its fixed algebra $D$, meaning
$\langle (I-T)x,x\rangle\ge\kappa\|x-E_D x\|_2^2$.
Write $\mathcal E_n(x)=\langle(I-T_n)x,x\rangle$ and
$b_n(S)=\mathcal E_n(1_S)$.
There are partitions $\mathcal B_n$ of $X_n$ such that, writing
$\ell^\infty(\mathcal B_n)$ for the block-constant subalgebra of $Z_n$,
\[
 D=\prod_\omega \ell^\infty(\mathcal B_n),\qquad
 \sum_{B\in\mathcal B_n}b_n(B)\longrightarrow_\omega 0 .
\]
Except for one possible block of vanishing mass, each block $B$
satisfies $b_n(S)\ge\kappa\mu_n(S)/64$ whenever $S\subseteq B$
and $\mu_n(S)\le\mu_n(B)/2$.
In particular, the relative boundaries $b_n(B)/\mu_n(B)$ tend to
zero in weighted mean. On any sequence of nonexceptional blocks
with vanishing relative boundary, the restricted walks, with exits
replaced by holding, have only scalar fixed points in the ultraproduct
for the conditional probabilities.
\end{lemma}

\begin{proof}
The induced operator is well-defined by contraction in both $L^\infty$
and $L^2$. It is normal by applying the faithful invariant trace to
bounded increasing nets. If $Tx=x$, Schwarz gives $T(x^*x)\ge x^*x$
and the trace forces equality. Polarization gives closure under products,
so the fixed elements form a von Neumann algebra. This applies as well
to the restricted walks.

\paragraph{Step 1. A smoothing operator.}
All limits are along $\omega$. Choose integers $k_n\to\infty$ so
$\Phi_n=T_n^{k_n}$ induces $E_D$. Indeed, for fixed $j\le k$ one has
$\lim_\omega\|T_n^j-T_n^k\|_{\infty\to2}\le (1-\kappa)^j$ by testing
on maximizing contractions and using the gap. Choose $k_n\le n$
maximal so this bound with additive error $1/k_n$ holds at $n$
for all $1\le j\le k\le k_n$. Then $k_n\to\infty$, and comparison
with each fixed $j$ proves the assertion. Thus for some $\beta_n\to0$
and all contractions $x$,
\[
 \|x-\Phi_n x\|_2\le \kappa^{-1/2}\mathcal E_n(x)^{1/2}+\beta_n,
 \qquad \mathcal E_n(\Phi_n x)\le\beta_n^2 .
\]
Otherwise a sequence of witnesses contradicts the gap or invariance.

\paragraph{Step 2. An exceptional set of small mass.}
Suppress $n$ and choose $\alpha>0$ tending to zero with $\beta\le\alpha^2/64$.
Discard the union of a maximal disjoint family of sets $S$ with
$b(S)\ge\alpha\mu(S)$ and
$\|1_S-\Phi 1_S\|_2>2\sqrt{b(S)/\kappa}$.
For independent uniform signs $\epsilon_S$, apply the first estimate
to $\sum_S\epsilon_S1_S$ and take the $L^2$ norm over signs.
Orthogonality and the triangle inequality give
\[
 2\sqrt{\textstyle\sum_S b(S)/\kappa}
 \le \Big(\sum_S\|1_S-\Phi1_S\|_2^2\Big)^{1/2}
 \le \sqrt{\textstyle\sum_S b(S)/\kappa}+\beta .
\]
The discarded mass is at most $\kappa\beta^2/\alpha$.
Independently discard the union of a maximal disjoint family with
$\mathcal E(\Phi1_S)>\alpha^2\mu(S)/36$.
The same signs in the second estimate bound this mass by
$36\beta^2/\alpha^2$. Make the discarded union $R$ the exceptional
block if nonempty. By maximality no subset of $X\setminus R$
violates either test.

\paragraph{Step 3. Replacing a set by one of small boundary.}
For any $S\subseteq X\setminus R$ with $b(S)<\kappa\mu(S)/64$
there exists $F$ with
\[
 \mu(S\triangle F)\le 9\mu(S)/16,\qquad b(F)\le\alpha\mu(S).
\]
Take $F=S$ if $b(S)\le\alpha\mu(S)$. Otherwise put $z=\Phi1_S$.
Every $F_t=\{z\ge t\}$ for $1/3\le t\le2/3$ satisfies
$\mu(S\triangle F_t)\le9\|1_S-z\|_2^2\le36b(S)/\kappa$.
With $w_{ij}=\mu(i)T_{ij}$, the energy is
$\frac12\sum_{ij}w_{ij}|z_i-z_j|^2$. Integrating cuts gives
\[
 \int_{1/3}^{2/3} b(F_t)\,dt
 \le \tfrac12\sum_{\max(z_i,z_j)\ge1/3} w_{ij}|z_i-z_j|
 \le \sqrt{3\mu(S)\mathcal E(z)} .
\]
Indeed the indicated edges have weight at most $6\mu(S)$ since
$z\ge0$ has integral $\mu(S)$. The second test now supplies the
required threshold.

\paragraph{Step 4. Construction of the partition.}
Starting with remainder $X\setminus R$, choose a set $S$ of minimum
positive mass in the remainder with $b(S)<\kappa\mu(S)/64$.
Remove as a block $B$ the intersection of its $F$ with the remainder.
Then $7\mu(S)/16\le\mu(B)\le25\mu(S)/16$, so every minority subset
of $B$ has mass strictly below $\mu(S)$ and satisfies the claimed
expansion by minimality. Repeat until no such $S$ exists, taking any
nonempty remainder as one last block. Each edge crossing blocks was
separated by $R$ or one of the cuts $F$. Thus
\[
 \sum_B b(B)\le 2b(R)+2\sum_F b(F)
 \le 2\mu(R)+32\alpha/7\longrightarrow0 .
\]

\paragraph{Step 5. The fixed algebra.}
The energy of a block-constant contraction is at most
$2\sum_B b_n(B)$ by the edge formula, so bounded block-constant
sequences are fixed.
Conversely a fixed projection, represented by sets $A_n$, has
$b_n(A_n)\to0$. In each nonexceptional block take the smaller of
$A_n\cap B$ and $B\setminus A_n$. Their total boundary is at most
$b_n(A_n)+\sum_B b_n(B)$ by separating internal and exiting edges.
Expansion bounds their total mass by $64/\kappa$ times this quantity,
so the projection is represented by unions of blocks.
This proves the equality since a von Neumann algebra is generated by
its projections. Finally on a selected block $B$ the conditional
boundary of a minority set $S$ is at least
$(\kappa\mu(S)/64-b(B))/\mu(B)$. Thus all fixed projections in the
restricted ultraproduct are trivial. The fixed space is an algebra
by the Schwarz inequality and faithfulness of the invariant trace.
\end{proof}

\subsubsection{Choosing a component that retains the marked element}\label{s:component}
Suppress $n$ on the coefficients. Use the energy
\[
 \sE_{H,n}(X)=\sum_{j=1}^s e_{A_{j,n}}(X)
       +\sum_{\alpha\text{ in }H}\E_{a\in V_1} e_{T_\alpha(a)}(X).
\]
Averages here are uniform over the full space. We use the original
additive families so they remain exact on the ambient matrix spaces.
Uniformly over contractions $X$ we have
\begin{equation}\label{eq:ambient}
 \HS{X-E_{\sC_n}X}^2\le c\,\sE_{H,n}(X)+o(1),\qquad
 \sup_{\substack{Y\in\sC_n\\\|Y\|_{\op}\le1}}\sE_{H,n}(Y)=o(1).
\end{equation}
For the first estimate repeat the proof of \eqref{eq:internal}
using \eqref{eq:average} on the original families. The expectations
$E_{\sC_n}$ induce $E_{\sC}$ by the trace pairing. For the second,
bounded sequences in $\sC_n$ commute in the limit with every
generator sequence, including those maximizing the commutator.
Maximizing contractions likewise give uniformity in both estimates.

\paragraph{A walk on the center.}
With $\alpha$ uniform among the $p=r(r-1)$ first-block pairs and
$a$ uniform in $V_1$, set
\[
 L_n X=\tfrac12X+\tfrac12\E_{\alpha,a}
 E_{Z_n}\bigl(T_\alpha(a)XT_\alpha(a)^*\bigr),\qquad
 \sD_n(X)=\tfrac14\E_{\alpha,a} e_{T_\alpha(a)}(X)\quad(X\in Z_n).
\]
The reflections make this walk lazy and reversible. Expanding squares
shows $\sD_n$ is its Dirichlet form. Write $\sD([X_n])=\lim_\omega\sD_n(X_n)$.
By \eqref{eq:average}, $\sup_{\alpha}\sup_{a\in D}e_{t_\alpha(a)}(X)\le8p\sD(X)$,
where $\alpha$ ranges over first-block pairs. Conversely commutation
with every such sequence implies zero energy. As $P$ normalizes $Z$,
Lemma~\ref{lem:spectral} on $L^2(Z)$ gives
\[
 \HS{X-E_{Z^P}X}^2\le (144r)^2\,8p\sD(X).
\]
The fixed algebra is $Z^P$ and the walk has a gap off it.

Apply Lemma~\ref{lem:partition}. Write $q_y$ for the block projections
and $m_y=\tau(q_y)$. Then $\sum_y\sD_n(q_y)=o(1)$ and also
$\sum_y\sE_{H,n}(q_y)=o(1)$. For the latter, apply \eqref{eq:ambient}
to $\sum_y\epsilon_y q_y\in\sC_n$ and average independent uniform signs.
This bounds the total boundary for every pair, since there are only
the fixed number of pairs in $P$ and $H$.

\paragraph{Estimates after compression.}
For each $U=T_\alpha(a)$ with $a\in V_1$, and each auxiliary unitary,
choose a unitary polar factor $U_y$ of $q_yUq_y$ on the block,
extending across the kernels. For a reflection take the spectral
sign with value $+1$ at zero. Then
\begin{equation}\label{eq:polar}
 \HS{U_yq_y-Uq_y}^2\le2\HS{(I-q_y)Uq_y}^2=\HS{Uq_y-q_yU}^2 .
\end{equation}
For singular values $t$ of the compression the first quantity before
normalization is $2\sum_t(1-t)$, while the middle one is
$2\sum_t(1-t^2)$. The two off-diagonal blocks have equal squared norm.
By \eqref{eq:average},
$\sum_y\sup_{a\in V_1}e_{T_\alpha(a)}(q_y)=o(1)$ for every pair.
Thus $\HS{\sum_y U_y q_y-U}=o(1)$ uniformly, by orthogonality of
the columns.

Replace the unitaries in \eqref{eq:ambient} by these direct sums.
For contractions the error is uniformly $o(1)$ by the triangle
inequality. On block diagonal matrices, squared distance and energy
now decompose into conditional quantities with weights $m_y$,
by bimodularity of $E_{\sC_n}$ and centrality of $q_y$ in $\sC_n$.
With $\sC_{n,y}=q_y\sC_n$ and normalized corner norms, there are
$\rho_y\ge0$ with $\sum_y m_y\rho_y=o(1)$ such that
\begin{equation}\label{eq:corner}
 \begin{aligned}
 \|X-E_{\sC_{n,y}}X\|_{2,y}^2&\le c\,\sE_{H,n,y}(X)+\rho_y
       &&(\|X\|_{\op}\le1),\\
 \sE_{H,n,y}(Y)&\le\rho_y
       &&(Y\in\sC_{n,y},\ \|Y\|_{\op}\le1).
 \end{aligned}
\end{equation}
Here $\sE_{H,n,y}$ uses the polar factors. For $\rho_y$ add the
supremum of the first left side minus its energy term to the supremum
in the second line. Both are nonnegative. For each supremum assemble
maximizers on all blocks into a single contraction and apply the
modified \eqref{eq:ambient}. This gives the asserted weighted bound.

\paragraph{Selecting one block.}
For each tested identity $U=V$ after additive replacement, the
columns before compression give
\[
 \sum_y m_y\E|U-V|_{q_y}^2=\E\HS{U-V}^2=o(1).
\]
This also applies to adjoints and the binary table. Meanwhile the
weighted mean of $|T_{1*}(w)-I|_{q_y}^2$ is at least $1/4-o(1)$,
and each term is at most four. Blocks with value at least $1/8$
therefore have total mass at least $1/31-o(1)$. Discard the possible
exceptional block. Among the remaining blocks satisfying this lower
bound choose $q=q_{y(n)}$ minimizing the sum of
\begin{itemize}
\item $\sD_n(q_y)/m_y$ and $\rho_y$,
\item $\sum_j(\partial_{q_y} A_{j,n})^2$ and
$\sum_\alpha\sup_{a\in V_1}(\partial_{q_y} T_\alpha(a))^2$,
\item the mean squared column errors above for each pattern.
\end{itemize}
The weighted mean of this sum tends to zero and the eligible mass
stays positive. All the selected terms thus tend to zero.

\paragraph{Restoring uniformity.}
First every binary group element preserves $q$ asymptotically.
Write $B_g$ for the matrix assigned to $\lambda_g$. If
$g=s_1\cdots s_m$ is a fixed elementary factorization, then
\[
 |B_g-B_{s_1}\cdots B_{s_m}|_q
 \le\sum_{j=1}^{m-1}|B_{s_j\cdots s_m}-B_{s_j}B_{s_{j+1}\cdots s_m}|_q=o(1).
\]
This telescopes using only left multiplication. The identifications
compare each $B_{s_i}$ to an entry at $1$. For unitaries,
$\partial_q V\le\partial_q U+\sqrt2|U-V|_q$ by the off-diagonal
formula in \eqref{eq:polar}. This proves the assertion.

Next fix a pair $(j,l)$ and an allowed intermediate $k$. The
commutator of $T_{jk}(a),T_{kl}(b)$ preserves $q$ uniformly for
$a,b\in V_1$. The multiplication test therefore gives
$\E_{a,b\sim\mu_1}(\partial_q T_{jl}(ab))^2=o(1)$.
The law of $ab$ is $\mu_2$. Apply \eqref{eq:average} to conjugation
by the exact additive family on the ambient vector $q/\sqrt{\tau(q)}$.
The supremum over $V_2$ is at most sixteen times this mean.

We can now use Lemma~\ref{lem:uniform} with $e=q$. Take polar factors for
all labels, including those at $V_2$. Their differences from the
original operators and their adjoints are uniformly $o(1)$ in
$|\cdot|_q$ by \eqref{eq:polar}. Replace factors in a product from
right to left, so the suffix already acts unitarily on the corner.
All fixed-length identities, including additivity, become exact in
$\sM'=\prod_\omega q\sM_nq$ with conditional traces
$\tau_q(X)=\tau(X)/\tau(q)$. Apply Lemma~\ref{lem:extend} again with
the same $D,E,\beta$ and basis. Denote the new images again by
$P,H$. The entry $(1,2)$ still kills the relation space,
\eqref{eq:gate} holds, $z_1(w)\ne1$, and both groups commute with
the auxiliary tuple.

\paragraph{Ergodicity on the smaller center.}
By \eqref{eq:corner}, $\sC'=\prod_\omega q\sC_n$ is precisely the
commutant in $\sM'$ of $H$ and the auxiliary tuple. Indeed commuting
with all generator sequences forces vanishing energy by maximizing
at each index. Conversely a contraction in $q\sC_n$ has vanishing
corner energy. To upgrade this average to a supremum, extend
$X=qXq$ by zero. For $\|X\|_{\op}\le1$, \eqref{eq:polar} for $U$
and $U^*$ gives
\[
 \frac{\HS{UX-XU-(U_yX-XU_y)}}{\sqrt{\tau(q)}}\le 2\partial_q U .
\]
Apply \eqref{eq:average} in the ambient Hilbert space to
$X/\sqrt{\tau(q)}$ and return to the corner by the same estimate.
This uses exact additivity before compression.

As before the center is $Z'=\prod_\omega qZ_n$, normalized by $P$.
An invariant contraction has uniformly vanishing displacement by
the compressed first-block entries at $V_1$. Its energy for the
restricted walk tends to zero, since replacing exits by holding
bounds this energy by that of the extension by zero divided by
$\tau(q)$, and the preceding comparison applies. By Lemma~\ref{lem:partition}
it is scalar. Thus $P$ acts ergodically on $Z'$, which contains every
$z_i(a)$ by centrality in $H$.
\subsubsection{Correcting signs on an ergodic component}\label{s:correct}
Regard $Z'$ as a probability algebra with measure $\mu$ given by its
trace. A sign is a self-adjoint unitary, or equivalently a function
taking values in $\{+1,-1\}$. Write $gh$ for the action of $g\in P$
on a sign $h$ by conjugation, and put $V=\F_2^r$. For a coordinate
span $U$ let
\[
 S_U=\{t_{ij}(s):i,j\in I,\ i\ne j,\ e_j\notin U,\ s\in D\}.
\]
By Section~\ref{s:spectral} this set generates $P_U$. We abbreviate
$P_{\langle a\rangle}$ to $P_a$, $P_{\langle a,b\rangle}$ to $P_{a,b}$
and $P_{e_1}$ to $P_1$, with analogous notation for the projections.
For each $a\ne0$ choose $k_a\in\Lambda$ taking $e_1$ to $a$,
with $k_{e_1}=I$. Given $h$, put $f_a=k_a h$ and $f_0=1$. Define
\[
 d(h,h')=\mu(h\ne h')=\tfrac14\|h-h'\|_2^2,\quad
 \eta(h)=\sup_{s\in S_{\langle e_1\rangle}} d(h,sh),\quad
 \rho(h)=d(f_{e_1}f_{e_2},f_{e_1+e_2}).
\]
For $a,b$ below, independence means linear independence over $\F_2$.
The pointwise stabilizer of $e_1$ in $\Lambda$ maps into $P_1$.
The code consists of the $P_1$-invariant signs satisfying
$f_af_b=f_{a+b}$ for every $a,b\in V$, up to null sets. For invariant
$h$ the extension is independent of the choices, $k f_a=f_{ka}$ for
$k\in \Lambda$, and every independent pair has the same error $\rho(h)$.

Each $f_a$ is then $P_a$-invariant for $a\ne0$. Dependent pairs
satisfy the equation automatically. Hence the code consists precisely
of signs with $\Delta(h)=\eta(h)+\rho(h)=0$.
\begin{lemma}[Correction and separation]\label{lem:correct}
For the ergodic action above, distinct codewords have distance in
$[1/2-10^{-4},1/2+10^{-4}]$. Every sign $h$ has a codeword $h_*$ with
\[
 d(h,h_*)\le C_r\bigl(\eta(h)+\rho(h)\bigr),
\]
where $C_r$ depends only on $r$. If $\eta(h)=0$ and $\rho(h)\le 1/100$,
one can take $d(h,h_*)\le 3\rho(h)$.
\end{lemma}

\begin{proof}
We use Lemma~\ref{lem:angles} first to separate the codewords and then
to show that a conditional majority decreases the error.
\paragraph{Separation of codewords.}
On $L^2(Z')$ the projections $E_U$ are conditional expectations. Ergodicity
makes $E_{\{0\}}$ expectation onto constants, where $\{0\}$ denotes the
zero space. Hence for events invariant under the groups of two subspaces of dimension at most two with trivial
intersection the absolute covariance of their indicators is at most $\theta$
times the product of their standard deviations. Apply this to the product
of two codewords, again a codeword. If its negative set has measure $p$,
then $\mu(f_a\ne f_b)=p$ for independent $a,b$, so
$\mu(f_a=f_b=-1)=p/2$. Thus $|p/2-p^2|\le\theta p(1-p)$, proving the
distance claim.

\paragraph{Correction of invariant signs.}
Suppose now that $h$ is $P_1$-invariant and $\varepsilon=\rho(h)\le 1/100$.
For $a\ne0$ and $v\notin\langle a\rangle$ set
\[
 C_a(v)=f_v f_{v+a},\qquad m_a=E_a C_a(v),\qquad
 f'_a=\operatorname{sign}(m_a),
\]
taking the sign of zero to be $1$. The pointwise stabilizer of $a$ in $\Lambda$
lies in $P_a$ and acts transitively on the possible $v$. Thus $m_a$ does
not depend on $v$, and the corrected signs are the equivariant extension
of the $P_1$-invariant $h'=f'_{e_1}$. Since $d(C_a(v),f_a)=\varepsilon$,
conditional majority gives $d(f'_a,f_a)\le 2\varepsilon$.

We bound the measure $t$ of $B=\{|m_a|\le 9/10\}$. Choose $a,v,w$
independent. The two vectors $\mathbf 1_B C_a(v)$ and $\mathbf 1_B C_a(w)$
are fixed by $P_{a,v}$ and $P_{a,w}$ respectively, with common projection
$\mathbf 1_B m_a$ onto the $P_a$-invariants. By \eqref{eq:blr-angle},
\[
 \int_B C_a(v)C_a(w)\,d\mu \le (0.81+\theta)t .
\]
The product is $1$ whenever the pair equations for $(v,w)$ and
$(v+a,w+a)$ hold. Each failure event has measure $\varepsilon$ and is
fixed by the group of a plane disjoint from $\langle a\rangle$. Its
intersection with $B$ has measure at most
$t\varepsilon+\theta\sqrt{t\varepsilon}$. Comparing the resulting lower
bound $t-4(t\varepsilon+\theta\sqrt{t\varepsilon})$ with the upper bound
gives $(0.19-\theta-4\varepsilon)t\le4\theta\sqrt{t\varepsilon}$.
The coefficient on the left is at least $0.1499$, so
$t\le800\theta^2\varepsilon$.

For a plane $S$ containing $a$ and $v\notin S$, apply
\eqref{eq:blr-angle} to $C_a(v)-f_a$, fixed by $P_{a,v}$, to get
\[
 \|E_S C_a(v)-m_a\|_2\le 2\theta\sqrt{\varepsilon}.
\]
Chebyshev's inequality bounds the probability of a change larger
than $0.1$ by $400\theta^2\varepsilon$.
Outside a set of measure at most $(800+400)\theta^2\varepsilon$,
$E_S C_a(v)$ has sign $f'_a$ and magnitude at least $0.8$.
Take $S=\langle a,b\rangle$ with $a,b$ independent. The three signs
\[
 C_a(v),\quad C_b(a+v),\quad C_{a+b}(v)
\]
multiply identically to $1$. Off the union of their three exceptional
sets, each disagrees conditionally on the $P_S$-invariants with its
corrected sign with probability at most $0.1$. The conditional union
bound forces $f'_a f'_b=f'_{a+b}$ there. Therefore
$\rho(h')\le3600\theta^2\varepsilon$. Iteration gives a Cauchy sequence
in $d$ converging to a codeword at distance at most
$2\varepsilon/(1-3600\theta^2)\le3\varepsilon$.

Signs are closed under $L^2$ limits, and $\eta$ and $\rho$ are
Lipschitz for $d$ with constants two and three, respectively.

\paragraph{Arbitrary signs.}
By the column stabilizer bound in Section~\ref{s:spectral}, the
generators of $P_1$ in $S_{\langle e_1\rangle}$ control squared distance
to the invariant subspace by a constant times the largest squared
displacement, here $4\eta(h)$. For $h_0=\sgn(E_{e_1}h)$ it follows that
\[
 d(h,h_0)\le\|h-E_{e_1}h\|_2^2=O_r(\eta(h)),\qquad
 \rho(h_0)\le\rho(h)+3d(h,h_0).
\]
Apply the invariant case to $h_0$ if $\rho(h_0)\le1/100$. Otherwise
the constant codeword $1$ has distance at most $100\rho(h_0)$ from
$h_0$. This proves the stated bound.
\end{proof}

\subsubsection{The action of the algebra on the code}\label{s:module}

A finite model illustrates the next construction. For a finite image $F$ of the input algebra, take the characters of the additive group $F^r$, with the action dual to that on columns. The coordinate functions $u_i(a)(\chi)=\chi(e_i a)$ then satisfy
\[
 (t_{12}(b)u_2(a))\,u_2(a)=u_1(ba).
\]
We derive the corresponding multiplication rule from the code identities alone.

Let $\mathcal K$ be the exact code in $Z'$. For the next lemma we write signs \emph{additively}, so $0$ is the constant sign $+1$, and addition is pointwise multiplication. The code is an $\mathbb F_2$-vector space. The group acts by linear maps on the space of all signs. The action need not preserve the code. We construct different maps that do preserve it.

\begin{lemma}[Multiplication on the corrected code]\label{lem:module}
There is a unital ring homomorphism $B\to\operatorname{End}_{\mathbb F_2}(\mathcal K)$, $a\mapsto M_a$, given for $h\in\mathcal K$ by
\[
 M_a h=(t_{12}(a)-1)f_{e_2},\qquad f_v=k_v h\ \ (v\ne0),\quad f_0=0.
\]
It kills every $[c_n]$ with $c_n\in V_{R,n}$, and $M_w\ne0$.
\end{lemma}

\begin{proof}
For a fixed $h$ abbreviate $u_i=f_{e_i}$. We have $k f_v=f_{kv}$ for $k\in \Lambda$ and $f_{v+v'}=f_v+f_{v'}$. For $a\in B$ every $t_{ij}(a)$ fixes $u_k$ when $j\ne k$, by $P_{e_k}$-invariance.

For $i\ne j$ set $g_i(a)=(t_{ij}(a)-1)u_j$. This is independent of $j$. Indeed for $k\ne i,j$ the product $t_{ij}(a)t_{ik}(a)$ fixes $u_j+u_k$. To see this conjugate $t_{ij}(a)$ by $t_{jk}(1)$, which fixes $e_i$ and takes $e_k$ to $e_j+e_k$. Expanding the fixed sum and using the commutation of the two entries proves independence. Permutations act on the $g_i$ by permuting their indices.

For $l\ne m$ and $m\ne i$, choose $j$ outside $\{i,l,m\}$. Then $t_{lm}(b)$ commutes with $t_{ij}(a)$ and fixes $u_j$, hence fixes $g_i(a)$. In particular $g_i(a+b)=g_i(a)+g_i(b)$ by expanding $t_{ij}(a+b)=t_{ij}(a)t_{ij}(b)$. For $l\ne i$ we have the other transformation rule
\begin{equation}\label{eq:module}
 t_{li}(b)g_i(a)=g_i(a)+g_l(ba).
\end{equation}
Indeed choose $j\ne l,i$ and use
$t_{li}(b)t_{ij}(a)t_{li}(b)^{-1}=t_{lj}(ba)t_{ij}(a)$.
On applying the difference from the identity to $u_j$, the first factor fixes $g_i(a)$ by the preceding argument.

The rules for $b=1$ show that $v\mapsto\sum_i v_i g_i(a)$ is $\Lambda$-equivariant. Also $g_1(a)$ is $P_1$-invariant, so $g_1(a)$ is a codeword with these values. Thus $M_a h=g_1(a)$ is well defined and linear. In particular,
\[
 M_b(M_a h)=(t_{12}(b)-1)g_2(a)=g_1(ba)=M_{ba}h .
\]
The $g_i$ are additive in $a$, and $t_{12}(1)u_2=u_1+u_2$ gives
$M_1=I$. For $c=[c_n]$ with $c_n\in V_{R,n}$ we have $t_{12}(c)=1$
and hence $M_c=0$. Equation~\eqref{eq:gate} gives $M_aM_b=M_c$
whenever $a_nb_n=c_n$ with all three labels in $V_{1,n}$.

Finally put $h_i=z_i(1)$ in $Z'$. Conjugation by $t_{li}(b)$ sends
$h_i$ to $h_i+z_l(b)$ and fixes $h_j$ for $j\ne i$. Thus $h_1$ is
fixed by $P_1$ and the linear extension of $e_i\mapsto h_i$ is
$\Lambda$-equivariant. Consequently $h_1$ is a codeword and
$M_w h_1=z_1(w)\ne0$ by our choice of component.
\end{proof}

\subsubsection{Simultaneous transfer to a finite module}\label{s:transfer}
The ring representation in Lemma~\ref{lem:module} could be infinite. We now use both correction and separation to obtain \emph{finite} witnesses. This step is needed even when all equations in the limiting probability algebra are exact.

Put $Z'_n=qZ_n$. For signs in $Z'_n$ write $\operatorname{dist}_n(h,h')$ for the conditional mass of the atoms on which $h,h'$ disagree. For every binary group element or first-block entry at $a\in V_{1,n}$,
with corner representative $v_g$, define
\[
 R_{g,n}(h)=\operatorname{sign}\!\big(E_{Z'_n}(v_g h v_g^*)\big),
 \qquad \operatorname{sign}(0)=1 .
\]
Here the formula uses the usual multiplicative signs. For every choice of a sequence of available elements representing an entry at $D$ or a fixed binary element, the map induces its action on signs of $Z'$. Indeed the conjugate belongs to $Z'$ in the limit. Conditional expectation therefore changes it by $o(1)$ in $2$-norm, and spectral rounding to a sign has the same property. In fact, for a self-adjoint unitary $X$ and its conditional expectation $Y$,
\[
 \|X-\operatorname{sign}Y\|_2^2=2\tau_q(1-|Y|)
 \le 2\tau_q(1-Y^2)=2\|X-Y\|_2^2 .
\]
Every sign in $Z'$ lifts to signs in $Z'_n$ by this rounding argument.

Define $\eta_n,\rho_n$ using $R_{g,n}$ in Section~\ref{s:correct}
and maximizing over $V_{1,n}$ in place of the supremum over $D$.
For any sign sequence $h=[h_n]$,
\[
 \lim_\omega\Delta_n(h_n)=\Delta(h),\qquad \Delta_n=\eta_n+\rho_n .
\]
Every coefficient sequence gives one direction of this equality.
Conversely choose a maximizing index pair and coefficient at each
$n$. The pair is constant on a large set, and the coefficients
represent an element of $D$.

Choose $\lambda>0$ with $C_r\lambda<1/100$ and form
\[
 \mathcal L_n=\{h\text{ a sign in }Z'_n:\ \Delta_n(h)\le\lambda\}.
\]
For every sequence in the lists the limiting sign is within $1/100$ of a unique codeword, by Lemma~\ref{lem:correct}. Call this its correction. For two sequences in the lists the limiting distance is at most $2/100$ if the corrections agree, and at least $1/2-10^{-4}-2/100$ otherwise. Consequently on a large set of indices the relation $\operatorname{dist}_n(h,h')<1/4$ on $\mathcal L_n$ is an equivalence relation. Indeed, three sequences witnessing a failure of transitivity would have equal corrections for the first two and the last two, but distinct corrections for the first and last. Let $F_n$ be the finite set of classes. The class of the constant sign $+1$ supplies zero. Objects defined only on a large set can be filled in arbitrarily elsewhere.

Choose a representative minimizing $\Delta_n$ in each class. The maximum of the resulting defects tends to zero. Otherwise take a sequence of offending classes and lift the correction of the chosen representatives to finite signs. The lifts have defect tending to zero and lie in the same classes on a large set, contradicting minimality. Thus the set-theoretic ultraproduct $\prod_\omega F_n$ is in bijection with $\mathcal K$ by taking the limits of these representatives. Indeed equality in the code is equivalent to equality of classes on a large set, and lifting any exact codeword gives surjectivity.

Define addition of two classes by taking the class of the product of their chosen signs. For every $a\in V_{1,n}$ define $A_{a,n}$ on classes using the class of
\[
 R_{t_{12}(a),n}\big(R_{k_{e_2},n}(h)\big)\,R_{k_{e_2},n}(h)
\]
on the chosen representative $h$. If an output misses the list, assign the zero class. For arbitrary sequences of arguments and arbitrary $a_n\in V_{1,n}$, the unrounded outputs in these definitions converge in the tracial ultraproduct to the exact sum and $M_{[a_n]}h$, respectively. Both are codewords. Thus their defects tend to zero, and passing to a class preserves the limiting codeword. In particular this exceptional rule is never used on a large set, uniformly in all choices, by choosing a witness wherever it is needed.

The following statements therefore hold simultaneously on a large set.
\begin{enumerate}
\item $F_n$ is a binary vector space. Each $A_{a,n}$ is linear,
$A_{1,n}=I$ and $A_{a+b,n}=A_{a,n}+A_{b,n}$ for all $a,b\in V_{1,n}$.
\item Whenever $a,b,c\in V_{1,n}$ satisfy $ab=c$ in the input free
algebra, $A_{a,n}A_{b,n}=A_{c,n}$.
\item $A_{a,n}=0$ for every $a\in V_{R,n}$, and $A_{w_n,n}\ne0$.
\end{enumerate}
For any one identity, a failure on a large set would allow us to
choose offending coefficients and classes at each of those indices.
The resulting sequences contradict the limiting identity.
For multiplication this uses \eqref{eq:gate}, even if $ab\ne c$ in
the formal algebra $B$. For nonvanishing lift $h_1$ above. Only
finitely many types of assertions occur, independently of the input.

Fix an index in the intersection of these large sets. Send each
generator of the input free algebra to its endomorphism of $F_n$
and extend by the universal property. Induction over the finite
circuits now evaluates each gate with label $a$ to $A_{a,n}$.
All required identities hold simultaneously, regardless of the
number of gates. Thus $\End_{\F_2}(F_n)$ realizes \eqref{eq:witness}
for this input. Section~\ref{s:tiles} implies that the input halts,
a contradiction. This proves Proposition~\ref{prop:gap}.

\subsection{From weighted relators to three-variable equations}\label{s:rows}
It remains to prove \Cref{thm:operators}. The key point is locality.
Each word gives a bounded number of rows, and its defect is controlled
by just those rows. This will let us average with the original word
weights even when the least weight tends to zero.

The solution group of a binary system has one involution per variable
and a central involution $J$. Variables in the same row commute, and
their product is $J^b$ for right-hand side $b$. Here an involution
may be trivial. A finite-dimensional unitary representation sending
$J$ to $-I$ gives an operator solution.

\begin{proof}[Proof of \Cref{thm:operators}]
Take the presentation of Proposition~\ref{prop:gap}. Replace each generator by
its own product of two involutions, reversing their order for an
inverse letter. Use the same two involutions throughout the list.
Write $\widetilde W$ for the product representing $W$. We introduce
two further involutions $a,j$ and the special relation
$j=[\widetilde W,a]$. Another set of rows will force $j$ to have
trace zero in any exact solution.

\paragraph{One word at a time.}
For each rewritten relator $r(x)$, including the special relation
written as a word, let $x_i$ range over the distinct involutions it
uses. All auxiliary variables below are fresh for this word.
Introduce involutions $s,y_i,d_1,d_2$, put $D=d_1d_2$, and impose
\[
 sx_i s=y_i,\qquad [x_i,y_k]=1,\qquad
 Dx_iD^{-1}=x_i y_i,\qquad [r(x),d_b]=1\quad(b=1,2).
\]
For every $i,k$ use a row $x_i+y_k+b_{ik}=0$ with fresh $b_{ik}$
to impose the cross commutator. The target for conjugation by $D$
is then $b_{ii}$. Express each conjugation by a word through successive
conjugations by individual letters using fresh intermediate involutions.
In particular the last condition is $r(x)d_br(x)^{-1}=d_b$.
Conjugating the word by $D$ and collecting the $y_i$ in their
original order gives
\[
 r(x)=Dr(x)D^{-1}=r(x)r(y).
\]
Thus $r(y)=1$, and conjugating by $s$ gives $r(x)=1$. A freely
trivial word may instead receive an independent homogeneous row.

For the trace condition introduce $j',t$ and impose $jj'=J$ and
$tjt=j'$. Write the first equality as $j+j'+z=1$ with padding
variable $z$. Force $z$ to be zero by the homogeneous rows
\[
 z+u+v=0,\qquad u+w'+x'=0,\qquad v+w'+x'=0
\]
with fresh variables. Indeed the last two rows imply $u=v$ in the
group, so the first forces $z$ to be the identity.

\paragraph{Eliminating conjugacies.}
We follow Slofstra~\cite[Lemma~4.4, Proposition~4.2 and Remark~4.5]{Slofstra19}.
We give both doublings to make clear why systems for different
words can share their original variables. Each doubling replaces
every old matrix by two identical copies.

First keep the existing rows in a local system. Denote its variable
involutions, including intermediate ones, by $x_i$. Introduce a common
$f$ for this system and fresh $\alpha_i,\beta_i,w_i$. In multiplicative
notation impose the homogeneous rows $x_i=\alpha_i\beta_i$ and
$x_i=fw_i$, and the conjugacy $f\alpha_i f=\beta_i$. Replace each
$x_i x_j x_i=x_k$ by $w_i\alpha_j w_i=\beta_k$, imposing commutation
of $\alpha_j,\beta_k$ by a row with a new third variable. Since $w_i$
commutes with $f$, we also get $w_i\beta_j w_i=\alpha_k$. Thus
conjugating $x_j$ by $x_i=fw_i$ gives $x_k$.
For exact matrices $X_i$ take
\[
 x_i=X_i\oplus X_i,\qquad \alpha_i=X_i\oplus I,\qquad
 \beta_i=I\oplus X_i,\qquad w_i=f(X_i\oplus X_i),
\]
where $f$ swaps the two summands. Then $w_i\alpha_j w_i=I\oplus X_k$.

Each remaining conjugacy has the form $ABA=C$ with $B,C$ commuting.
For each one introduce seven fresh variables and the six homogeneous
rows
\[
 \begin{array}{lll}
 A=p_1p_2,&B=p_2p_3,&p_4=p_3p_5,\\
 A=p_5p_6,&C=p_6p_7,&p_7=p_1p_4 .
 \end{array}
\]
They imply $ABA=p_1p_3p_5p_6=p_7p_6=C$. For the second doubling write
$D(U,V)=U\oplus V$ and $O(U)=\left(\begin{smallmatrix}0&U\\U^*&0\end{smallmatrix}\right)$.
Double the old matrices and assign $p_1,\ldots,p_7$ in order as
\[
 O(A),\quad O(I),\quad O(B),\quad O(BA),\quad
 D(BAB,A),\quad D(BC,I),\quad D(B,C).
\]
These are reflections since $BC=CB$. Block multiplication verifies
the rows using $BAC=A$. For example, $p_5p_6=D(BAC,A)=D(A,A)$
and $p_1p_4=D(B,ABA)=D(B,C)$. Two reflections whose product is a
reflection commute by taking adjoints. All new rows have three
distinct names. Because the original variables act by the same
fourfold direct sum in every system, the extensions agree on overlaps.

\paragraph{Extending a finite quotient.}
Let $F$ be a finite quotient in which $W\ne1$. In $\F_2^F\rtimes F$,
with $F$ acting by left translation, take $a$ to be the indicator
of the identity. Then $j=[W,a]$ is the sum of two distinct indicators,
a nonidentity involution. In the regular permutation action factor
each original generator into two involutions. Indeed, reversing the
cycles of a permutation $p$ gives an involution $b$ with $bpb=p^{-1}$,
so $p=(pb)b$ works.

Let $Q$ be the finite permutation group generated by these factors
and $a,j$. On $Q\times Q$ let $x_i,y_i$ act by left multiplication
on the first and second coordinates, respectively. Let $s$ swap the
coordinates and set $D(u,v)=(u,uv)$. Conjugation by $D$ takes first
coordinate translation to simultaneous translation. Factor $D$ into
two involutions to obtain $d_1,d_2$. Since each $r(x)=1$, both
commute with it. Use the indicated partial conjugates and products
for all intermediate variables. These choices keep $j$ nontrivial.

In the regular representation of this finite permutation group, $j$
pairs basis elements without fixed points, so its two eigenspaces have
equal dimension. Set $J=-I$, $j'=-j$ and let $t$ exchange orthonormal
bases of the eigenspaces. Take the identity on all padding variables.
The two doublings give an operator solution.

\paragraph{Restricting approximate solutions.}
Give the original local systems total mass $1/2$ distributed according
to $\nu$, and give the commutator and trace systems mass $1/4$ each.
Within a local system choose a uniform row. Call the resulting law
$\pi$ and set $b=\E_{i\sim\pi}\df_i(Z)$ for any assignment of reflections.
Take $J=-I$. The product of the two assigned reflections for each
original generator defines a unitary tuple $U$.

There are only finitely many local systems up to renaming, since the
input word length is at most five. For each system the corresponding
identity, namely $r(U)=I$, $j=[U_W,a]$ or $tjt=jJ$, holds in its
solution group. Thus its word in the free group is a finite product
of conjugates of defining relations and their inverses. Fix $K\ge1$
bounding both the number of factors and the number of rows per
system over all these finitely many patterns. The construction does
not need to compute these derivations.

In a local system $S$ the involution and centrality relations are
exact and each other defining word has defect at most
$(\sum_{i\in S}\df_i(Z))^{1/2}$. By bi-invariance of the normalized
Hilbert--Schmidt distance the squared defect of its consequence is
at most $K^2\sum_{i\in S}\df_i(Z)\le K^3\E_{i\in S}\df_i(Z)$.
Averaging gives
\begin{equation}\label{eq:weighted}
 D_\nu(U)+\HS{j-[U_W,a]}^2+\HS{tjt+j}^2\le4K^3 b=:\epsilon^2.
\end{equation}
Cyclicity gives $2|\tau(j)|\le\epsilon$, whereas
$\HS{j-I}\le\epsilon+2\HS{U_W-I}$. Since $\HS{j-I}^2=2-2\tau(j)$,
\[
 2\HS{U_W-I}\ge\sqrt{2-\epsilon}-\epsilon>1
 \qquad(\epsilon\le1/4).
\]
On a nonhalting input, $\epsilon^2\le\min\{\delta/2,1/16\}$ would
therefore contradict Proposition~\ref{prop:gap}.

\paragraph{Uniform row sampling.}
For $N_0$ row occurrences with probabilities $\pi_i$, use
$\lceil N_0\pi_i\rceil$ copies of row $i$. The resulting list has
at most $2N_0$ rows and gives each old occurrence at least half its
weight. Its average error is at least $b/2$. Thus we may take
\[
 \delta_{\rm op}=\frac{\min\{\delta/2,1/16\}}{8K^3}.
\]
Each multiplicity is computed by integer division on polynomial-bit
integers. The local systems have bounded size and the number of
words is polynomial. Copies preserve every operator solution.
\end{proof}

\section{The Protocol and Perfect Completeness}\label{s:protocol}

Fix an integer $k\ge1$. We construct the game for this $k$ and prove perfect
completeness for every choice of $k$. The only input we need from
Section~\ref{s:algebra} is \Cref{thm:operators}. In particular the verifier
will never have to manipulate a representation or know its dimension.

\subsection{The base game}\label{s:base}
On input $(M,x)$ construct the list of $N$ equations of
\Cref{thm:operators}. Call its game $G$. Choose uniformly one of the $3N$
incidences, send the row occurrence to Alice and the variable name to Bob,
and check agreement at this variable. Throughout, Alice's answer set
consists of satisfying assignments to her row. Equivalently she sends its
first two bits and the verifier recovers the third. The position is
hidden from Alice, and Bob sees neither the row nor the position.

For a halting input, let $T_j$ be the reflections of an operator solution
in dimension $D$. Bob's measurement of variable $j$ has projections
$F^j_b=(I+(-1)^bT_j)/2$. For row $i=(j_1,j_2,j_3;c)$, put
\[
 E^i_{a_1,a_2}=F^{j_1}_{a_1} F^{j_2}_{a_2} F^{j_3}_{c+a_1+a_2}.
\]
These are joint projections summing to $I$ because the three reflections
commute and have product $(-1)^c I$. Summing over answers with a fixed
bit at a given position gives exactly the corresponding $F^j_b$.
Using the transpose of $E^i$ on Alice's side and $F^j$ on Bob's side
on $|\Phi_D\rangle=D^{-1/2}\sum_t|t,t\rangle$ gives perfect agreement.
We will use the full marginal identities in the next step.

\subsection{Repetition and affine answers}
Sample $k$ independent incidences and require all $k$ checks to pass.
Write $R=G^{\otimes k}$ and denote the question tuples by $x,y$, reusing
$x$ locally. For Alice's $2k$ bits $a$, Bob's required $k$ bits are
\[
 b=L_{xy}a+c_{xy}.
\]
Each coordinate is the first bit, the second bit, or their sum plus the
right-hand side of its row. The question pair determines the requested
slots since the variables within a row are distinct. The verifier can
therefore compute $L_{xy}$ and $c_{xy}$ directly.

More generally an affine projection game has answers $a\in\F_2^{m_x}$
and $b\in\F_2^t$ and checks this same identity. We will use the following
condition on projective measurements on a common space:
\begin{equation}\label{eq:marginal}
 F^y_b=\sum_{a:L_{xy}a+c_{xy}=b} E^x_a
 \qquad\text{for every supported }(x,y).
\end{equation}
For the repeated base game it holds on halting inputs by taking tensor
products of the base projections. This describes only the honest strategy.
In the soundness analysis the players can measure all coordinates jointly.

\subsection{Returning to three variables}\label{s:mask}
Repetition enlarges both answers. We replace an answer by the parity
of a random subset of its bits. To compare parities of affine images,
we use two independently named copies of the variables for Alice's
question. This also handles zero masks and coincident indices.

\begin{proposition}[Binary comparison]\label{prop:mask}
For an affine projection game $R$ with rational question distribution,
the system below admits an operator solution whenever
\eqref{eq:marginal} holds. If $\omega^*(R)\le10^{-6}$, its game has
entangled value at most $0.9135$.
\end{proposition}

\paragraph{Verifier.}
Sample $(x,y)$ as in $R$ and independent uniform masks
$h\in\F_2^{m_x}$ and $s\in\F_2^t$. Write $L=L_{xy}$ and $c=c_{xy}$.
Form the equation
\begin{equation}\label{eq:mask}
 X^x_h+D^x_{h+L^{\tb}s}+Y^y_s=s\cdot c.
\end{equation}
Here $X,D,Y$ are disjoint families of binary variables. Send this row
occurrence to Alice and the name of a uniformly random one of its three
variables to Bob. Accept if Alice satisfies the equation and the answers
agree on that variable. Rational probabilities can be implemented by
multiplicities. Below we count the occurrences for $G^{\otimes k}$ directly.

\paragraph{Perfect completeness.}
Assign to both $X^x_h$ and $D^x_h$ the reflection
$\sum_a(-1)^{h\cdot a}E^x_a$ and to $Y^y_s$ the reflection
$\sum_b(-1)^{s\cdot b}F^y_b$. By \eqref{eq:marginal} all three
operators in a row are functions of the same projective measurement.
On its outcome $a$, the sum of the three exponents is
\[
 h\cdot a+(h+L^{\tb}s)\cdot a+s\cdot(La+c)=s\cdot c.
\]
Thus the reflections form an operator solution. This proves the first
part of Proposition~\ref{prop:mask} and perfect completeness in \Cref{thm:linmip-halting}.
We prove the second part in Section~\ref{s:fourier}.

\subsection{Size of the explicit list}\label{s:size}
First consider the size $N$ of the base list. For $n$ input bits,
the fixed windows in Section~\ref{s:tiles} yield polynomially many
tiles and algebra generators. With $t$ generators, including the
auxiliary variables, the dimensions
$d_i=\dim V_i$ are $\sum_{j=0}^{2i}t^j$ for $i=1,2$.
The supports of $\mu_1,\mu_R$ have size $O(d_1^2)$ and that of
$\mu_2$ has size $O(d_1^4)$. Even a pair of independent $\mu_2$
samples uses only $O(d_1^8)$ possibilities per index pattern, each
coefficient specified by $d_2$ bits. The number of patterns depends
only on the fixed block sizes.

For a list of $l$ coefficients, Section~\ref{s:addition} enumerates
polynomially many tests, each with $O(\log(l+1))$ answer and comparison
bits. Fourier expansion therefore has polynomial cost. Each field of
size $q$ used in the construction can be built by enumerating binary
polynomials of degree $\log_2 q$ and testing divisibility by lower-degree
polynomials. This costs polynomial time in $q$. All weights have
polynomial bit length. The local conversion in Section~\ref{s:rows}
uses a bounded number of rows per word, and rounding the weights at
most doubles the list length. Thus $N$ is polynomial in $n$.

There are $(3N)^k$ equally likely incidence tuples and $2^{3k}$
equally likely pairs of masks per tuple. List all
$(3N)^k2^{3k}=(24N)^k$ rows, retaining repetitions. Number the at most
$3N$ active base variables consecutively. A variable name specifies its
family, question tuple and mask, using $O(k\log(2N))$ bits. Sorting and
reindexing the resulting names gives an explicit system of description
length $O((24N)^k k\log(2N))$. Since $N$ is polynomial in the input size,
the entire construction takes deterministic polynomial time for each
fixed $k$.

\section{Soundness}\label{s:sound}

We prove two bounds. First we show that if $G$ admits a strategy of loss
$\eta$, then the system underlying $G$ admits an operator assignment
of mean squared error $O(\sqrt\eta)$. The gap in \Cref{thm:operators}
then bounds the loss away from zero on every nonhalting input.
Second, we use repetition and analyze the comparison in \eqref{eq:mask}
to obtain the claimed numerical bound.

\subsection{From a strategy to one assignment of reflections}\label{s:round}
\begin{lemma}\label{lem:slice}
For any distribution on three-variable rows with uniform choice of
position, a finite-dimensional strategy of loss $\eta$ gives reflections
$Z_j$ on one nonzero finite-dimensional space satisfying
\[
  \E_i \df_i(Z)\le 25(768+12\sqrt 2)\sqrt\eta ,
\]
where $\df_i$ is the row error in \eqref{eq:defect}.
\end{lemma}
\begin{proof}
Purify the state and simultaneously dilate each player's finite family
of measurements to projective measurements, using a common local
embedding. Replace any invalid answers by legal ones. Choose Schmidt
bases and pad the shorter side with zeros, extending measurements on
unused spaces by legal deterministic answers. Write $\lambda$ for the
diagonal matrix of Schmidt coefficients, so $\Tr\lambda^2=1$.
Let $X_j$ be Bob's sign observable and $Y_{ij}$ the transpose of
Alice's sign observable at $j$ in row $i$. The latter commute within
a row and satisfy its product identity. Write $\|\cdot\|_F$ for the
unnormalized Frobenius norm. Then
\[
 e_{ij}^2:=\|X_j\lambda-\lambda Y_{ij}\|_F^2
 =2-2\Tr(\lambda X_j\lambda Y_{ij}),
 \qquad \E_i\sum_{j\in i}e_{ij}^2\le12\eta ,
\]
since the squared distance is four times the conditional disagreement.

Let $\sR_i$ consist of the signed product word and the three commutator
words of the row. Moving each letter through $\lambda$ from right to left
replaces $X_j$ by $Y_{ij}$ at cost $e_{ij}$. The resulting words are
identities. With at most four letters in each word we have
\[
 \|(r(X)-I)\lambda\|_F^2\le16\sum_{j\in i} e_{ij}^2\qquad(r\in\sR_i).
\]
We also need approximate commutation with $\lambda$. For $a,b\ge0$
and complex $x,y$,
\[
 |ax-by|^2+|bx-ay|^2=(a-b)^2(|x|^2+|y|^2)+2ab|x-y|^2.
\]
Apply this entrywise with the two Schmidt coefficients and the entries
of $X_j,Y_{ij}$. Hermiticity gives
$\|X_j\lambda-\lambda X_j\|_F\le\sqrt2\,e_{ij}$.

\paragraph{A common subspace.}
Selecting a separate subspace for each row would give several possible
operators for the same variable. We average over rows first. For
$P_z=\mathbf1_{[z,\infty)}(\lambda^2)$, integrating over $z>0$ gives
\begin{align*}
 \int\rk P_z\,dz&=1,&
 \int\|(r(X)-I)P_z\|_F^2\,dz&=\|(r(X)-I)\lambda\|_F^2,\\
 \int\|X_jP_z-P_zX_j\|_F^2\,dz
 &=\sum_{a,b}|(X_j)_{ab}|^2|\lambda_a^2-\lambda_b^2|
 &&\le2\sqrt2\, e_{ij}.
\end{align*}
For the last inequality factor the difference of squares and use
Cauchy--Schwarz with $\|X_j\lambda+\lambda X_j\|_F\le2$.
Since $\E_i\sum_{j\in i}e_{ij}\le6\sqrt\eta$, comparison with the rank
integral gives one nonzero $P=P_z$ such that
\[
 \E_i\left[\sum_{r\in\sR_i}\|(r(X)-I)P\|_F^2+
 \sum_{j\in i}\|X_jP-PX_j\|_F^2\right]
 \le(768\eta+12\sqrt{2\eta})\rk P .
\]

\paragraph{Rounding on the subspace.}
Put $Z_j=\sgn(PX_jP)$ on $\operatorname{ran} P$, taking sign $+1$ at
zero. The scalar inequality $(1-|t|)^2\le1-t^2$ for $|t|\le1$ gives
\[
 \|Z_jP-X_jP\|_F^2\le2\|(I-P)X_jP\|_F^2=\|X_jP-PX_j\|_F^2 .
\]
Replace letters from the right, so the suffix already acts unitarily on
the subspace. Including the initial word error, there are at most five
summands per word. Each variable occurs five times over the four words.
Cauchy--Schwarz and division by $\rk P$ give the claimed bound.
\end{proof}

\subsection{The base gap and parallel repetition}\label{s:repeat}
\begin{corollary}\label{cor:base}
The base construction is an explicit polynomial-time reduction with
perfect operator completeness and soundness at most $1-g$ for some
absolute $g>0$.
\end{corollary}
\begin{proof}
On a nonhalting input the lower bound $\delta_{\rm op}$ in
\Cref{thm:operators} applies to the reflections of Lemma~\ref{lem:slice}.
Consequently $\eta\ge(\delta_{\rm op}/(25(768+12\sqrt2)))^2$ for every
strategy. Completeness was proved in Section~\ref{s:base}.
One can also read off the original relator estimate. Under the weighted
law before duplicating rows, the average error of the same reflections
is at most twice their uniform-list error. Substitution in
\eqref{eq:weighted} gives $D_\nu(U)=O(\sqrt\eta)$ and, for sufficiently
small $\eta$, $\HS{U_W-I}\ge1/2$. Neither bound depends on the least
row probability.
\end{proof}

A legal answer by Alice determines Bob's required bit, so $G$ is a
projection game. Exchanging the players to match the convention in
\cite[Theorem~1]{DSV15}, parallel repetition gives absolute constants
$C_0,b>0$ such that on every nonhalting input
\[
  \omega^*(G^{\otimes k})\le (1-C_0g^b)^{k/2}
\]
after weakening constants if needed. Choose $k$ large enough to make
this at most $10^{-6}$. It remains to show that the short answers in
\eqref{eq:mask} retain a useful part of this gap.

\subsection{Fourier decoding of the comparison}\label{s:fourier}
\begin{proof}[Proof of the soundness part of Proposition~\ref{prop:mask}]
Fix a strategy, purified and dilated as in Lemma~\ref{lem:slice}. Number
the slots $0,1,2$. Let $Y_i$ denote Alice's sign in slot $i$ of the
row, and $Z_i$ Bob's reflection for the corresponding variable.
Suppress tensor identities and write $\langle T\rangle=\langle\psi|T|\psi\rangle$.
The $Y_i$ commute and have product $\sigma I$, where $\sigma=(-1)^{s\cdot c}$.
We use no commutation between different $Z_i$.

Let $A_i$ be the conditional mean of $Y_i$ given the variable name
in slot $i$. It is a Hermitian contraction. Both $A_i$ and $Z_i$ now
depend only on $(x,h)$, $(x,h+L^{\tb}s)$ or $(y,s)$, respectively.
We first prove, for every permutation $(i,j,l)$ of the three slots,
\begin{equation}\label{eq:triple}
 \left|\E\,\sigma\langle A_i Z_j Z_l\rangle\right|
 \le\gamma,\qquad \gamma=\sqrt{\omega^*(R)} .
\end{equation}
The reason for using a separate conditional mean in each position is
that the other two observables can then be kept in their original order.

For an operator family $U(t)$ at a fixed question, take its Fourier
transform in the mask. Orthogonality gives
\[
 \widehat U(a)=\E_t(-1)^{a\cdot t}U(t),\qquad
 \sum_a\widehat U(a)^2=\E_t U(t)^2\preceq I ,
\]
with equality for reflections. Conjugating the scalar correlation
reverses $j,l$, so we can take $j\in\{0,1\}$. Averaging over $h$
forces the first two frequencies to coincide at some $a$. The sign
$\sigma$ shifts the third frequency by $c$, so averaging over $s$
leaves precisely the label $La+c$ required in $R$. With
$\alpha_0=\alpha_1=a$ and $\alpha_2=La+c$ we obtain
\[
 \E\,\sigma\langle A_i Z_jZ_l\rangle
 =\E_{x,y}\sum_a\ip{\widehat Z_j(a)\psi}
 {\widehat A_i(\alpha_i)\widehat Z_l(\alpha_l)\psi}.
\]
By Parseval the first vectors have mean sum of squared norms one.
The second vectors have mean sum of squared norms
\[
 \E_{x,y}\sum_a\langle\widehat A_i(\alpha_i)^2
                           \widehat Z_l(\alpha_l)^2\rangle\le\omega^*(R).
\]
Indeed, one family depends on $x$ and one on $y$. Their squares are
positive effects on opposite sides. Complete each family to a measurement
by adding any deficit to one answer, exchanging the roles of the players
if $i=2$. This can only increase the sum, which then counts exactly
the winning pairs in $R$. Cauchy--Schwarz proves \eqref{eq:triple}.

\paragraph{Using the parity of Alice's answer.}
Let $i$ now be a uniform slot. Write $V_i=Y_iZ_i$ and let
$u=\E\langle V_i\rangle=1-2\zeta$, where $\zeta$ is the rejection
probability. For the remaining slots set
\[
 R_i=(V_j+V_l)/2,\qquad
 H_i=2R_i^2-I=\sigma Y_i(Z_j Z_l+Z_l Z_j)/2 .
\]
The last identity follows from $Y_jY_l=\sigma Y_i$.
Let $d=\E\langle H_i\rangle$ and $w=\E\langle H_i^2\rangle$.
Squaring the sum gives
$9u^2\le\E\langle(V_0+V_1+V_2)^2\rangle=3+6d$.
Since $Z_i\psi$ depends only on the variable name, least squares gives
\[
 \E\|(Y_i-A_i)\psi\|^2\le\E\|(Y_i-uZ_i)\psi\|^2=1-u^2.
\]
Replace $Y_i$ by $A_i$ in $d$. Bound the new term by
\eqref{eq:triple} and the difference by Cauchy--Schwarz, using unitarity
of $Y_i$ to identify the second moment. This yields
\[
 (3u^2-1)/2\le d\le\gamma+\sqrt{(1-u^2)w}
 \le\gamma+\tfrac56(1-u^2)+\tfrac3{10}w .
\]
For $-1\le z\le1$,
\[
 127-363z+300z^2-64(2z^2-1)^2
 =256(1-z)(z-3/8)^2(z+7/4)\ge0.
\]
Apply this to the Hermitian contraction $R_i$. Its first two moments
are $u$ and $(1+d)/2$, so $64w\le277-363u+150d$.
Substitution gives
$1600u^2+3267u+570d-4093\le1920\gamma$.
Using $2d\ge3u^2-1$ yields
\[
 2455u^2+3267u-4378\le1920\gamma.
\]
For $\gamma\le10^{-3}$ the right side is at most $1.92$. At $u=0.827$
the left side is $2.854695$ and it increases thereafter. Hence the
winning probability $(1+u)/2$ is below $0.9135$. Taking the supremum
proves the proposition.
\end{proof}

\begin{proof}[Conclusion of the proof of \Cref{thm:linmip-halting}]
Fix the repetition count from Section~\ref{s:repeat} and output
\eqref{eq:mask} for the repeated base game. Section~\ref{s:protocol}
gives the polynomial running time and an operator solution on every
halting input. On all other inputs Proposition~\ref{prop:mask} gives the required
soundness. The same $k$ works for all inputs because $g$ is uniform.
The base construction uses no unknown constants. For the amplified
construction we prove that every sufficiently large fixed $k$ works,
without obtaining a numerical value of $k$ or of the resulting polynomial
exponent.
\end{proof}

\paragraph{The limiting bound.}
Let $u_\star$ be the positive root of $2455u^2+3267u-4378=0$.
The same argument works for any fixed soundness target
$p>(1+u_\star)/2=0.91330518318\ldots$ with $p<1$.
Indeed the quadratic at $2p-1$ is positive. A sufficiently large
fixed $k$ makes $1920\sqrt{\omega^*(G^{\otimes k})}$ smaller than
this number uniformly on nonhalting inputs. Monotonicity then
bounds the success probability by $p$. 
For the systems produced by Proposition~\ref{prop:mask},
this leaves a gap of approximately $0.00506$ to the
lower bound $\frac12+1/\sqrt6=0.908248\ldots$
established in Section~1.

\section{Implications of Theorem \ref{thm:linmip-halting}}\label{app:consequences}
\subsection{Complexity and communication}

\begin{corollary}\label{cor:re}
Distinguishing three-variable systems with a perfect finite-dimensional
strategy from those of entangled value at most $0.9135$ is
$\mathrm{RE}$-complete under polynomial-time many-one reductions.
The same holds when the positive case requires an operator solution.
\end{corollary}
\begin{proof}
Given a language in $\mathrm{RE}$, fix a recognizer and replace rejection
by an infinite loop. Apply \Cref{thm:linmip-halting} to this machine and
its input. For membership enumerate pairs of local dimensions. In each
pair, write the unit vector and POVM conditions as real polynomial
constraints on real and imaginary parts, using $C^*C$ to express positivity.
Success probability one is also a polynomial condition. Decide feasibility
over the reals~\cite{Tarski51}. Accept at the first feasible pair.
For operator solutions use the matrix equations in one common dimension.
On inputs outside the promise no behavior is prescribed.
\end{proof}

\begin{corollary}\label{cor:mip}
Every language in $\mathrm{RE}$ has a one-round two-prover protocol with
perfect finite-dimensional completeness, a constant gap and a polynomial-time
classical verifier. On inputs of length $n$ the questions have
$O(\log(n+2))$ bits and the answers have two bits and one bit, respectively.
In particular $\mathrm{MIP}^*=\mathrm{RE}$.
\end{corollary}
\begin{proof}
Use Corollary~\ref{cor:base} on the same machine. To sample one of $s=3N$
incidences using fair coins in bounded time, reduce a uniform
$\lceil\log_2 s\rceil$-bit integer modulo $s$. Each incidence receives
probability at least $1/(2s)$, so the loss is at least $g/2$ on a negative
input. Perfection is unchanged. Both players know the input and the
construction. Send the row index and the variable index, respectively.
Alice's first two bits determine her third by the parity constraint.

For the convention with soundness $1/2$, a constant number of repetitions
suffices by \cite[Theorem~1]{DSV15}, increasing the answer lengths by a
constant factor. Conversely, enumerate finite dimensions and strategies
with algebraic entries and accept when the success exceeds a rational
threshold strictly between completeness and soundness. Such strategies
are dense for a fixed finite experiment. Purify the state, dilate the
local operations to isometries retaining message records, and approximate
the orthonormal frames by algebraic ones using Gram--Schmidt. The verifier
uses finitely many coins and messages, so acceptance varies continuously.
The enumeration works even when the supremum is unattained.
\end{proof}

\begin{corollary}[Dimension]\label{cor:dim}
For any rational $0.9135<a<1$, no total computable function of system
description length bounds the local dimensions sufficient for success
at least $a$ on all positive outputs of \Cref{thm:linmip-halting}.
\end{corollary}
\begin{proof}
Otherwise the real feasibility tests of Corollary~\ref{cor:re} with threshold $a$
in the finitely many dimensions up to the bound would decide halting.
\end{proof}

\subsection{Finite quotients and commuting strategies}
\begin{corollary}
For some fixed rational $\alpha>0$ it is $\mathrm{RE}$-complete to
distinguish presentations of relator length at most five in which a
finite quotient separates $W$ from the identity from those in which
every finite-dimensional unitary tuple with $\HS{r(U)-I}\le\alpha$
for every relator satisfies $\HS{U_W-I}<1/2$.
\end{corollary}
\begin{proof}
Use Proposition~\ref{prop:gap} with $0<\alpha<\sqrt\delta$ and discard the weights.
The pointwise bound would imply mean squared error at most $\alpha^2$.
A separating finite quotient gives distance $\sqrt2$ in the regular
representation. Enumerating homomorphisms into finite symmetric groups
recognizes the positive case.
\end{proof}

In the commuting model the two players act on one possibly infinite-dimensional
space with a unit vector, and every effect of Alice commutes with every
effect of Bob. Joint probabilities are expectations of products.
Write $\omega^{\rm qc}$ for the supremum in this model. A group is
hyperlinear if it embeds into a metric ultraproduct of finite-dimensional
unitary groups for normalized Hilbert--Schmidt distance.

\begin{corollary}\label{cor:group}
For some output $L$ of \Cref{thm:linmip-halting},
$\omega^*(L)\le0.9135$ and $\omega^{\rm qc}(L)=1$, with perfect
commuting play. In its finitely presented solution group $\Gamma$,
$J\ne 1$ but every homomorphism into such a metric ultraproduct kills
$J$. In particular $\Gamma$ is non-hyperlinear.
\end{corollary}
\begin{proof}
Fix a program for the reduction. On a machine code $e$, a machine $D$
computes the system for $e$ run on $e$. It enumerates products of conjugates
of defining relators of the solution group and their inverses, stopping
upon finding one freely reducing to $J$. It halts exactly when $J=1$.
If $D$ halted on its own code, \Cref{thm:linmip-halting} would give a
representation with $J=-I$, a contradiction. The system computed before
this search thus has the stated value bound and $J\ne1$.

For the commuting strategy~\cite{CLS17}, take the $-1$ eigenspace of
left translation by $J$ in $\ell^2(\Gamma)$. By centrality it is also
the corresponding right eigenspace. On $(\delta_1-\delta_J)/\sqrt2$ let
Alice jointly measure left translations for the row variables and Bob
measure right translation for his variable. These agree on the vector
since the variables are involutions and $J$ is central. The row
relations guarantee legal answers.

A homomorphism separating $J$ in a metric ultraproduct gives, by choosing
representatives for the finitely many generators, arbitrarily accurate
finite-dimensional approximate representations with $J$ at least half
its limiting distance from $I$. Indeed, the finitely many corresponding
sets of indices belong to the ultrafilter and intersect. By
\cite[Corollary~5.3]{SV18} this forces $\omega^*(L)=1$, a contradiction.
For a fixed list the conclusion is unchanged by passing between
full-support incidence laws, whose losses are comparable by finite factors.
\end{proof}

The argument also works for the explicit base construction, giving a
positive gap without a choice of repetition count. The numerical separation
uses the existential choice in \Cref{thm:linmip-halting}. For an explicit
separating system see \cite{GYZ26}.

\leavevmode{
\begin{corollary}[Hardness under the promise of a perfect
commuting-operator strategy]\label{cor:qc-promise}
There is a deterministic polynomial-time algorithm that, given
a Turing machine $M$ and an input $x$, outputs a binary linear
system $\widehat L_{M,x}$ in which every equation involves
exactly three distinct variables, such that
$\omega^{\rm qc}(\widehat L_{M,x})=1$. Moreover,
\begin{itemize}
  \setlength{\itemsep}{1pt}
  \item[$\bullet$] \textbf{Completeness.}
  If $M$ halts on $x$, then $\widehat L_{M,x}$ admits a
  finite-dimensional operator solution.
  \item[$\bullet$] \textbf{Soundness.}
  If $M$ does not halt on $x$, then
  $\omega^*(\widehat L_{M,x})\leq 0.9135$.
\end{itemize}
Consequently, the promise problem of Corollary~\ref{cor:re}
remains $\mathrm{RE}$-complete even under the additional
promise that a perfect commuting-operator strategy exists.
\end{corollary}}\kern0pt

\begin{proof}
Let $R$ denote the reduction of \Cref{thm:linmip-halting}.
We modify the diagonal argument in the proof of
Corollary~\ref{cor:group}.

Define a Turing machine $D$ that, on input
$y=\langle e,M,x\rangle$, where $e$ is a machine description,
computes the linear system
\[
    L=R(e,y).
\]
It then simultaneously simulates $M$ on $x$ and enumerates
proofs of $J=1$ in the solution group of $L$, halting as
soon as either procedure terminates.

Let $d$ be the description of $D$. Given $(M,x)$, put
\[
    y=\langle d,M,x\rangle,
    \qquad
    \widehat L_{M,x}=R(d,y).
\]
We claim that $J\ne 1$ in the solution group of
$\widehat L_{M,x}$ for every $(M,x)$.
Indeed, if $J=1$, then the enumeration would eventually
find a proof of this identity, so $D$ would halt on $y$.
By the completeness of \Cref{thm:linmip-halting},
$\widehat L_{M,x}$ would admit a finite-dimensional
operator solution, yielding a representation of its
solution group in which $J$ maps to $-I$, a contradiction.

It follows from \cite[Theorem~4]{CLS17} that
$\widehat L_{M,x}$ admits a perfect commuting-operator
strategy for every $(M,x)$. Furthermore, the enumeration
never terminates, so $D$ halts on $y$ if and only if
$M$ halts on $x$. Both completeness and soundness now
follow from \Cref{thm:linmip-halting}.

Since $d$ is fixed, the length of $y$ is linear in the
description length of $\langle M,x\rangle$. The reduction
only constructs $y$ and evaluates $R(d,y)$, and therefore
runs in deterministic polynomial time.
Membership in $\mathrm{RE}$ follows as in
Corollary~\ref{cor:re}.
\end{proof}

In particular, for every nonhalting instance $(M,x)$,
the solution group of $\widehat L_{M,x}$ is a finitely
presented non-hyperlinear group, by the argument in
the proof of Corollary~\ref{cor:group}.


\appendix
\section{Hardness of approximation from the total-degree test}\label{app:hardness}
\noindent
Theorem~\ref{thm:total_degree} suffices to recover the following two hardness statements, originally
claimed in the retracted paper of Natarajan and Vidick~\cite[Corollary~16]{NV18Retracted}
and the withdrawn paper of Vidick~\cite{Vidick13Withdrawn}.
Write $\omega_{\rm cl}$ for the classical value and $\omega^*$ for the supremum
over all finite-dimensional entangled strategies.
\begin{enumerate}
\setlength{\itemsep}{3pt}
\item For some absolute $c>0$, it is NP-hard to distinguish
$\omega_{\rm cl}(G)=1$ from $\omega^*(G)\le 1-c$ for explicit two-player
projection games with two answer bits for Alice and one for Bob.
\item For all fixed $\varepsilon,\eta>0$ with $2\varepsilon+\eta<1$, it is NP-hard
to distinguish $\omega_{\rm cl}(H)\ge 1-\varepsilon$ from
$\omega^*(H)\le (1+\eta)/2$ for explicit three-player XOR games.
\end{enumerate}
We use Theorem~\ref{thm:total_degree} through Lemmas~\ref{lem:string} and~\ref{lem:list} to test whether Bob's bits can be read
from a single assignment. The only point at which the state restriction matters
is the soundness proof for the first game. There it suffices to preserve the
winning probability up to an error that tends to zero.

\subsection{Passing to a maximally entangled strategy}
Consider any two-player game in which the verifier compares Bob's bit with
a bit determined by Alice's answer and the questions. If a finite-dimensional
strategy loses with probability $\delta$, some maximally entangled strategy
for the same game loses with probability at most $\delta+\sqrt{\delta}$.
We give a direct argument using the spectral projections of Section~\ref{s:round}.
Culf's result for constraint-variable games~\cite[Corollary~7.3]{Culf26}
also suffices for the bounded arity used below.

Purify the state and use Schmidt bases, writing it as $\sum_i s_i |i,i\rangle$
with $s_i\ge 0$ and $\sum_i s_i^2=1$. Restrict the measurements to the
Schmidt supports. For fixed questions, let $A$ be Alice's sign observable
for the bit being checked and $B$ the transpose of Bob's sign observable.
Both are Hermitian contractions. If $e$ is the conditional loss, then
\[
  1-2e=\sum_{i,j}s_i s_j A_{ij}B_{ji}.
\]
Put $w_{ij}=|A_{ij}B_{ji}|$. Every row and column sum of $w$ is at most one
by Cauchy--Schwarz. Hence
\[
  \sum_{i,j}(s_i-s_j)^2 w_{ij}
  \le 2-2\sum_{i,j}s_i s_j w_{ij}\le 4e.
\]
Let $P_t$ project onto the indices with $s_i^2\ge t$, and set $r_t=\operatorname{rank}P_t$.
Choose $t>0$ with density $r_t$, which integrates to one. Use the maximally
entangled state of rank $r_t$ and compress both players' entire POVMs to $P_t$.
The conditional correlation is now $\operatorname{Tr}(AP_tBP_t)/r_t$.
Averaging replaces $s_i s_j$ by $\min(s_i^2,s_j^2)$, so the change is at most
\[
  \sum_{i,j}\min(s_i,s_j)|s_i-s_j|w_{ij}
  \le \left(\sum_{i,j}s_i^2 w_{ij}\right)^{1/2}
      \left(\sum_{i,j}(s_i-s_j)^2 w_{ij}\right)^{1/2}
  \le 2\sqrt e .
\]
The average conditional loss is at most $e+\sqrt e$. Averaging over questions
and using concavity gives a single threshold $t$ with the claimed overall
loss. The threshold is chosen before the questions are sampled. In
particular, a lower bound $b_0$ on the loss of every maximally entangled
strategy implies a lower bound $b_0^2/4$ for every finite-dimensional
strategy. This argument need not produce a decoder on the original state.

\subsection{Two-player projection games}
\noindent\textbf{The role of the low-degree test.}
For $k$ bits and a prescribed distribution $\mu$ on their indices, Lemma~\ref{lem:string}
uses Theorem~\ref{thm:total_degree} to decode one string whose bits predict Bob's answers under
$\mu$. Apply Lemma~\ref{lem:list} to the standard basis $e_1,\ldots,e_k$ of $\mathbb F_2^k$.
It gives a polynomial-size presentation with designated generators $s_i$
for $e_i$ and a distribution $\nu$ over words $r$ of length at most four.
For any unitaries $U$ assigned to its generators, there is a representation
$\pi$ of $\mathbb F_2^k$ on the same space with
\begin{equation}\label{eq:hard-basis}
  \mathbb E_{i\sim\mu}\|U_{s_i}-\pi(e_i)\|_2^2
  \le C_1 \mathbb E_{r\sim\nu}\|U(r)-I\|_2^2 .
\end{equation}
Here $\|T\|_2^2=\operatorname{Tr}(T^*T)/D$ for a map with domain $\mathbb C^D$.
The reflections $\pi(e_i)$ commute, so one measurement reads all $k$ bits.
The proof of Lemma~\ref{lem:list} converts linear comparisons into relations by testing
parities of the answers. In the basis case every binary string is a possible
assignment. Thus the role of the tests is to force compatibility among the
different bit measurements. The gates below will check the assignment itself.

\paragraph{Encoding a clause.}
By the PCP theorem~\cite{ALMSS98}, for some constant $\gamma>0$ it is NP-hard
to distinguish satisfiable 3-CNF formulas from those for which every assignment
violates at least a $\gamma$ fraction of the clauses. For each clause let
$f_1,f_2,f_3$ be its false-literal indicators. Introduce one fresh bit $z$
and replace the clause by two gates
\[
                         z=f_1 f_2,\qquad z f_3=0 .
\]
A true clause admits an extension satisfying both gates. A false clause forces
a violation for either value of $z$. Thus every assignment in the soundness
case violates at least a $\gamma/2$ fraction of the gates. Let $k$ count all
bits, including the fresh ones. Take $\mu$ to be the law of a uniform variable
of a uniform gate and identify bit $i$ with the variable for $s_i$.

\paragraph{The game.}
With probability $1/2$ choose a uniform gate. Otherwise sample $r\sim\nu$
and choose a uniform constraint from the following list for $r$. Give each
letter occurrence a fresh bit $y_j$ and require it to equal its generator
bit. Inverses have the same bit since the operators will be reflections.
Require even parity of the occurrence bits. For four letters use a fresh
bit $t$ and the two equations $y_1+y_2=t$ and $y_3+y_4=t$ over $\mathbb F_2$.
An empty word can be skipped by testing a tautology on one bit.

Alice receives the chosen constraint and names a legal assignment.
Bob receives a uniformly chosen variable in it and must agree with Alice.
There are at most four legal assignments per constraint, so two bits suffice
for Alice, repeating legal answers as needed. Any satisfying string $a$
extends to all generator bits by the character $v\mapsto(-1)^{a\cdot v}$
and hence to a perfect classical strategy.

\paragraph{Soundness.}
From a strategy of loss $\delta$, obtain a maximally entangled strategy of
loss $b\le\delta+\sqrt\delta$. We may take Bob's observables $U_j$ to be
reflections by optimizing each binary measurement separately. Indeed,
the score is linear in the observable $U_j=N^j_0-N^j_1$, so choosing the
sign of its Hermitian coefficient is optimal. Transpose Alice's POVM
$\{M^c_u\}_u$ for each constraint $c$ and dilate it by an isometry $V_c$.
Its bit reflections $A_{cj}$ commute and satisfy $c$. For conditional loss
$e_{cj}$ the trace formula gives
\[
             \|A_{cj}V_c-V_cU_j\|_2^2=4e_{cj}.
\]

For a parity constraint on $j_1,\ldots,j_l$, move $V_c$ past the $l$ letters
one at a time. Alice's product is the identity, so
\[
  \|U_{j_1}\cdots U_{j_l}-I\|_2 \le 2\sum_{j\in c}\sqrt{e_{cj}} .
\]

\noindent\textbf{Recovering a single assignment.}
The two-letter case controls each copy error by the corresponding equality constraint.
In the four-letter case write $Y_j$ for the occurrence reflections and $T$
for the reflection of $t$. Since $T^2=I$,
\[
   \|Y_1Y_2Y_3Y_4-I\|_2
   \le \|Y_1Y_2-T\|_2+\|Y_3Y_4-T\|_2 .
\]
Thus the two parity checks control the product in the prescribed order.
Each word uses at most six constraints of arity at most three. Write $b_r$ for the
mean loss conditioned on sampling $r$. Replacing the copies by their
generators and applying the parity bounds costs at most the sum of
$2\sqrt{e_{cj}}$ over at most $18$ incidences. By Cauchy--Schwarz,
\[
 \|U(r)-I\|_2^2\le 4\cdot 18^2 b_r,\qquad
 \mathbb E_\nu\|U(r)-I\|_2^2\le 2592 b .
\]
Indeed, each such incidence has conditional probability at least $1/18$
and the relation branch has probability $1/2$.

Apply~\eqref{eq:hard-basis} and let Bob jointly measure the $\pi(e_i)$
to get an assignment $a$. When Alice measures a gate $c$ and reports $u$,
\[
 \Pr[u_i\ne a_i\mid c]
 =\tfrac14\|A_{ci}V_c-V_c\pi(e_i)\|_2^2
 \le 2e_{ci}+\tfrac12\|U_{s_i}-\pi(e_i)\|_2^2 ,
\]
where $i$ in a gate denotes the variable $s_i$. The average is at most
$(4+1296C_1)b$ by our choice of $\mu$. Since $u$ satisfies the gate, a union bound over
its at most three bits shows that $a$ violates a uniform gate with probability
$O(b)$. Bob's marginal distribution on $a$ is independent of the gate.
Consequently
$\gamma/2\le 3(4+1296C_1)b\le 6(4+1296C_1)\sqrt\delta$.
This proves the first claim.

\subsection{Three-player XOR games}
By parallel repetition for entangled projection games~\cite{DSV15}, a constant
number of repetitions preserves perfect classical completeness and makes
the entangled soundness at most any prescribed constant $\tau>0$. Choose a
rational $0<p\le\varepsilon$, write $\rho=1-2p$ and take
$\tau\le (1-\rho^2)\eta^2$. The resulting game $R$ has constant answer
alphabets $\mathcal A,\mathcal B$. Write $\sigma=\sigma_{xy}\colon
\mathcal A\to\mathcal B$ for the projection on an edge $(x,y)$.
We use the noisy long-code test of H{\aa}stad~\cite{Hastad01}
with the three queries sent to separate players.

\paragraph{The test.}
Sample an edge and independent uniform sign strings
$f\in\{\pm1\}^{\mathcal A}$ and $g\in\{\pm1\}^{\mathcal B}$. Set
$h=f(g\circ\sigma)\xi$ pointwise, with independent noise signs $\xi(a)$
of mean $\rho$. Send $(x,f),(y,g),(x,h)$ and require the product of the three
answers to be $+1$. Fold each string by sending a fixed representative of
its pair $\{f,-f\}$, and multiply the required product by the three discarded
signs. The effective observables on the original strings are then odd.
If $a,b$ are the labels of a satisfying assignment at $x,y$, reading
$f(a),g(b),h(a)$ gives product $\xi(a)$, hence success probability $1-p$.

\paragraph{A deterministic predicate.}
For each folded question triple, sum its probabilities weighted by the
required signs. Take the sign of the sum as the predicate and its absolute
value as the weight, dropping zeros. Let $Z$ be the sum of these weights.
Dividing by $Z$ changes every bias $\beta$ to $\beta/Z$, where bias means
twice the success probability minus one. We have $\rho\le Z\le 1$.
Indeed, even for an unsatisfiable game, on each fixed edge we may read coordinates
$a,\sigma(a),a$ to obtain conditional bias $\rho$. This lower bounds the
conditional sum of absolute weights, and the folded questions identify
the edge. The classical completeness is therefore at least $1-p$.
All tables have constant length, so the reduction takes polynomial time.

\noindent\textbf{Soundness for an arbitrary tripartite state.}
The first and third players see the same question $x$ with different
strings. Their Fourier subsets must coincide to contribute to the bias.
The second player's subset is then determined by the projection.
Write $U(f),V(g),W(h)$ for the three effective Hermitian contractions,
suppressing $x,y,x$. For $S\subseteq\mathcal A$, set
$U_S=\mathbb E_f U(f)\prod_{a\in S} f(a)$ and similarly define $V_T,W_S$.
Oddness eliminates even subsets, and Parseval gives
$\sum_S U_S^2=\mathbb E_f U(f)^2\preceq I$, and likewise for $V,W$.
Define $\sigma_\oplus S=\{b:|S\cap\sigma^{-1}(b)|\text{ is odd}\}$.
Averaging in turn over $f,g,\xi$ gives the bias before normalization,
\[
  \beta=\mathbb E_{x,y}\sum_{|S|\ {\rm odd}}\rho^{|S|}
      \langle U_S\otimes V_{\sigma_\oplus S}\otimes W_S\rangle .
\]
Here brackets denote expectation in the players' state. Cauchy--Schwarz
over edges and subsets, together with $\sum_S W_S^2\preceq I$, gives
\[
  |\beta|^2\le \mathbb E_{x,y}\sum_{|S|\ {\rm odd}}\rho^{2|S|}q_S,
  \qquad q_S=\langle U_S^2\otimes V_{\sigma_\oplus S}^2\otimes I\rangle .
\]

\paragraph{Decoding a strategy for the repeated game.}
The first two players can now play $R$ on their reduced state. They measure
$\{U_S^2\}_S$ and $\{V_T^2\}_T$, completing each POVM by a fallback outcome,
and pick independent uniform labels from the two sets. Use arbitrary labels
on fallback or empty outcomes. If $|S|$ is odd and $T=\sigma_\oplus S$,
then $T$ is nonempty and each of its elements has a preimage in $S$.
Their conditional success probability is at least $1/|S|$. Thus
\[
  \mathbb E_{x,y}\sum_{|S|\ {\rm odd}}\frac{q_S}{|S|}\le\omega^*(R)\le\tau .
\]
For $k\ge 1$ we have $k\rho^{2k}\le\sum_{j=1}^k\rho^{2j}\le\rho^2/(1-\rho^2)$.
Combining the last two bounds and using $Z\ge\rho$ gives
\[
   \frac{|\beta|}{Z}\le \frac{\rho}{Z}\sqrt{\frac{\tau}{1-\rho^2}}
      \le \eta .
\]
This proves the second claim. The first two players' reduced state may be
mixed and need not be maximally entangled. This is why we established
soundness for arbitrary states in the two-player game before repetition.

\paragraph{Approximation thresholds.}
Taking $\varepsilon,\eta$ arbitrarily small rules out, under
$\mathrm P\ne\mathrm{NP}$, a polynomial-time estimate in
$[\omega^*(H)/r,\omega^*(H)]$ for every fixed $1\le r<2$.
Indeed, choose the parameters so that $(1-\varepsilon)/r>(1+\eta)/2$.
Likewise, any fixed additive error below $1/4$ would distinguish the two cases
for sufficiently small $\varepsilon$ and $\eta$.

\Needspace{17\baselineskip}
\section*{Use of AI tools}
\markboth{Use of AI tools}{}
\addcontentsline{toc}{section}{Use of AI tools}

We used OpenAI's ChatGPT and Codex to develop and check proofs, search the literature, and draft and revise this paper. GPT-6.2~Astra was used to develop the initial argument for the quantum soundness of the low-degree test. We used GPT-6.3~Astra to organize and refine this argument into the proof presented in Section~\ref{s:degree}, including the minimax and measurement arguments. We used GPT-6.3~Astra for the subsequent work, in particular to obtain the final proof of $\text{LIN-MIP}^* = \mathrm{RE}$. We also used ChatGPT and Codex to develop and debug the Lean~4 formalization of both main theorems. We used Anthropic's Claude Opus~5.5 at an early stage of the project to help proofread working notes and refine terminology.

\begingroup
\small
\phantomsection
\markboth{References}{}
\addcontentsline{toc}{section}{References}
\newcommand{\etalchar}[1]{$^{#1}$}

\endgroup
\end{document}